\documentclass{IEEEoj}
\usepackage{cite}
\usepackage{amsmath,amssymb,amsthm,amsfonts,stackengine}
\usepackage{bbm}
\usepackage{subcaption,graphicx}
\usepackage{textcomp}
\usepackage[utf8]{inputenc}
\usepackage{times}
\usepackage{mathrsfs}
\usepackage{enumerate}
\usepackage{float}
\usepackage[acronym]{glossaries}
\usepackage{multirow}
\usepackage{etoolbox}
\usepackage{accents}
\usepackage{graphicx,color}

\renewcommand{\thesection}{\Roman{section}}

\def\BibTeX{{\rm B\kern-.05em{\sc i\kern-.025em b}\kern-.08em
    T\kern-.1667em\lower.7ex\hbox{E}\kern-.125emX}}
\AtBeginDocument{\definecolor{ojcolor}{cmyk}{0.93,0.59,0.15,0.02}}

\usepackage{algorithm}
\usepackage{algorithmic}

\usepackage{textcomp}

\newcommand{\bs}{\boldsymbol}

\DeclareMathOperator*{\argmax}{arg\,max}
\DeclareMathOperator{\blkdiag}{blkdiag}
\DeclareMathOperator{\blkrow}{blkrow}
\DeclareMathOperator{\col}{col}

\DeclareMathOperator{\diag}{diag}

\DeclareMathOperator{\LOS}{LOS}
\DeclareMathOperator{\mat}{mat}

\DeclareMathOperator{\NLOS}{NLOS}
\DeclareMathOperator{\SE}{SE}

\DeclareMathOperator{\tr}{tr}

\DeclareMathOperator{\vectorize}{vec}

\newtheorem{lemma}{Lemma}

\newtheorem{remark}{Remark}

\newacronym{3GPP}{3GPP}{third generation partnership project}
\newacronym{4G}{4G}{fourth generation}
\newacronym{5G}{5G}{fifth generation}
\newacronym{5G NR}{5G NR}{5G new radio}
\newacronym{6G}{6G}{sixth generation}
\newacronym[longplural={angles of arrival}]{AoA}{AoA}{angle of arrival}
\newacronym{AMP}{AMP}{approximate message passing}
\newacronym{AP}{AP}{access point}
\newacronym{ARQ}{ARQ}{automatic repeat request}
\newacronym{ASD}{ASD}{angular standard deviation}
\newacronym{B5G}{B5G}{beyond fifth generation}
\newacronym{BBD}{BBD}{blind channel estimation-based detection}
\newacronym{BFGS}{BFGS}{Broyden--Fletcher--Goldfarb--Shanno}
\newacronym{BS}{BS}{base station}
\newacronym{BSA}{BSA}{beam squint-aware}
\newacronym{BSC}{BSC}{beam squint compensation}
\newacronym{CF-mMIMO}{CF-mMIMO}{cell-free massive multiple-input multiple-output}
\newacronym{CB}{CB}{conjugate beamforming}
\newacronym{CDF}{CDF}{cumulative distribution function}
\newacronym{CoMP}{CoMP}{coordinated multipoint}
\newacronym{CP}{CP}{cyclic prefix}
\newacronym{CPU}{CPU}{central processing unit}
\newacronym{C-RAN}{C-RAN}{cloud radio access network}
\newacronym{CRC}{CRC}{cyclic redundancy check}
\newacronym{CSI}{CSI}{channel state information}
\newacronym{CRLB}{CRLB}{Cram\'er--Rao lower bound}
\newacronym{DAS}{DAS}{distributed antenna system}
\newacronym{DCC}{DCC}{dynamic cooperation clustering}
\newacronym{DL}{DL}{downlink}
\newacronym{DPS}{DPS}{double phase shifter}
\newacronym{DTDD}{DTDD}{dynamic time division duplex}
\newacronym{ECM}{ECM}{energy consumption minimization}
\newacronym{eMBB}{eMBB}{enhanced mobile broadband}
\newacronym{EVM}{EVM}{error vector magnitude}
\newacronym{FDD}{FDD}{frequency division duplex}
\newacronym{FIM}{FIM}{{Fisher} information matrix}
\newacronym{FFT}{FFT}{fast Fourier transform}
\newacronym{GFRA}{GFRA}{grant-free random access}
\newacronym{GLRT}{GLRT}{generalized likelihood ratio test}
\newacronym{GNCB}{GNCB}{globally normalized conjugate beamforming}
\newacronym{HARQ}{HARQ}{hybrid automatic repeat request}
\newacronym{HBD}{HBD}{hardening-based detection}
\newacronym{HIP-MAPRT}{HIP-MAPRT}{hybrid improved partial MAPRT}
\newacronym{HIP-pMAPRT}{HIP-pMAPRT}{hardware impairment-aware improved partial pseudo MAPRT}
\newacronym{HMS}{HMS}{high-mobility scenario}
\newacronym{HP-MAPRT}{HP-MAPRT}{hybrid partial MAPRT}
\newacronym{HWI}{HWI}{hardware impairment}
\newacronym{IBD}{IBD}{ideal CSI-based detection}
\newacronym{ICSI}{ICSI}{instantaneous channel state information}
\newacronym{IFFT}{IFFT}{inverse fast Fourier transform}
\newacronym{iid}{i.i.d.}{independent and identically distributed}
\newacronym{IoE}{IoE}{Internet of Everything}
\newacronym{IoT}{IoT}{Internet of Things}
\newacronym{IP-MAPRT}{IP-MAPRT}{improved partial MAPRT}
\newacronym{IP-MMSE}{IP-MMSE}{improved partial MMSE}
\newacronym{HIP-pMMSE}{HIP-pMMSE}{HWI-aware improved partial pseudo-MMSE}
\newacronym{ISAC}{ISAC}{integrated sensing and communication}
\newacronym{ITU}{ITU}{International Telecommunication Union}
\newacronym{JSDM}{JSDM}{joint spatial division multiplexing}
\newacronym{KKT}{KKT}{Karush-Kuhn-Tucker}
\newacronym{LM}{LM}{latency minimization}
\newacronym{LMMSE}{LMMSE}{linear minimum mean square error}
\newacronym{LOS}{LOS}{line-of-sight}
\newacronym{LP-MMSE}{LP-MMSE}{local partial-MMSE}
\newacronym{LP-ZF}{LP-ZF}{local partial zero-forcing}
\newacronym{LS}{LS}{least squares}
\newacronym{MAP}{MAP}{maximum a posteriori}
\newacronym{MAPRT}{MAPRT}{maximum a posteriori ratio test}
\newacronym{MF}{MF}{matched filter}
\newacronym{MGF}{MGF}{moment generating function}
\newacronym{MIMO}{MIMO}{multiple-input multiple-output}
\newacronym{ML}{ML}{maximum likelihood}
\newacronym{MMSE}{MMSE}{minimum mean square error}
\newacronym{mMTC}{mMTC}{massive machine-type communication}
\newacronym{mmWave}{mmWave}{millimeter-wave}
\newacronym{MRC}{MRC}{maximum ratio combining}
\newacronym{MRT}{MRT}{maximal ratio transmission}
\newacronym{MS}{MS}{mobile station}
\newacronym{MSB}{MSB}{maximum signal-to-leakage-plus-noise ratio beamformer}
\newacronym{MSE}{MSE}{mean square error}
\newacronym{MTC}{MTC}{machine-type communication}
\newacronym{MUSIC}{MUSIC}{multiple signal classification}
\newacronym{NCB}{NCB}{normalized conjugate beamforming}
\newacronym{NLOS}{NLOS}{non-line-of-sight}
\newacronym{NMF}{NMF}{normalized matched filter}
\newacronym{NMSE}{NMSE}{normalized mean square error}
\newacronym{NR}{NR}{new radio}
\newacronym{OFDM}{OFDM}{orthogonal frequency division multiplexing}
\newacronym{PSO}{PSO}{particle swarm optimization}
\newacronym{PBD}{PBD}{pilot-based detection}
\newacronym{pdf}{pdf}{probability density function}
\newacronym{P-MAPRT}{P-MAPRT}{partial MAPRT}
\newacronym{P-MMSE}{P-MMSE}{partial MMSE}
\newacronym{PSB}{PSB}{pseudobinary}
\newacronym{QoS}{QoS}{quality of service}
\newacronym{QSS}{QSS}{quasi-static scenario}
\newacronym{RB}{RB}{resource block}
\newacronym{RCRLB}{RCRLB}{root CRLB}
\newacronym{RCS}{RCS}{radar cross-section}
\newacronym{RCUB}{RCUB}{random coding union bound}
\newacronym{RF}{RF}{radio frequency}
\newacronym{RHS}{RHS}{right hand side}
\newacronym{rms}{rms}{root mean square}
\newacronym{RMSE}{RMSE}{root mean square error}
\newacronym{ROC}{ROC}{receiver operating characteristic}
\newacronym{RRH}{RRH}{remote radio head}
\newacronym{RZF}{RZF}{regularized zero-forcing}
\newacronym{SCM}{SCM}{spatial channel model}
\newacronym{SCSI}{SCSI}{statistical channel state information}
\newacronym{SE}{SE}{spectral efficiency}
\newacronym{SEB}{SEB}{statistical eigen beamformer}
\newacronym{SIC}{SIC}{successive interference cancellation}
\newacronym{SINR}{SINR}{signal-to-interference-plus-noise ratio}
\newacronym{SLNR}{SLNR}{signal-to-leakage-plus-noise ratio}
\newacronym{SNN}{SNN}{scaled nearest-neighbor}
\newacronym{SNR}{SNR}{signal-to-noise ratio}
\newacronym{SPS}{SPS}{single phase shifter}
\newacronym{SVD}{SVD}{singular value decomposition}
\newacronym{TDD}{TDD}{time division duplex}
\newacronym{TS}{TS}{time slot}
\newacronym{UAD}{UAD}{user activity detection}
\newacronym{UAV}{UAV}{unmanned aerial vehicle}
\newacronym{UC}{UC}{user-centric}
\newacronym{UL}{UL}{uplink}
\newacronym{UDN}{UDN}{ultra dense network}
\newacronym{ULA}{ULA}{uniform linear array}
\newacronym{UMi}{UMi}{urban micro}
\newacronym{UPA}{UPA}{uniform planar array}
\newacronym{URLLC}{URLLC}{ultra-reliable low latency communication}
\newacronym{ZF}{ZF}{zero-forcing}

\makeatletter

\patchcmd{\@maketitle}
    {{\receivedfont \ifx\@receiveddate\@empty\else Received\ \@receiveddate\fi\ifx\@revised\@empty\else;\ revised\ \@reviseddate\fi\ifx\@accepteddate\@empty\else;\ accepted\ \@accepteddate\fi\ifx\@publisheddate\@empty\else; Date of publication\nobreakspace\@publisheddate\fi\ifx\@currentdate\@empty\else;\space date of current version\nobreakspace\@currentdate\fi.\space\ifx\@editor\@empty\else\@editor\fi\par}}
    {}
    {}
    {\PackageWarning{arXiv}{Unable to remove publication dates}}

\apptocmd{\ps@plain}{%
    \def\@oddfoot{\hfill{\rffont\thepage}}%
    \def\@evenfoot{{\rffont\thepage}\hfill}%
}{}{}

\apptocmd{\ps@headings}{%
    \def\@oddfoot{\hfill{\rffont\thepage}}%
    \def\@evenfoot{{\rffont\thepage}\hfill}%
}{}{}

\makeatother

\def\OJlogo{}

\begin{document}

\receiveddate{}
\reviseddate{}
\accepteddate{}
\publisheddate{}
\currentdate{}
\doiinfo{}

\title{Joint Detection and Localization of Moving Targets in Scalable Cell-Free Massive MIMO-OFDM ISAC}

\author{GUILLEM~FEMENIAS\IEEEauthorrefmark{1,2} \IEEEmembership{(Senior~Member, IEEE)}, SERGI~LIESEGANG\IEEEauthorrefmark{1,2}\IEEEmembership{(Member, IEEE)}, STEFANO~BUZZI\IEEEauthorrefmark{3,4}\IEEEmembership{(Fellow, IEEE)}, AND FELIP~RIERA-PALOU\IEEEauthorrefmark{1,2}\IEEEmembership{(Senior~Member, IEEE)}}
\affil{SECOM Group, University of the Balearic Islands, 07122 Palma, Spain}
\affil{Artificial Intelligence Research Institute (IAIB), University of the Balearic Islands, 07122 Palma, Spain}
\affil{Department of Electrical and Information Engineering, University of Cassino and Southern Lazio, 03043 Cassino, Italy}
\affil{Consorzio Nazionale Interuniversitario per le Telecomunicazioni (CNIT), 43124 Parma, Italy}
\corresp{CORRESPONDING AUTHOR: Guillem~Femenias (e-mail: guillem.femenias@uib.es).}
\authornote{The authors acknowledge support from project PID2023-147305OB-C33 (SOFIA-WIND) funded by MICIU/AEI/10.13039/501100011033 and ERDF, EU. \newline This work has been submitted to the IEEE for possible publication. Copyright may be transferred without notice, after which this version may no longer be accessible.}

\markboth{Joint Detection and Localization of Moving Targets in Scalable Cell-Free Massive MIMO-OFDM ISAC}{Femenias \textit{et al.}}

\begin{abstract}
This paper addresses the joint detection and localization of moving targets in scalable cell-free massive multiple-input multiple-output (CF-mMIMO) systems employing orthogonal frequency-division multiplexing (OFDM). A user- and target-centric architecture is considered, in which distributed access points (APs) jointly serve the communication users while selected subsets of transmitting and sensing APs illuminate a sensing region and collect the resulting echoes. We develop maximum a posteriori ratio test (MAPRT) and generalized likelihood ratio test (GLRT) formulations to jointly decide whether a target is present and estimate its three-dimensional position and velocity under residual clutter. A conditional Cram\'er--Rao lower bound (CRLB) is also derived to characterize the attainable estimation accuracy. The resulting six-dimensional search is handled by particle swarm optimization (PSO) followed by a quasi-Newton refinement using the Broyden--Fletcher--Goldfarb--Shanno (BFGS) method. The sensing framework is integrated with scalable payload and sensing precoders and a fractional power-allocation strategy that balances both services. Numerical results show that a suitable power split retains about 93\% of the maximum spectral efficiency while keeping the median root CRLB below 5~cm for horizontal position and 2.5~cm/s for horizontal velocity. The vertical bounds are between five and six times larger and are governed by the spread of AP heights. Lacking prior statistics of the clutter roughly doubles the bounds. For a weak target at a 1\% false-alarm probability, the PSO-based search raises the detection probability from 0.44, obtained by testing only the region centroid, to 0.74.
\end{abstract}


\maketitle

\section{INTRODUCTION}
\label{sec:introduction}

\subsection{CONTEXT AND MOTIVATION}

\Gls{ISAC} is widely regarded as one of the defining innovations of \gls{6G} wireless networks. Rather than treating radio sensing as an external service supported by dedicated spectrum and hardware, \gls{ISAC} turns the communication infrastructure itself into a distributed source of environmental information. The same transmitted signals, antenna arrays, bandwidth, and processing resources can then support data delivery while detecting, localizing, and tracking objects in the surrounding environment. This convergence is expected to improve the use of spectrum and hardware and, perhaps more importantly, to give future networks a degree of situational awareness that is absent from conventional communication systems. Such awareness is central to many of the applications usually associated with \gls{6G}, including cooperative mobility, industrial automation, digital twins, smart infrastructure, and low-altitude monitoring \cite{Liu2022TowardDualFunctional6G,GonzalezPrelcic2024ISACRevolution}.

A second major change in \gls{6G} wireless systems concerns the network architecture. User-centric \gls{CF-mMIMO}, also called user-centric distributed MIMO, replaces rigid cell boundaries with a dense fabric of geographically distributed \glspl{AP} connected to one or more central processing units. Each \gls{MS} is served by a suitable subset of nearby \glspl{AP}, and this serving cluster may change with propagation conditions and network load. Beyond improving coverage uniformity, this architecture shortens the typical access distance, provides macro-diversity against shadowing and blockage, and enables exploitation of many spatially separated antennas without concentrating all radio-frequency chains at a single site. User-centric clustering also offers a practical route to scalability: the processing and fronthaul load associated with a given \gls{MS} can remain bounded as the network grows. These technical and operational advantages make \gls{CF-mMIMO} one of the strongest candidates for a disruptive \gls{6G} radio-access architecture \cite{Buzzi2026DisruptiveCellFree}.

The combination of \gls{ISAC} and \gls{CF-mMIMO} is especially compelling. From a sensing perspective, the \glspl{AP} do not observe the scene from a single location; they illuminate and receive echoes from different directions and propagation distances. This multistatic geometry brings spatial diversity, mitigates blind spots and unfavorable viewing angles, and can improve the resolution and robustness of target detection and localization. It also permits the sensing function to be organized in a target-centric manner. Different, possibly overlapping, clusters of transmitting and receiving \glspl{AP} may monitor several areas at the same time, while the remaining \glspl{AP} continue serving the communication users. Moreover, assigning separate \glspl{AP} to transmission and echo reception can avoid the severe self-interference associated with full-duplex monostatic operation. These ideas underlie recent scalable \gls{CF-mMIMO} \gls{ISAC} architectures, in which user-centric communication clusters coexist with sensing clusters tailored to the areas or targets of interest \cite{Femenias25,Femenias25_HWI,Buzzi2024ScalabilityImplementationCellFreeISAC}.

These advantages entail substantial technical challenges. The useful echo depends jointly on the positions of the transmitting \gls{AP}, the target, and the receiving \gls{AP}, and target motion introduces link-dependent Doppler shifts. The communication payload, dedicated sensing symbols, static clutter, target \gls{RCS}, and imperfectly known propagation channels all contribute to the received samples, while the fronthaul load and the cost of searching over the target state must remain compatible with a scalable implementation. A perceptive \gls{CF-mMIMO} network should thus decide whether a moving target is present and infer its position and velocity from the same wideband observations.

\subsection{BACKGROUND AND STATE OF THE ART}

The convergence of sensing and communication has generated a broad literature, ranging from waveform and beamforming design to information-theoretic limits and sensing-assisted communication. The surveys in \cite{Liu2022TowardDualFunctional6G,GonzalezPrelcic2024ISACRevolution} provide complementary views of this evolution and of the role expected for \gls{ISAC} in \gls{6G}. Early massive-MIMO work already showed that a large antenna array can support communication and radar sensing with limited mutual interference \cite{Buzzi2019MassiveMIMOJointSensing}. Moving from a co-located array to a distributed network, however, changes both the available sensing geometry and the implementation constraints. The recent survey in \cite{Galappaththige2025CellFreeISACSurvey} organizes the emerging \gls{CF-mMIMO}-based \gls{ISAC} literature around performance analysis, resource allocation, security, and user/target-centric operation, and identifies synchronization, multitarget processing, interference management, and fronthaul capacity as central open issues. A broader network-level perspective, including different forms and degrees of cooperation among sensing nodes, is developed in \cite{Meng2025CooperativeISACNetworks}.

Among the first explicit realizations of user-centric \gls{CF-mMIMO} with an \gls{OFDM} waveform, \cite{Chu2023UserCentricCellFreeOFDM} derives transmit and receive processing for simultaneous downlink communication and radar sensing. The analysis yields communication \gls{SINR} and radar \gls{SNR} expressions and quantifies how power split and AP density affect both metrics. The work thus establishes the feasibility of \gls{OFDM}-based cell-free sensing; however, it emphasizes system-level \gls{SNR} and communication performance rather than estimating an unknown target state.

Scalability was explicitly addressed in \cite{Buzzi2024ScalabilityImplementationCellFreeISAC}, where target-centric AP selection on top of a user-centric communication architecture is developed, and practical aspects such as area scanning, fronthaul load, multiple sensing regions, and low-complexity matched-filter or zero-forcing processing are discussed. In \cite{Femenias25}, scalable payload and sensing precoders are combined with fractional power allocation, and partial \gls{MAP}-ratio detectors are derived using clutter and statistical radar-cross-section information. This work is extended in \cite{Femenias25_HWI} to residual transmitter and receiver hardware impairments. Both contributions focus on deciding target presence at candidate sensing locations; they do not jointly infer the continuous position and velocity of an unknown moving target.

Several papers study how the distributed architecture should be exploited at the transmitter. Reference \cite{Demirhan2025CellFreeISACBeamforming} formulates communication-prioritized, sensing-prioritized, and joint beamforming strategies for multistatic \gls{CF-mMIMO}-based \gls{ISAC} and optimizes the resulting sensing \gls{SNR} and communication performance. Reference \cite{Mao2024CommunicationSensingRegion} accounts for channel-estimation error and uncertainty in the target location, defines a three-dimensional (3D) communication-sensing region, and traces its boundary using block-coordinate and successive convex optimization. In \cite{Liu2024CooperativeCellFreeModeSelection}, the authors jointly select each base station's transmit/receive operating mode and design the associated transmit beamformers and receive filter to maximize sensing \gls{SINR} subject to communication requirements.

The high computational cost of such designs has motivated alternative optimization and learning tools. In \cite{Zargari2025ObliqueManifoldBeamforming}, the authors develop a fast complex-oblique-manifold algorithm to maximize the downlink sum rate while satisfying sensing gain and per-\gls{AP} power constraints. A learning-based approach is proposed in \cite{Demirhan2024LearningBeamforming}, where a heterogeneous graph neural network learns joint beamforming policies that generalize across different numbers of \glspl{AP} and users. Although these methods address the important problem of scalable resource design, they model sensing through \gls{SNR}, gain, or beam-pattern requirements rather than as an explicit joint detection and state-estimation problem.

Related distributed-antenna studies have explored further design dimensions. In \cite{Xu2023DistributedAntennaISAC}, each frame is divided into communication and sensing phases, whose durations, information beamformers, and sensing covariance matrices are jointly optimized under finite-fronthaul and quality-of-service constraints. Privacy implications of multistatic cell-free sensing are examined in \cite{DaSilva2023MultistaticCellFreePrivacy}, showing that a communication user may infer target information from the precoded waveform. Mobility is considered in \cite{Zhong2025UAVCellFreeISAC}, combining sensing-based user tracking with joint optimization of \gls{UAV} trajectories and beamforming. Robustness to time-synchronization errors is addressed in \cite{Xiu2026MovableAntennaSynchronization} through a movable-antenna-enabled CF-mMIMO-based ISAC architecture, a worst-case \gls{CRLB}, and joint optimization of beamforming and antenna positions.

Multitarget operation and network scalability form another active branch of the literature. In \cite{Elfiatoure2025MultipleTargetDetection}, APs are assigned to communication or sensing modes for several sensing zones, and closed-form expressions are derived for \gls{SE} and the mainlobe-to-average-sidelobe ratio. Although the terminology suggests detection, the main sensing performance measure is a transmit-side spatial metric rather than a likelihood test applied to received echoes. A more explicit echo-processing framework is proposed in \cite{Liesegang2026ScalableMultiTargetFramework}, which combines GLRT-based target detection and tracking with scalable \gls{AP}-user and \gls{AP}-target association and fractional power control. This framework is aligned with the present paper, although target management is organized around multiple sensing regions and prior tracking information rather than direct joint estimation of continuous 3D position and velocity from a wideband \gls{OFDM} signal model.

Other works isolate the role played by the network geometry. Using stochastic geometry, \cite{Meng2025NetworkLevelISACAntennaTopologies} investigates how a fixed antenna budget should be distributed across different sites. The resulting \gls{AoA}, time-of-flight (TOF), and hybrid-sensing \gls{CRLB} expressions expose the trade-off between the array gain available at each site and the geometric diversity provided by multiple sites. A complementary comparison between co-located multicell and scalable cell-free OFDM deployments is presented in \cite{Darabi2026ColocatedDistributedOFDMISAC}. Under a common system model, that work derives a GLRT and sensing \gls{SNR} expressions and shows that distributed antennas generally provide more robust sensing when the transmit resources or antenna elements are spread over the coverage area. These results clarify the sensing benefits of cell-free geometry, but they do not address continuous joint position-velocity estimation.

The works most directly related to moving-target parameter estimation follow two approaches. In \cite{Zhang2025CooperativeOFDMLocalization}, 5G NR \gls{OFDM} communication signals are reused for cooperative sensing. Delay and Doppler information are first extracted from the received observations, after which target locations are estimated from the resulting range measurements. Although the method demonstrates the localization gain enabled by cooperation, it follows a two-stage pipeline and does not combine target-presence testing with joint position and velocity estimation. Joint location and velocity estimation in cell-free \gls{OFDM} is considered in \cite{Wang2026CooperativeLocalizationVelocity}, where distributed vector-quantized variational autoencoders compress locally received observations before regression at the central processor. The results demonstrate a substantial reduction in fronthaul signaling, whereas the present work adopts a model-based likelihood formulation with explicit nuisance-parameter treatment and an analytical estimation bound. Joint detection and localization of moving targets has also been studied for multi-cell \gls{ISAC} systems in \cite{Zhang26_OFDM_ISAC}, where the baseband signals of all nodes are processed jointly and a \gls{CRLB} is derived as a benchmark. In contrast, this paper considers a scalable cell-free architecture with user- and target-centric \gls{AP} clusters.

In a parallel study \cite{darabi2026joint3D}, joint target detection and 3D position-velocity estimation are addressed via two \gls{GLRT} formulations that differ in their assumptions about the clutter channel. That work investigates the relationship between the rank of the transmitted signal matrix and the sensing degrees of freedom preserved after clutter cancellation, as well as the impact of network geometry and dedicated sensing streams on sensing performance. This paper instead focuses on exploiting sensing observations distributed across multiple resource blocks and time slots, deriving the conditional \glspl{CRLB}, and integrating joint detection and estimation with scalable precoding and power allocation strategies.

\subsection{RESEARCH GAP AND CONTRIBUTIONS}

The preceding literature reveals substantial progress, but also a gap at the intersection of four requirements. First, the architecture should remain scalable on both the communication and sensing sides, calling for user-centric and target-centric \gls{AP} clusters rather than network-wide processing by every \gls{AP}. Second, the sensing model should retain the delay and Doppler structure of wideband \gls{OFDM} observations, since these dimensions carry complementary information about target position and motion. Third, detection and estimation should be treated jointly: the receiver must test for target presence while target position, velocity, \gls{RCS}, and clutter contributions are unknown. Finally, the sensing task should coexist with a communication precoder and power-allocation rule whose effect on users can be quantified.

Existing studies address only a subset of these requirements. Beamforming and resource-allocation papers often presume a known target location and optimize a proxy such as sensing \gls{SNR}, array gain, or \gls{CRLB}. Likelihood-based scalable detectors test candidate regions without estimating the full target state, and cooperative localization methods generally separate delay/Doppler extraction from localization or rely on learned regression. To the best of our knowledge, a model-based framework unifying scalable \gls{CF-mMIMO} operation, target detection, and continuous 3D position and velocity estimation has not yet been sufficiently addressed. 

This paper fills this gap by integrating model-based joint target detection and 3D position–velocity estimation into a scalable \gls{CF-mMIMO}-\gls{OFDM} architecture that exploits sensing observations across multiple resource blocks and time slots. Its contributions may be summarized as follows:

\begin{enumerate}
    \item We develop a scalable user- and target-centric \gls{CF-mMIMO}-\gls{OFDM} ISAC model in which distributed communication APs jointly serve the MSs, a selected subset illuminates the sensing region, and dedicated sensing APs collect echoes. The model preserves link-dependent bistatic delays and Doppler shifts generated by a target with unknown 3D position and constant 3D velocity, accounting for the communication signal, dedicated sensing symbols, residual clutter, and random \gls{RCS}.

    \item Based on this model, we formulate two joint detection and estimation strategies. The \gls{MAPRT} exploits prior distributions of the target response and clutter coefficients, whereas the \gls{GLRT} treats these quantities as deterministic nuisance parameters. In both cases, the presence decision is coupled to estimating the six-dimensional (6D) position-velocity vector rather than being performed at a predetermined target location.

    \item We derive a conditional \gls{CRLB} for jointly estimating target position and velocity. The bound accounts for nuisance parameters via the corresponding information matrix and Schur complement, providing a geometry- and waveform-aware benchmark for the accuracy achievable by the considered distributed sensing configuration.

    \item We propose a computationally tractable approach to the 6D position-velocity estimation problem by combining \gls{PSO} with \gls{BFGS} refinement. PSO provides a suitable initial estimate without requiring an exhaustive multidimensional grid search, while \gls{BFGS} then exploits gradient information to improve it.

    \item We integrate the sensing receiver with scalable downlink transmission. We obtain the payload precoder from uplink-improved partial-MMSE processing, while directing the sensing beam toward the sensing region centroid and projecting it onto the null space of the affected users' channels. A fractional power-allocation rule then balances payload and sensing transmission without requiring network-wide optimization.

    \item We characterize the sensing-communication trade-off and the influence of system geometry, time-frequency resources, and prior statistical information through the derived conditional \gls{CRLB} and achievable \gls{DL} \gls{SE}. We also quantify the importance of statistically characterizing the residual clutter and the detection and localization gains of \gls{PSO} initialization followed by \gls{BFGS} refinement over centroid-based initialization.
\end{enumerate}

\subsection{PAPER ORGANIZATION AND NOTATION}

The remainder of the paper is organized as follows. Section~II introduces the scalable \gls{CF-mMIMO}-\gls{OFDM} network, the frame structure, and the communication, clutter, and target-response channel models. Section~III summarizes the uplink communication phase and the channel information used by the subsequent downlink design. Section~IV describes the downlink ISAC signal model, derives the MAPRT and GLRT formulations, obtains the conditional CRLB, and presents the low-complexity position-velocity estimation procedure. Section~V develops the payload and sensing precoders and the fractional downlink power-allocation strategy. Section~VI reports and discusses the numerical results, while, finally, Section~VII concludes the paper.

Throughout the paper, boldface lower- and upper-case symbols denote vectors and matrices, respectively. The transpose, Hermitian transpose, expectation, and Euclidean norm are denoted by $(\cdot)^{\mathsf T}$, $(\cdot)^{\mathsf H}$, $\mathbb{E}\{\cdot\}$, and $\lVert\cdot\rVert$, respectively; $\mathcal{CN}(\boldsymbol{\mu},\bs{C})$ denotes a circularly symmetric complex Gaussian distribution with mean $\boldsymbol{\mu}$ and covariance matrix $\bs{C}$.

\section{SYSTEM MODEL}
\label{sec:System_channel_model}

A \gls{CF-mMIMO}-\gls{OFDM}-based \gls{ISAC} framework is considered, where $M_T$ geographically distributed \glspl{AP}, each equipped with $N$ antennas, cooperate to support joint communication and sensing. The \glspl{AP} are fully synchronized and connected to a \gls{CPU} via fronthaul links, enabling the simultaneous service of $K$ single-antenna \glspl{MS}, indexed by $\mathcal{K}=\{1,\ldots,K\}$, and the sensing of a designated sensing region that may contain a moving target with unknown location and velocity. Within the ensemble of $M_T$ \glspl{AP}, a subset of $L$ nodes, indexed by $\mathcal{L}=\{1,\ldots,L\}$, operates exclusively as sensing receivers, referred to as sensing \glspl{AP}. The remaining $M = M_T - L$ \glspl{AP}, indexed by $\mathcal{M}=\{1,\ldots,M\}$, act as \gls{ISAC} transmitters and are referred to as communication \glspl{AP}. Among them, a subset of $C$ \glspl{AP}, indexed by $\mathcal{C}\subseteq \mathcal{M}$, transmits dedicated sensing sequences toward the designated sensing region. These sequences are superimposed on the communication waveform and share the same time–frequency resources, enabling waveform-level integration of sensing and communication.

In contrast to non-scalable \gls{CF-mMIMO}-based \gls{ISAC} implementations, such as \cite{Behdad22,Behdad24}, where all communication \glspl{AP} jointly serve all \glspl{MS} and simultaneously participate in sensing the potential target, this work adopts a scalable, user- and target-centric architecture. In particular, each \gls{MS} $k\in\mathcal{K}$ is supported only by a carefully selected subset $\mathcal{M}_k\subseteq \mathcal{M}$ of $M_k \leq M$ communication \glspl{AP}, as detailed in \cite[Subsection 4.4]{Demir21}. Likewise, the subsets $\mathcal{C}$ and $\mathcal{L}$ of communication and sensing \glspl{AP} are chosen to ensure surveillance coverage of the sensing region. By restricting \gls{AP} participation to these tailored subsets, the proposed framework achieves scalability while avoiding the excessive computational burden and signaling overhead inherent to non-scalable all-\gls{AP} designs.

\begin{figure*}[t!]
   \centering
   \includegraphics[width=0.95\linewidth]{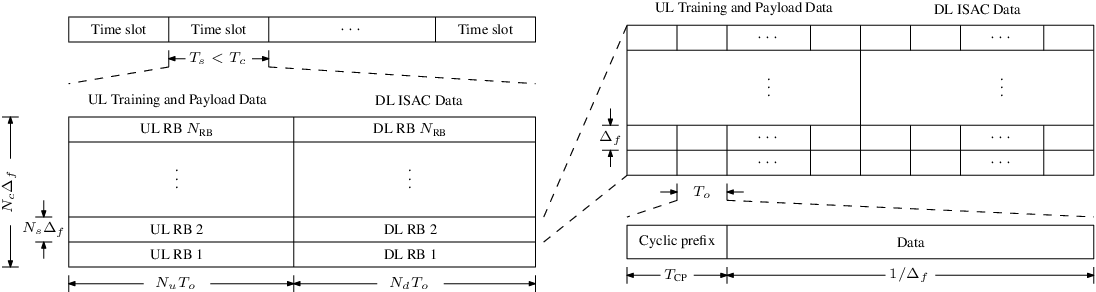}
   \caption{TDD frame structure of the CF-mMIMO-OFDM-based ISAC system.}
   \label{fig:TDD_frame_OFDM}
\end{figure*}

As shown in Fig. \ref{fig:TDD_frame_OFDM}, the proposed \gls{CF-mMIMO}-\gls{OFDM}-based \gls{ISAC} system operates in \gls{TDD} mode and is assumed to employ $N_c$ \emph{useful} subcarriers with subcarrier spacing $\Delta_f$. Transmissions are organized in \glspl{TS} of duration $T_s$. Each \gls{TS} is further divided into two phases: the \gls{UL} phase (containing the \gls{UL} training and \gls{UL} payload data transmission subphases) and the \gls{DL} \gls{ISAC} phase. During the \gls{UL} and \gls{DL} \gls{ISAC} phases, as shown in Fig. \ref{fig:TDD_frame_OFDM}, grids of $N_s\times N_u$ and $N_s\times N_d$ frequency-time resources are organized in \gls{UL} and \gls{DL} \glspl{RB}, respectively, with $N_s$ denoting the number of subcarriers per \gls{RB}. The total number of \gls{UL} and \gls{DL} \glspl{RB} per \gls{TS} is equal to $N_{\text{RB}}=N_c/N_s$, and all the symbols located on the $N_c$ frequency resources (i.e., subcarriers) of a particular time resource on all \glspl{RB} are simultaneously multiplexed on an \gls{OFDM} symbol. That is, on a particular \gls{TS} $r_t$ of duration $T_s$, the system transmits $N_u$ \gls{OFDM} symbols in the \gls{UL} and $N_d$ \gls{OFDM} symbols in the \gls{DL}. Each \gls{OFDM} symbol, with period $T_o=T_s/(N_u+N_d)$, is formed by putting together a \gls{CP} of duration $T_{\text{CP}}$, assumed to be longer than the maximum channel multipath delay to avoid inter-\gls{OFDM} block interference (also known as intersymbol interference (ISI)), and a data part of duration $T=1/\Delta_f$. Thus, an \gls{RB}-\gls{TS} pair, comprising the UL and DL RBs that occupy the same $N_s$ subcarriers within a TS, spans a bandwidth $B_s=N_s\Delta_f$ and a duration $T_s$. 

During the \gls{UL} training subphase, the \glspl{MS} transmit pilot sequences to the communication \glspl{AP}, which subsequently perform channel estimation. The resulting channel estimates are then used to design the \gls{UL} combining vectors for processing the payload transmission and decoding the symbols transmitted by the \glspl{MS}\footnote{\gls{UL} payload decoding is not fully addressed in this work, as it is not affected by the \gls{ISAC} operation.}. The same channel estimates, together with the corresponding \gls{UL} combiners, are further employed to construct the \gls{DL} precoding schemes, including the computation of power allocation coefficients, for joint transmission of communication data and sensing waveforms during the \gls{DL} \gls{ISAC} phase. In this phase, the communication \glspl{AP} send payload data to the \glspl{MS}, while the sensing \glspl{AP} exploit the same signals to jointly detect the presence or absence of a target within the designated sensing region and, if detected, estimate its position and velocity.

To clarify the mathematical notation used in the following sections, a particular frequency-time resource is indexed as $[r_f,r_t,z_f,z_t]$, where $r_f \in \{1,\ldots,N_{\text{RB}}\}$ denotes the \gls{RB}, starting from the \gls{RB} containing the lowest-frequency subcarriers and progressing to the \gls{RB} containing the highest-frequency subcarriers, of a particular \gls{TS} $r_t \in \{1,\ldots,N_{TS}\}$. The index $z_f \in \{1,\ldots,N_s\}$ denotes the subcarrier within the corresponding \gls{RB} and \gls{TS}, ordered in ascending frequency, and $z_t \in \{1,\ldots,N_u+N_d\}$ denotes the \gls{OFDM} symbol to which this particular time–frequency resource is mapped. To simplify notation, the index $r=(r_t-1) N_{\text{RB}}+r_f \in \{1,\ldots,N_{\text{RB}} N_{TS}\}$ can be used to refer to any of the \gls{RB}-\gls{TS} pairs under consideration, and the index $z=(z_t-1)N_s+z_f \in\mathcal{Z}=\{1,\ldots,N_s(N_u+N_d)\}$ can be used to refer to any of the frequency-time resources of a particular \gls{RB}-\gls{TS} pair. In particular, note that the values of the indexes $r_f$, $r_t$, $z_f$, and $z_t$ can be straightforwardly obtained from the indexes $r$ and $z$ as $r_f=\left((r-1)\!\! \mod \!N_\text{RB}\right) + 1$, $r_t=\left\lfloor\frac{r-1}{N_{\text{RB}}}\right\rfloor+1$, $z_f=\left((z-1)\!\! \mod \!N_s\right) + 1$, and $z_t=\left\lfloor\frac{z-1}{N_s}\right\rfloor+1$. Furthermore, note that the subcarrier frequency and the symbol starting time\footnote{Although the system bandwidth comprises both useful and null subcarriers, for ease of notation and without loss of essential generality, only the useful subcarriers are considered in this work. Moreover, we define the reference time instant $t=0$ as the beginning of the first time slot under consideration, corresponding to $r_t=1$.} associated with frequency-time resource $z$ within the \gls{RB}-\gls{TS} pair $r$ can be expressed as
\begin{equation}
   f_r(z) = f_r + \left(z_f-\frac{1}{2}\right)\Delta_f - \frac{B_s}{2},
\end{equation}
and
\begin{equation}
   t_r(z) = t_r+(z_t-1)T_o,
\end{equation}
respectively, where, for convenience, the central frequency and starting time of the $r$-th \gls{RB}-\gls{TS} pair are defined as
\begin{equation}
   f_r = f_0 - \frac{N_{\text{RB}}B_s}{2} + \left(r_f-\frac{1}{2}\right)B_s,
\end{equation}
and
\begin{equation}
   t_r = (r_t-1) T_s,
\end{equation}
respectively, with $f_0$ denoting the carrier frequency.

\subsection{CHANNEL MODELS}
\label{subsec:Channel_model}

In the proposed \gls{CF-mMIMO}-\gls{OFDM} \gls{ISAC} system, three types of propagation channels must be mathematically modeled to design and analyze system performance. These correspond to the channels between communication \glspl{AP} and \glspl{MS}, the channels between communication \glspl{AP} and sensing \glspl{AP} in the absence of the target (referred to as the \gls{NLOS} component), and the channels between communication \glspl{AP} and sensing \glspl{AP} established through the target (referred to as the \gls{LOS} component). Since a wideband \gls{CF-mMIMO}-\gls{OFDM} system is considered, all channels experience spatially correlated doubly selective fading, resulting in both temporal and frequency variations of the channel response \cite{Rappaport10}. As shown in \cite{Femenias22}, this doubly selective behavior can be rigorously incorporated into the design of \gls{CF-mMIMO}-\gls{OFDM} systems, albeit at the cost of substantially increased analytical and computational complexity. However, when attention is restricted to practically relevant environments characterized by low or moderate temporal and/or frequency selectivity, simplified channel models may be adopted that enable accurate yet tractable analysis and system design. Accordingly, as is customary in the massive MIMO-\gls{OFDM} literature and to maintain analytical tractability, a block-fading model is assumed whereby the propagation channels between \glspl{AP} and users, as well as the \gls{NLOS} components of the channels between \glspl{AP}, are considered constant within each \gls{RB}-\gls{TS} pair and varying across different \gls{RB}-\gls{TS} pairs. Specifically, the corresponding channel responses are regarded as virtually flat over each \gls{RB}-\gls{TS} pair, since $B_s$ and $T_s$ are smaller than the channel coherence bandwidth $B_c$ and coherence time $T_c$, respectively\footnote{In typical sub-6 GHz propagation environments, the bandwidth $B_s$ occupied by an \gls{RB} is well below the coherence bandwidth determined by the root mean square (RMS) delay spread of the channel, leading to negligible frequency variation across its subcarriers. Likewise, the \gls{RB} duration $T_s$ is typically shorter than the channel coherence time $T_c$ under moderate mobility, implying negligible temporal variation within the block. Hence, the channel can be accurately modeled as constant over the time–frequency extent of one \gls{RB}-\gls{TS} pair, despite the inherently doubly selective nature of wideband propagation channels.}. Moreover, appropriate simplified correlation models capture frequency-time variations across different \gls{RB}-\gls{TS} pairs. In contrast, the doubly selective nature of the \gls{LOS} components of the channels between \glspl{AP} and the target (when present) is explicitly preserved, since joint target detection and localization fundamentally rely on exploiting the delay- and Doppler-induced selectivity.

\subsubsection{COMMUNICATION CHANNEL MODEL}

To capture diverse propagation conditions, we adopt a spatially correlated Ricean fading channel model with random phase shifts, similar to that in \cite{Ozdogan19}, to characterize the propagation channels between the \glspl{MS} and the communication \glspl{AP}. Under this model, the channel vector between the $k$-th \gls{MS} and the $m$-th communication \gls{AP} over \gls{RB}-\gls{TS} pair $r$ is given by
\begin{equation}
   \bs{h}_{mkr}=\bs{h}_{mkr}^{\LOS} + \bs{h}_{mkr}^{\NLOS},
\label{eq:h_mkr}
\end{equation}
where $\bs{h}_{mkr}^{\LOS}$ and $\bs{h}_{mkr}^{\NLOS}$ represent the \gls{LOS} and \gls{NLOS} components, respectively. These are defined as\footnote{Although the propagation gain and array response vector, as well as the spatial correlation matrices characterizing the antenna arrays, depend on frequency and, consequently, on the subcarrier over which a symbol is transmitted, it is assumed in this paper, consistent with common practice in the literature on this topic, that the transmission bandwidth is sufficiently small relative to the carrier frequency (i.e., $B \ll f_0$) such that these parameters remain approximately constant across the entire system bandwidth.}
\begin{equation}
\bs{h}_{mkr}^{\LOS}=\sqrt{\frac{\beta_{mk} K_{mk}}{K_{mk}+1}}e^{j\zeta_{mkr}}{\bs{a}_C}_{mk},
\label{eq:h_mkr_LOS}
\end{equation}
and
\begin{equation}
   \bs{h}_{mkr}^{\NLOS}=\sqrt{\frac{\beta_{mk}}{K_{mk}+1}}{\bs{C}_C}_{mk}^{1/2}\bs{q}_{mkr},
\label{eq:h_mkr_NLOS}
\end{equation}
where $\beta_{mk}$ is the average channel gain, $K_{mk}$ is the Ricean $K$-factor\footnote{Note that when $K_{mk}=0$, the channel $\bs{h}_{mkr}$ contains only the \gls{NLOS} component, whereas for $K_{mk}>0$ it includes both \gls{LOS} and \gls{NLOS} components, with their relative powers governed by the Ricean $K$-factor. We assign $K_{mk}$ according to a probabilistic \gls{LOS} model, which is detailed in the Numerical Results section for the considered scenario.}, $\zeta_{mkr}\sim\mathcal{U}(-\pi,\pi)$ is the random \gls{LOS} phase shift, ${\bs{a}_C}_{mk}=\bs{a}(\varphi_{mk},\vartheta_{mk})$ is the array response vector at azimuth and elevation angles $\varphi_{mk}$ and $\vartheta_{mk}$, with respect to (w.r.t.) its boresight, satisfying $\left\|{\bs{a}_C}_{mk}\right\|^2=N$, ${\bs{C}_C}_{mk}$ is the positive semidefinite spatial correlation matrix, normalized such that $\tr({\bs{C}_C}_{mk})=N$, and $\bs{q}_{mkr} \sim \mathcal{CN}(\bs{0}_N,\bs{I}_N)$.

Irrespective of the \gls{RB}-\gls{TS} pair under consideration, the spatial correlation matrix of the channel between the $k$-th \gls{MS} and the $m$-th communication \gls{AP} is
\begin{equation}
\begin{split}
  \boldsymbol{R}_{mk}=&\boldsymbol{R}_{mk}^{\LOS}+\boldsymbol{R}_{mk}^{\NLOS}\\
  =&\frac{\beta_{mk}K_{mk}}{K_{mk}+1}\boldsymbol{a}_{Cmk}\boldsymbol{a}_{Cmk}^{H}
  +\frac{\beta_{mk}}{K_{mk}+1}\boldsymbol{C}_{Cmk},
\end{split}
\label{eq:Rmk}
\end{equation}
with $\mathrm{tr}(\boldsymbol{R}_{mk})=N\beta_{mk}$. Across \gls{RB}-\gls{TS} pairs, the \gls{LOS} and \gls{NLOS} components behave differently. The \gls{LOS} component corresponds to a single propagation path whose phase rotates rapidly with frequency and time due to the propagation delay and Doppler shift. Hence, the phase shifts $\zeta_{mkr}$ can be modeled as independent across \gls{RB}-\gls{TS} pairs. In contrast, the \gls{NLOS} component results from the superposition of many scattered paths. Under the wide-sense stationary uncorrelated scattering hypothesis, with an exponentially decaying power delay profile and isotropic scattering, its frequency correlation can be captured by an exponential model and its temporal correlation by the classical Jakes model \cite{Rappaport10}:
\begin{equation}
  \mathbb{E}\left\{\boldsymbol{h}_{mkr}^{\mathrm{NLOS}}
  \left(\boldsymbol{h}_{mkr'}^{\mathrm{NLOS}}\right)^{H}\right\}
  =\rho_{rr'}\,\boldsymbol{R}_{mk}^{\mathrm{NLOS}},
\label{eq:corr_hNLOS}
\end{equation}
where
\begin{equation}
  \rho_{rr'}=e^{-|f_r-f_{r'}|/B_c}\,J_0\!\left(2\pi f_D|t_r-t_{r'}|\right).
\label{eq:rho_r_rp}
\end{equation}
Here, $B_c$ and $f_D$ denote the coherence bandwidth and the maximum Doppler frequency of the propagation scenario under consideration, respectively, and $J_0(\cdot)$ denotes the zeroth-order Bessel function of the first kind. 

\subsubsection{SENSING CHANNEL MODEL}

The propagation channels between the $m$-th communication \gls{AP} and the $l$-th sensing \gls{AP} are modeled assuming:
\begin{itemize}
   \item A \gls{LOS} path via the target exists if and only if both the $m$-th communication \gls{AP} and the $l$-th sensing \gls{AP} participate in sensing operations (i.e., $m\in \mathcal{C}$ and $l\in\mathcal{L}$) and the target is present. Otherwise, this \gls{LOS} path is absent. Since this research work focuses on the design of algorithms for the joint detection and localization of moving targets, it is essential to accurately model parameters describing this potential \gls{LOS} path such as azimuth and elevation angles, distances, propagation delays, and Doppler shifts as functions of the positions and orientations of the communication and sensing nodes, as well as of the location and velocity of the potential target. Accordingly, let the $m$-th communication \gls{AP} be located at ${\bs{p}_C}_m=[{x_C}_m\ {y_C}_m\ {z_C}_m]^T$ and equipped with an antenna array whose boresight has zero elevation angle and is oriented at azimuth angle ${\varphi_C}_m$. Similarly, let the $l$-th sensing \gls{AP} be located at ${\bs{p}_S}_l=[{x_S}_l\ {y_S}_l\ {z_S}_l]^T$ and equipped with an antenna array whose boresight has zero elevation angle and is oriented at azimuth angle ${\varphi_S}_l$. Furthermore, let the target be located at $\bs{p}_T=[x_T\ y_T\ z_T]^T$ at the beginning of the first time slot under consideration and move with constant velocity $\bs{v}_T=[v_x\ v_y\ v_z]^T$ over the considered time interval. Under this assumption, the target position corresponding to the $z$-th frequency-time resource of the $r$-th \gls{RB}-\gls{TS} pair can be expressed as
    \begin{equation}
    \begin{split}
       {\bs{p}_T}_r(z)=&\left[{x_T}_r(z)\ {y_T}_r(z)\ {z_T}_r(z)\right]^T\\
                      =&\bs{p}_T + \bs{v}_T t_r(z).
    \end{split}
    \end{equation}
   The azimuth and elevation angles between the communication \gls{AP} $m$ and the target are given by\footnote{$\varphi=\operatorname{atan2}(y,x)$ is defined as the unique angle $\varphi\in(-\pi,\pi]$ satisfying $\cos\varphi = x/\sqrt{x^2+y^2}$ and $\sin\varphi = y/\sqrt{x^2+y^2}$ for $(x,y)\neq(0,0)$.}
       \begin{equation}
       \begin{split}
          &{\varphi_{CT}}_m\left({\bs{p}_T}_r(z)\right)={\varphi_{CT}}_m\left(\bs{p}_T,\bs{v}_T,z\right) \\
          &\ =\operatorname{atan2}\!\left({y_T}_r(z)-{y_C}_m,\;{x_T}_r(z)-{x_C}_m\right)-{\varphi_C}_m,
       \end{split}
       \end{equation}
       and
       \begin{equation}
       \begin{split}
          &{\vartheta_{CT}}_m\left({\bs{p}_T}_r(z)\right)={\vartheta_{CT}}_m\left(\bs{p}_T,\bs{v}_T,z\right) \\
          &\qquad\qquad=\arcsin\!\left(\frac{{z_T}_r(z)-{z_C}_m}{\left\|{\bs{p}_T}_r(z)-{\bs{p}_C}_m\right\|}\right),
       \end{split}
       \end{equation}
       respectively. Analogously, the azimuth and elevation angles between the $l$-th sensing \gls{AP} and the target are
       \begin{equation}
       \begin{split}
          &{\varphi_{ST}}_l\left({\bs{p}_T}_r(z)\right)={\varphi_{ST}}_l\left(\bs{p}_T,\bs{v}_T,z\right) \\
          &\ =\operatorname{atan2}\!\left({y_T}_r(z)-{y_S}_l,\;{x_T}_r(z)-{x_S}_l\right)-{\varphi_S}_l,
       \end{split}
       \end{equation}
       and
       \begin{equation}
       \begin{split}
          &{\vartheta_{ST}}_l\left({\bs{p}_T}_r(z)\right)={\vartheta_{ST}}_l\left(\bs{p}_T,\bs{v}_T,z\right) \\
          &\qquad\qquad=\arcsin\!\left(\frac{{z_T}_r(z)-{z_S}_l}{\left\|{\bs{p}_T}_r(z)-{\bs{p}_S}_l\right\|}\right),
       \end{split}
       \end{equation}
       respectively. The propagation delay associated with the bistatic path from the communication AP $m$ to the sensing AP $l$ via the target is given by
       \begin{equation}
       \begin{split}
          &\tau_{ml}\left({\bs{p}_T}_r(z)\right)=\tau_{ml}\left(\bs{p}_T,\bs{v}_T,z\right) \\
          &\quad=\frac{\left\|{\bs{p}_T}_r(z)-{\bs{p}_C}_m\right\|+\left\|{\bs{p}_T}_r(z)-{\bs{p}_S}_l\right\|}{c},
       \end{split}
       \end{equation}
       where $c$ denotes the speed of light. Finally, the Doppler shift associated with the same bistatic propagation path can be expressed as\footnote{Again, as $B \ll f_0$, it can be safely assumed that the Doppler shifts remain approximately constant across the entire system bandwidth.}
       \begin{equation}
       \begin{split}
          &{f_D}_{ml}({\bs{p}_T}_r(z),\bs{v}_T)={f_D}_{ml}(\bs{p}_T,\bs{v}_T,z) \\
          &\ =-\frac{\bs{v}_T^{T}}{\lambda_c}\,\left(\frac{{\bs{p}_T}_r(z)-{\bs{p}_C}_m}{\left\|{\bs{p}_T}_r(z)-{\bs{p}_C}_m\right\|}+\frac{{\bs{p}_T}_r(z)-{\bs{p}_S}_l}{\left\|{\bs{p}_T}_r(z)-{\bs{p}_S}_l\right\|}\right),
       \end{split}
       \end{equation}
       where $\lambda_c=c/f_0$ denotes the carrier wavelength.

   \item Irrespective of the sensing configuration, other propagation paths cause clutter. Paths via static reflectors are assumed known and largely canceled thanks to centralized operation and prior knowledge of the environment (see \cite{Richards10}). The remaining \emph{residual clutter}, comprising paths via temporary scatterers and imperfectly canceled static contributions, is modeled as an \gls{NLOS} component.

\end{itemize}
Given this, the channel between the $l$-th sensing and $m$-th communication \gls{AP} at a particular frequency-time resource $z\in\mathcal{Z}$ of a generic \gls{RB}-\gls{TS} pair $r$ can be modeled as
\begin{equation}
\begin{split}
   &\bs{G}_{mlr}(\alpha_{ml},\bs{p}_T,\bs{v}_T,z) \\
   &\quad=\bs{G}_{mlr}^{\LOS}(\alpha_{ml},\bs{p}_T,\bs{v}_T,z)+\bs{G}_{mlr}^{\NLOS} \in \mathbb{C}^{N \times N},
\end{split}
\end{equation}
with
\begin{equation}
\begin{split}
&\bs{G}_{mlr}^{\LOS}(\alpha_{ml},\bs{p}_T,\bs{v}_T,z)\\
&\qquad=\begin{cases}
           \varpi \alpha_{ml} \overline{\bs{G}}_{mlr}\left(\bs{p}_T,\bs{v}_T,z\right), &\!\!\!\! m \in \mathcal{C}, l \in \mathcal{L} \\
           \bs{0}_{N\times N}, &\!\!\!\! \text{otherwise},
        \end{cases}
\end{split}
\end{equation}
where
\begin{equation}
   \varpi=\begin{cases}
               1, & \text{if the target is present} \\
               0, & \text{if the target is absent,}
            \end{cases}
\end{equation}
and
\begin{equation}
\begin{split}
   &\overline{\bs{G}}_{mlr}\left(\bs{p}_T,\bs{v}_T,z\right) \\
   &\ =\sqrt{\lambda_{ml}\left({\bs{p}_T}_r(z)\right)}\,e^{-j2\pi (f_r(z)-f_0) \tau_{ml}\left({\bs{p}_T}_r(z)\right)} \\
   &\ \times e^{j2\pi {f_D}_{ml}\left({\bs{p}_T}_r(z),\bs{v}_T\right) t_r(z)} {\bs{a}_{ST}}_l\left({\bs{p}_T}_r(z)\right){\bs{a}_{CT}}_m^T\left({\bs{p}_T}_r(z)\right),
\end{split}
\end{equation}
with $\alpha_{ml}\sim\mathcal{CN}(0,\sigma_{rcs}^2)$ denoting the gain caused by the bistatic \gls{RCS} of the target, which follows the Swerling-I model \cite{Richards10}, $\lambda_{ml}({\bs{p}_T}_r(z))$ including the aggregate large-scale propagation gains between the $m$-th communication \gls{AP}, the target location and the $l$-th sensing \gls{AP}, and the vectors ${\bs{a}_{ST}}_l({\bs{p}_T}_r(z))=\bs{a}({\varphi_{ST}}_l({\bs{p}_T}_r(z)),{\vartheta_{ST}}_l({\bs{p}_T}_r(z)))$ and ${\bs{a}_{CT}}_m({\bs{p}_T}_r(z))=\bs{a}({\varphi_{CT}}_m({\bs{p}_T}_r(z)),{\vartheta_{CT}}_m({\bs{p}_T}_r(z)))$ characterizing the array responses of the sensing and communication \glspl{AP} in the direction of the target.

Based on the Kronecker model \cite{Kermoal02}, the \gls{NLOS} component can be expressed as
\begin{equation}
   \bs{G}_{mlr}^{\NLOS}=\sqrt{\xi_{ml}}{\bs{C}_{SC}^{1/2}}_{ml}\bs{Q}_{mlr}{\bs{C}_{CS}^{T/2}}_{ml},
\label{eq:G_C_m_S_l_NLOS}
\end{equation}
with $\xi_{ml}$ as the \gls{NLOS} gain, $\bs{Q}_{mlr}$ a matrix of i.i.d. entries distributed as $\mathcal{CN}(0,1)$, and ${\bs{C}_{CS}}_{ml}$ and ${\bs{C}_{SC}}_{ml}$ the spatial correlation matrices at the communication and sensing \glspl{AP}, respectively, satisfying $\tr({\bs{C}_{CS}}_{ml})=\tr({\bs{C}_{SC}}_{ml})=N$.

For mathematical convenience, the matrix $\bs{G}_{mlr}(\alpha_{ml},\bs{p}_T,\bs{v}_T,z)$ can be written in vectorized form:
\begin{equation}
\begin{split}
   &\bs{g}_{mlr}(\alpha_{ml},\bs{p}_T,\bs{v}_T,z)=\vectorize(\bs{G}_{mlr}(\alpha_{ml},\bs{p}_T,\bs{v}_T,z)) \\
   &\qquad=\bs{g}_{mlr}^{\LOS}(\alpha_{ml},\bs{p}_T,\bs{v}_T,z)+\bs{g}_{mlr}^{\NLOS},
\end{split}
\end{equation}
where
\begin{equation}
\begin{split}
   &\bs{g}_{mlr}^{\LOS}(\alpha_{ml},\bs{p}_T,\bs{v}_T,z) \\
   &\qquad=\begin{cases}
              \varpi \alpha_{ml} \overline{\bs{g}}_{mlr}\left(\bs{p}_T,\bs{v}_T,z\right), & \!\!\!\! m \in \mathcal{C}, l \in \mathcal{L} \\
              \bs{0}_{N^2}, &\!\!\!\! \text{otherwise},
           \end{cases}
\end{split}
\end{equation}
with
\begin{equation}
\begin{split}
   &\overline{\bs{g}}_{mlr}\left(\bs{p}_T,\bs{v}_T,z\right)=\sqrt{\lambda_{ml}\left({\bs{p}_T}_r(z)\right)} \\
   &\quad \times e^{-j2\pi (f_r(z)-f_0) \tau_{ml}\left({\bs{p}_T}_r(z)\right)} e^{j2\pi {f_D}_{ml}\left({\bs{p}_T}_r(z),\bs{v}_T\right) t_r(z)} \\
   &\quad \times \left({\bs{a}_{CT}}_m\left({\bs{p}_T}_r(z)\right) \otimes {\bs{a}_{ST}}_l\left({\bs{p}_T}_r(z)\right)\right),
\end{split}
\end{equation}
and
\begin{equation}
   \bs{g}_{mlr}^{\NLOS}=\sqrt{\xi_{ml}}\left({\bs{C}_{CS}^{1/2}}_{ml}\otimes{\bs{C}_{SC}^{1/2}}_{ml}\right)\bs{q}_{mlr},
\end{equation}
with $\bs{q}_{mlr}=\vectorize(\bs{Q}_{mlr})\sim\mathcal{CN}(\bs{0}_{N^2},\bs{I}_{N^2})$. Hence, irrespective of the \gls{RB}-\gls{TS} pair under consideration, the \gls{NLOS} component is distributed as $\bs{g}_{mlr}^{\NLOS} \sim \mathcal{CN}\left(\bs{0}_{N^2},{\bs{R}_S}_{ml}^{\NLOS}\right)$, with
\begin{equation}
   {\bs{R}_S}_{ml}^{\NLOS}=\xi_{ml}\left({\bs{C}_{CS}}_{ml}\otimes{\bs{C}_{SC}}_{ml}\right),
   \label{eq:R_S_ml_NLOS}
\end{equation}
satisfying $\tr\left({\bs{R}_S}_{ml}^{\NLOS}\right)=N^2 \xi_{ml}$. Besides, adopting, again, an exponentially decaying frequency correlation together with Jakes-based temporal correlation across \gls{RB}-\gls{TS} pairs, the correlation between $\bs{g}_{mlr}^{\NLOS}$ and $\bs{g}_{mlr'}^{\NLOS}$ can be expressed as
\begin{equation}
   \mathbb{E}\left\{\bs{g}_{mlr}^{\NLOS}\left(\bs{g}_{mlr'}^{\NLOS}\right)^H\right\}=\rho_{r r'}{\bs{R}_S}_{ml}^{\NLOS},
   \label{eq:freq_corr_model_sensing}
\end{equation}
with $\rho_{rr'}$ given in \eqref{eq:rho_r_rp}.

\section{NOTES ON THE UL COMMUNICATION PHASE}
\label{sec:UL_phase}

The considered \gls{ISAC} framework relies on the conventional \gls{TDD}-based \gls{CF-mMIMO} communication protocol, in which the \gls{UL} training phase is used to acquire the \gls{CSI} required for subsequent communication and sensing operations. Specifically, the \gls{UL} training phase enables estimation of the channels between the \glspl{MS} and the \glspl{AP}; the resulting estimates are used to design the \gls{UL} combining vectors and power allocation strategies required for reliable reception of \gls{UL} data transmitted by the \glspl{MS}.

In the considered scalable \gls{CF-mMIMO} architecture, the \gls{DL} payload data precoding vectors employed during the \gls{ISAC} phase are obtained from the corresponding \gls{UL} combining vectors by exploiting \gls{UL}-\gls{DL} duality and channel reciprocity. Consequently, the \gls{ISAC} phase performance depends on both the quality of the \gls{CSI} acquired during the \gls{UL} training phase and the design of the \gls{UL} combiners.

Since the \gls{UL} training and payload data transmission procedures follow standard \gls{CF-mMIMO} principles and are not contributions of this work, we omit their detailed derivations. Specifically, we assume conventional pilot-based \gls{MMSE} channel estimation, scalable centralized \gls{IP-MMSE} combining, and fractional power allocation, as described, for instance, in \cite{Ngo18,Demir21,Femenias23,Femenias25,Femenias25_HWI}. The resulting channel estimates, \gls{UL} combining vectors, and power allocation coefficients are treated as inputs to the \gls{ISAC} signal-processing framework developed in the following sections.

\section{DL ISAC OPERATION}
\label{sec:ISAC_operation}

\subsection{PAYLOAD AND SENSING DATA TRANSMISSION}

The signal vector transmitted by the $m$-th communication \gls{AP} over the $z$-th time–frequency resource within the $r$-th \gls{DL} \gls{RB}-\gls{TS} pair can be expressed as
\begin{equation}
\begin{split}
    \bs{\psi}_{mr}(z) =\begin{cases}
                          {\bs{w}_S}_{mr} x_r(z) & \\
                          \ +\displaystyle \sum_{k' \in \mathcal{K}_m} {\bs{w}_C}_{mk'r} {s_d}_{k'r}(z), & m \in \mathcal{C} \\
                          \displaystyle\sum_{k' \in \mathcal{K}_m} {\bs{w}_C}_{mk'r} {s_d}_{k'r}(z), & m \in \overline{\mathcal{C}},
                       \end{cases}
\end{split}
\end{equation}
where $\mathcal{K}_m$ is the set of \glspl{MS} served by \gls{AP} $m$, ${\bs{w}_S}_{mr}$ is the \gls{RB}-\gls{TS} pair-dependent precoding vector applied to the sensing symbol $x_r(z)$, ${\bs{w}_C}_{mk'r}$ is the \gls{RB}-\gls{TS} pair-dependent precoding vector applied to the payload data symbol ${s_d}_{k'r}(z)$ sent to the $k'$-th \gls{MS}, and $\overline{\mathcal{C}}=\mathcal{M}\backslash \mathcal{C}$ is the set of communication \glspl{AP} that do not cooperate in sensing the target location. Note that, for any frequency-time resource $z$ in the $r$-th \gls{DL} \gls{RB}-\gls{TS} pair, the transmitted signal vector is distributed as $\bs{\psi}_{mr}(z) \sim \mathcal{CN}\left(\bs{0}_N,\bs{R}_{\bs{\psi}_{mr}}\right)$, where, assuming that both the sensing and payload data symbols are zero-mean \gls{iid} complex-valued random variables with $\mathbb{E}\left\{\left|x_r(z)\right|^2\right\}=\mathbb{E}\left\{\left|{s_d}_{k'r}(z)\right|^2\right\}=1$,
\begin{equation}
\begin{split}
    \bs{R}_{\bs{\psi}_{mr}} =\begin{cases}
                                {\bs{w}_S}_{mr} {\bs{w}_S}_{mr}^H & \\
                                \ +\displaystyle \sum_{k' \in \mathcal{K}_m} {\bs{w}_C}_{mk'r} {\bs{w}_C}_{mk'r}^H, & m \in \mathcal{C} \\
                                \displaystyle \sum_{k' \in \mathcal{K}_m} {\bs{w}_C}_{mk'r} {\bs{w}_C}_{mk'r}^H, & m \in \overline{\mathcal{C}}.
                             \end{cases}
\end{split}
\end{equation}

The $m$-th \gls{AP} is required to meet the average power constraint $\mathbb{E}\left\{\left\|\bs{\psi}_{mr}(z)\right\|^2\right\} \leq P_d$, where $P_d$ denotes the average transmit power budget per symbol allocated to each \gls{AP}, and this condition is satisfied if
\begin{subequations}
\begin{equation}
   \mathbb{E}\left\{\left\|{\bs{w}_S}_{mr}\right\|^2\right\} + \sum_{k' \in \mathcal{K}_m} \mathbb{E}\left\{\left\|{\bs{w}_C}_{mk'r}\right\|^2\right\} \leq P_d,
\end{equation}
for all $m\in\mathcal{C}$ and $r\in\{1,\ldots,N_{\text{RB}}N_{TS}\}$, and
\begin{equation}
   \sum_{k' \in \mathcal{K}_m} \mathbb{E}\left\{\left\|{\bs{w}_C}_{mk'r}\right\|^2\right\} \leq P_d,
\end{equation}
for all $m\in \overline{\mathcal{C}}$ and $r\in\{1,\ldots,N_{\text{RB}}N_{TS}\}$.
\label{eq:DL_power_constraint}
\end{subequations}

\subsection{\Gls{DL} PAYLOAD DATA DECODING AND ACHIEVABLE SPECTRAL EFFICIENCY}

The signal received at \gls{MS} $k$ over the $z$-th time–frequency resource within the $r$-th \gls{DL} \gls{RB}-\gls{TS} pair can be expressed as
\begin{equation}
\begin{split}
    {r_d}_{kr}(z)=&\sum_{m\in\mathcal{M}} \bs{h}_{mkr}^H \bs{\psi}_{mr}(z) + {n_d}_{kr}(z) \\
                 =&\bs{h}_{\mathcal{C} k r}^H {\bs{w}_S}_r x_r(z) \\
                  &+\sum_{k'\in\mathcal{K}} \bs{h}_{\mathcal{M}_{k'} k r}^H {\bs{w}_C}_{k'r} {s_d}_{k'r}(z) + {n_d}_{kr}(z),
\end{split}
\label{eq:r_d_k_z}
\end{equation}
where $\bs{h}_{\mathcal{M}_k k' r}=\col\left(\left\{\bs{h}_{m k'r}\right\}_{m\in\mathcal{M}_k}\right)$ is the stacked channel vector between \gls{MS} $k'$ and the \glspl{AP} in $\mathcal{M}_k$ over the $r$-th \gls{RB}-\gls{TS} pair, $\bs{h}_{\mathcal{C} k r}=\col\left(\left\{\bs{h}_{mkr}\right\}_{m\in\mathcal{C}}\right)$ is the collective channel between \gls{MS} $k$ and all the \glspl{AP} in $\mathcal{C}$ over the $r$-th \gls{RB}-\gls{TS} pair, ${\bs{w}_S}_r = \col\left(\left\{{\bs{w}_S}_{mr}\right\}_{m\in\mathcal{C}}\right)$ denotes the collective centralized precoding filter used over the $r$-th \gls{DL} \gls{RB}-\gls{TS} pair to illuminate the sensing region under consideration, ${\bs{w}_C}_{kr} = \col\left(\left\{{\bs{w}_C}_{mkr}\right\}_{m\in\mathcal{M}_k}\right)$ denotes the collective centralized precoding filter used to convey \gls{DL} payload data to the $k$-th \gls{MS} over the $r$-th \gls{DL} \gls{RB}-\gls{TS} pair, and the additive noise sample is distributed as ${n_d}_{kr}(z) \sim \mathcal{CN}(0,\sigma_d^2)$.

As is typically assumed in the \gls{CF-mMIMO} framework, \glspl{MS} are considered to know the average \gls{DL} \emph{effective precoded channel} $\mathbb{E}\left\{\bs{h}_{\mathcal{M}_k k r}^H {\bs{w}_C}_{kr}\right\}$, a deterministic number that can be easily obtained in practice \cite{Demir21}. Under this assumption, the \gls{DL} \gls{SE} achievable by \gls{MS} $k$, measured in bps/Hz, can be obtained by applying the hardening bounding technique as in \cite{Demir21}
\begin{equation}
    \SE_k=\frac{N_d}{(N_u+N_d)\Delta_f T_o}\log_2\left(1+\frac{\left|\mathbb{E}\left\{\bs{h}_{\mathcal{M}_k k r}^H {\bs{w}_C}_{kr}\right\}\right|^2}{\sigma_k^2}\right),
\end{equation}
where the quotient $N_d/((N_u+N_d)\Delta_f T_o)$ accounts for the fraction of \emph{useful} time dedicated to \gls{DL} payload and sensing data transmission, and
\begin{equation}
    \begin{split}
        &\sigma_k^2=\sum_{k'\in\mathcal{K}} \mathbb{E}\left\{\left|\bs{h}_{\mathcal{M}_{k'} k r}^H {\bs{w}_C}_{k'r}\right|^2\right\} \\
        &\quad-\left|\mathbb{E}\left\{\bs{h}_{\mathcal{M}_k k r}^H {\bs{w}_C}_{kr}\right\}\right|^2 +\mathbb{E}\left\{\left|\bs{h}_{\mathcal{C} k r}^H {\bs{w}_S}_r \right|^2\right\} + \sigma_d^2.
    \end{split}
\end{equation}

\subsection{TARGET SENSING} \label{subsec:target_sensing}

After static clutter cancellation, the received signal vector at a sensing \gls{AP} $l\in\mathcal{L}$ over the $z$-th frequency-time resource of the $r$-th \gls{DL} \gls{RB}-\gls{TS} pair can be written as
\begin{equation}
\begin{split}
   \bs{y}_{lr}(z) =& \sum_{m \in \mathcal{M}} \bs{G}_{mlr}(\alpha_{ml},\bs{p}_T,\bs{v}_T,z) \bs{\psi}_{mr}(z) + {\bs{n}_S}_{lr}(z) \\
                  =&\sum_{m\in\mathcal{C}} \varpi \bs{\gamma}_{m l r}^{\LOS}(\alpha_{ml},\bs{p}_T,\bs{v}_T,z) \\
                   &+\sum_{m\in\mathcal{M}}\bs{\gamma}_{m l r}^{\NLOS}(\bs{g}_{m l r}^{\NLOS},z)+{\bs{n}_S}_{lr}(z),
\end{split}
\end{equation}
where the \emph{useful} signals can be expressed as
\begin{equation}
    \bs{\gamma}_{m l r}^{\LOS}(\alpha_{ml},\bs{p}_T,\bs{v}_T,z) = \bs{d}_{mlr}(\bs{p}_T,\bs{v}_T,z)\alpha_{ml},
\end{equation}
with
\begin{equation}
   \bs{d}_{mlr}(\bs{p}_T,\bs{v}_T,z)=\overline{\bs{G}}_{mlr}\left(\bs{p}_T,\bs{v}_T,z\right)\bs{\psi}_{mr}(z),
\end{equation}
the \emph{interfering} signals resulting from residual clutter caused by transmissions from communication \glspl{AP} are
\begin{equation}
    \bs{\gamma}_{m l r}^{\NLOS}(\bs{g}_{m l r}^{\NLOS},z)=\left(\bs{\psi}_{mr}^T(z) \otimes \bs{I}_N\right) \bs{g}_{m l r}^{\NLOS},
\end{equation}
and the thermal noise vector is distributed as ${\bs{n}_S}_{lr}(z)\sim\mathcal{CN}\left(\bs{0}_{N},\sigma_u^2 \bs{I}_N\right)$.

Let us define $\mathcal{R}_S$, with cardinality $R_S$, as the set of \gls{DL} \gls{RB}-\gls{TS} pairs over which the proposed \gls{CF-mMIMO}-\gls{OFDM} system performs the sensing operations for the sensing region under consideration\footnote{For simplicity, this paper assumes sensing information is transmitted over all \gls{RB}-\gls{TS} pairs to inspect different sensing regions simultaneously.}. The signal vectors received at the $l$-th sensing \gls{AP} over all these \gls{DL} \gls{RB}-\gls{TS} pairs for a particular frequency-time resource $z$ can be collected at the \gls{CPU} to form the concatenated signal vector
\begin{equation}
\begin{split}
   \bs{y}_{l}(z) =& \col\left(\left\{\bs{y}_{lr}(z)\right\}_{r\in\mathcal{R}_S}\right) \\
                 =&\sum_{m\in\mathcal{C}} \varpi \bs{\gamma}_{m l}^{\LOS}(\alpha_{ml},\bs{p}_T,\bs{v}_T,z) \\
                   &+\sum_{m\in\mathcal{M}}\bs{\gamma}_{m l}^{\NLOS}(\bs{g}_{m l}^{\NLOS},z)+{\bs{n}_S}_l(z),
\end{split}
\end{equation}
where the \emph{useful} components are given by
\begin{equation}
   \bs{\gamma}_{m l}^{\LOS}(\alpha_{ml},\bs{p}_T,\bs{v}_T,z)=\bs{d}_{ml}\left(\bs{p}_T,\bs{v}_T,z\right)\alpha_{ml},
\end{equation}
with $\bs{d}_{ml}\left(\bs{p}_T,\bs{v}_T,z\right)=\col\left(\left\{\bs{d}_{mlr}\left(\bs{p}_T,\bs{v}_T,z\right)\right\}_{r\in\mathcal{R}_S}\right)$, the \emph{interfering} terms are $\bs{\gamma}_{m l}^{\NLOS}(\bs{g}_{m l}^{\NLOS},z)=\bs{\Psi}_m(z) \bs{g}_{ml}^{\NLOS}$,
with $\bs{\Psi}_m(z)=\blkdiag\left(\left\{\bs{\psi}_{mr}^T(z) \otimes \bs{I}_N\right\}_{r\in\mathcal{R}_S}\right)$ and the vector $\bs{g}_{ml}^{\NLOS}=\col\left(\left\{\bs{g}_{mlr}^{\NLOS}\right\}_{r\in\mathcal{R}_S}\right)$, and, finally, the collective noise vector is ${\bs{n}_S}_l(z)=\col\left(\left\{{\bs{n}_S}_{lr}(z)\right\}_{r\in\mathcal{R}_S}\right)$.

For mathematical convenience, the received signal vector $\bs{y}_{l}(z)$ can be rewritten as
\begin{equation}
\begin{split}
   \bs{y}_{l}(z) =& \varpi \bs{\gamma}_l^{\LOS}(\bs{\alpha}_l,\bs{p}_T,\bs{v}_T,z) +\bs{\gamma}_{\mathcal{C} l}^{\NLOS}(\bs{g}_{\mathcal{C} l}^{\NLOS},z) \\
                  & +\bs{\gamma}_{\overline{\mathcal{C}} l}^{\NLOS}(\bs{g}_{\overline{\mathcal{C}} l}^{\NLOS},z)+{\bs{n}_S}_l(z),
\end{split}
\end{equation}
where
\begin{equation}
   \bs{\gamma}_l^{\LOS}(\bs{\alpha}_l,\bs{p}_T,\bs{v}_T,z)=\bs{D}_l\left(\bs{p}_T,\bs{v}_T,z\right)\bs{\alpha}_l,
\end{equation}
with $\bs{D}_l\left(\bs{p}_T,\bs{v}_T,z\right)=\mat\left(\left\{\bs{d}_{ml}\left(\bs{p}_T,\bs{v}_T,z\right)\right\}_{m\in\mathcal{C}}\right)$ and $\bs{\alpha}_l=\col\left(\left\{\alpha_{ml}\right\}_{m\in\mathcal{C}}\right)$, the collective \emph{interfering} term generated by the communication \glspl{AP} in $\mathcal{C}$ is $\bs{\gamma}_{\mathcal{C} l}^{\NLOS}(\bs{g}_{\mathcal{C} l}^{\NLOS},z)=\bs{\Psi}_{\mathcal{C}}(z) \bs{g}_{\mathcal{C}l}^{\NLOS}$, with $\bs{\Psi}_{\mathcal{C}}(z)=\blkrow\left(\left\{\bs{\Psi}_m(z)\right\}_{m\in\mathcal{C}}\right)$ and $\bs{g}_{\mathcal{C}l}^{\NLOS}=\col\left(\left\{\bs{g}_{ml}^{\NLOS}\right\}_{m\in\mathcal{C}}\right)$, and the collective \emph{interfering} terms generated by the communication \glspl{AP} not in $\mathcal{C}$ is $\bs{\gamma}_{\overline{\mathcal{C}} l}^{\NLOS}(\bs{g}_{\overline{\mathcal{C}} l}^{\NLOS},z)=\bs{\Psi}_{\overline{\mathcal{C}}}(z) \bs{g}_{\overline{\mathcal{C}}l}^{\NLOS}$, with $\bs{\Psi}_{\overline{\mathcal{C}}}(z)=\blkrow\left(\left\{\bs{\Psi}_m(z)\right\}_{m\in\overline{\mathcal{C}}}\right)$ and $\bs{g}_{\overline{\mathcal{C}}l}^{\NLOS}=\col\left(\left\{\bs{g}_{ml}^{\NLOS}\right\}_{m\in\overline{\mathcal{C}}}\right)$.

The signal vectors received at all sensing \glspl{AP} in $\mathcal{L}$ over a particular frequency-time resource $z$ of all \gls{DL} \gls{RB}-\gls{TS} pairs in $\mathcal{R}_S$ can also be collected at the \gls{CPU} to form the concatenated signal vector
\begin{equation}
\begin{split}
   &\bs{y}(z)=\col\left(\left\{\bs{y}_l(z)\right\}_{l\in\mathcal{L}}\right)=\varpi \bs{\gamma}_{\mathcal{C}}^{\LOS}(\bs{\alpha},\bs{p}_T,\bs{v}_T,z) \\
   &\ +\bs{\gamma}_{\mathcal{C}}^{\NLOS}(\bs{g}_{\mathcal{C}}^{\NLOS},z)+\bs{\gamma}_{\overline{\mathcal{C}}}^{\NLOS}(\bs{g}_{\overline{\mathcal{C}}}^{\NLOS},z) +\bs{n}_S(z),
\end{split}
\end{equation}
where $\bs{\gamma}_{\mathcal{C}}^{\LOS}(\bs{\alpha},\bs{p}_T,\bs{v}_T,z)=\bs{D}\left(\bs{p}_T,\bs{v}_T,z\right) \bs{\alpha}$, with $\bs{D}\left(\bs{p}_T,\bs{v}_T,z\right)=\blkdiag\left(\left\{\bs{D}_l\left(\bs{p}_T,\bs{v}_T,z\right)\right\}_{l\in\mathcal{L}}\right)$ and $\bs{\alpha}=\col\left(\left\{\bs{\alpha}_l\right\}_{l\in\mathcal{L}}\right)$, $\bs{\gamma}_{\mathcal{C}}^{\NLOS}(\bs{g}_{\mathcal{C}}^{\NLOS},z)=\left(\bs{I}_L \otimes \bs{\Psi}_{\mathcal{C}}(z)\right) \bs{g}_{\mathcal{C}}^{\NLOS}$, with $\bs{g}_{\mathcal{C}}^{\NLOS}=\col\left(\left\{\bs{g}_{\mathcal{C}l}^{\NLOS}\right\}_{l\in\mathcal{L}}\right)$, $\bs{\gamma}_{\overline{\mathcal{C}}}^{\NLOS}(\bs{g}_{\overline{\mathcal{C}}}^{\NLOS},z)=\left(\bs{I}_L \otimes \bs{\Psi}_{\overline{\mathcal{C}}}(z)\right) \bs{g}_{\overline{\mathcal{C}}}^{\NLOS}$, with $\bs{g}_{\overline{\mathcal{C}}}^{\NLOS}=\col\left(\left\{\bs{g}_{\overline{\mathcal{C}}l}^{\NLOS}\right\}_{l\in\mathcal{L}}\right)$, and ${\bs{n}_S}(z)=\col\left(\left\{{\bs{n}_S}_l(z)\right\}_{l\in\mathcal{L}}\right)$.

Finally, defining $\mathcal{Z}_S$, with cardinality $Z_S=N_s N_d$, as the set of frequency-time resources $z$ of any \gls{DL} \gls{RB}-\gls{TS} pair that are used for \gls{DL} transmission and, consequently, for target sensing, the received signal vectors $\bs{y}(z)$ for all $z\in\mathcal{Z}_S$ can be used to construct the concatenated signal vector
\begin{equation}
    \begin{split}
        &\bs{y}=\col\left(\left\{\bs{y}(z)\right\}_{z\in\mathcal{Z}_S}\right)= \varpi \bs{\gamma}_{\mathcal{C}}^{\LOS}\left(\bs{\alpha},\bs{p}_T,\bs{v}_T\right) \\
        &\ +\bs{\gamma}_{\mathcal{C}}^{\NLOS}\left(\bs{g}_{\mathcal{C}}^{\NLOS}\right)+\bs{\gamma}_{\overline{\mathcal{C}}}^{\NLOS}\left(\bs{g}_{\overline{\mathcal{C}}}^{\NLOS}\right)+\bs{n}_S,
    \end{split}
\end{equation}
with $\bs{\gamma}_{\mathcal{C}}^{\LOS}\left(\bs{\alpha},\bs{p}_T,\bs{v}_T\right)$, $\bs{\gamma}_{\mathcal{C}}^{\NLOS}\left(\bs{g}_{\mathcal{C}}^{\NLOS}\right)$, $\bs{\gamma}_{\overline{\mathcal{C}}}^{\NLOS}\left(\bs{g}_{\overline{\mathcal{C}}}^{\NLOS}\right)$ and $\bs{n}_S$ being obtained by concatenating the corresponding vectors for all $z\in\mathcal{Z}_S$.

Given the vector of received samples $\bs{y} \in \mathbb{C}^{L N R_S Z_S}$, the \gls{CPU} seeks to determine whether a target is present within the sensing region and, if so, to obtain an estimate of both $\bs{p}_T$ and $\bs{v}_T$. For any candidate pair $(\bs{p},\bs{v})$ within the sensing region, the sensing task can be formulated as the binary hypothesis test associated with the Swerling-I target fluctuation model \cite{Guruacharya21}
\begin{equation}
    \begin{split}
        \mathcal{H}_0: \bs{y}=&\bs{\gamma}_{\mathcal{C}}^{\NLOS}\left(\bs{g}_{\mathcal{C}}^{\NLOS}\right)\\
                                             &+\bs{\gamma}_{\overline{\mathcal{C}}}^{\NLOS}\left(\bs{g}_{\overline{\mathcal{C}}}^{\NLOS}\right)+\bs{n}_S, \\
        \mathcal{H}_1: \bs{y}=&\bs{\gamma}_{\mathcal{C}}^{\LOS}\left(\bs{\alpha},\bs{p},\bs{v}\right)
        + \bs{\gamma}_{\mathcal{C}}^{\NLOS}\left(\bs{g}_{\mathcal{C}}^{\NLOS}\right) \\
        &+\bs{\gamma}_{\overline{\mathcal{C}}}^{\NLOS}\left(\bs{g}_{\overline{\mathcal{C}}}^{\NLOS}\right)+\bs{n}_S,
    \end{split}
\end{equation}
where $\mathcal{H}_0$ and $\mathcal{H}_1$ denote the absence and presence of a target, respectively, at location $\bs{p}$ and with velocity $\bs{v}$. Consequently, joint target detection and parameter estimation can be cast as the problem of finding the pair $(\hat{\bs{p}}_T,\hat{\bs{v}}_T)$ that maximizes a suitable decision statistic or likelihood function $\Lambda(\bs{y}\mid\bs{p},\bs{v})$, namely
\begin{equation}
\begin{split}
    &(\hat{\bs{p}}_T,\hat{\bs{v}}_T)=\arg\max_{\bs{p},\bs{v}} \quad \Lambda(\bs{y}\mid\bs{p},\bs{v})\\
    &\text{subject to} \quad \Lambda(\bs{y}\mid\hat{\bs{p}}_T,\hat{\bs{v}}_T) \geq \lambda_d,
\end{split}
\label{eq:optimization_function}
\end{equation}
where $\lambda_d$ denotes the detection threshold selected to satisfy a prescribed false-alarm probability. If $\Lambda(\bs{y}\mid\hat{\bs{p}}_T,\hat{\bs{v}}_T)\geq\lambda_d$, the target is declared present and the corresponding maximizing pair $(\hat{\bs{p}}_T,\hat{\bs{v}}_T)$ provides the estimates of its location and velocity. Otherwise, the target is declared absent. In the absence of a closed-form characterization of the distribution of $\Lambda(\hat{\bs{p}}_T,\hat{\bs{v}}_T)$ under $\mathcal{H}_0$, the threshold $\lambda_d$ is typically determined empirically through Monte Carlo simulations under the clutter-plus-noise-only hypothesis to guarantee the prescribed false-alarm probability.

Since this optimization problem is addressed at a \gls{CPU} that centrally coordinates all communication \glspl{AP} in $\mathcal{C}$ as well as all sensing \glspl{AP} in $\mathcal{L}$, it is reasonable to assume the following: i) the signal vectors $\bs{d}_{mlr}(\bs{p},\bs{v},z)$, which account for sensing and data symbols, sensing and payload precoding filters, and the \gls{LOS} channel components, except for the gain contribution due to the bistatic \gls{RCS} of the target, are either known or can be accurately estimated at the \gls{CPU}; ii) the statistical distribution of the target \gls{RCS} scintillation vector $\bs{\alpha}=\col\left(\left\{\bs{\alpha}_l\right\}_{l\in\mathcal{L}}\right)$ is known at the \gls{CPU}; and iii) the statistical distribution of the propagation channel vectors associated with residual clutter from the communication \glspl{AP} in $\mathcal{C}$ to the sensing \glspl{AP} in $\mathcal{L}$, i.e., the distribution of $\bs{g}_{\mathcal{C}}^{\NLOS}$, is also available at the \gls{CPU}. However, two key factors significantly complicate the solution process. First, since a scalable solution is implemented, the \gls{CPU} lacks direct deterministic or statistical information about the received signals originating from the communication \glspl{AP} in the set $\overline{\mathcal{C}}$, and can only rely on indirect, estimated information about these interfering signals. Consequently, the characterization of the variable $\bs{\gamma}_{\overline{\mathcal{C}}}^{\NLOS}(\bs{g}_{\overline{\mathcal{C}}}^{\NLOS})$ is particularly challenging when attempting to derive a tractable closed-form expression for $\Lambda(\bs{y}\mid\bs{p},\bs{v})$. Second, although the objective function admits a closed-form expression, each evaluation involves large matrix inversions and products, which makes an exhaustive 6D search prohibitive. This motivates the low-complexity procedure of Section \ref{subsec:low_complexity_estimation}, which combines a derivative-free initialization with a gradient-based local refinement.

Next, we derive tractable closed-form expressions for $\Lambda(\boldsymbol{y}\mid\boldsymbol{p},\boldsymbol{v})$ under two complementary likelihood-based strategies that differ in how they treat the nuisance parameters, namely the target \gls{RCS} and the clutter channels. The \gls{MAPRT} exploits their prior statistics, which can improve detection sensitivity, especially at low \gls{SNR}, when reliable clutter-channel statistics or \gls{RCS} distributions are available. In contrast, the \gls{GLRT} treats them as unknown deterministic quantities estimated directly from the observations, and is therefore applicable when those statistics are unavailable, hard to model, or highly uncertain.

For the sake of scalability, and motivated by a rationale similar to that adopted in the design of the \gls{IP-MMSE} combiner in \cite{Femenias23} and the \gls{IP-MAPRT} and \gls{HIP-pMAPRT} sensing strategies in \cite{Femenias25,Femenias25_HWI}, it is assumed that, in large-scale \gls{CF-mMIMO} deployments, the interference affecting the sensing operation at a given target location is dominated by a relatively small subset of nearby communication \glspl{AP}. Accordingly, the set of communication \glspl{AP} is partitioned into a dominant subset $\mathcal{C}$ and a non-dominant subset $\overline{\mathcal{C}}$, where the latter consists of \glspl{AP} that are sufficiently far from the sensing region so that their individual channel realizations are not explicitly tracked. We model the contribution of the APs in $\overline{\mathcal{C}}$ through their second-order statistics. In particular, it is assumed that the \gls{CPU} responsible for the sensing region can estimate the correlation matrix $\bs{R}_{\mathcal{\gamma}_{\overline{\mathcal{C}}}}^{\NLOS}$ associated with the aggregate interference term $\bs{\gamma}_{\overline{\mathcal{C}}}^{\NLOS}\!\left(\bs{g}_{\overline{\mathcal{C}}}^{\NLOS}\right)$ by exploiting received signal samples collected over a sufficiently large number of coherence blocks. The resulting model absorbs the residual interference generated by the \glspl{AP} in $\overline{\mathcal{C}}$ into a zero-mean disturbance with known covariance, whereas the clutter channels of the \glspl{AP} in $\mathcal{C}$ are retained as explicit nuisance parameters, modeled as random with a known prior in the \gls{MAPRT} and as deterministic unknowns in the \gls{GLRT}.

To simplify the notation while maintaining mathematical consistency in the following lemmas, the received signal vector corresponding to a target at the hypothetical position $\bs{p}$ and velocity $\bs{v}$ is expressed as
\begin{equation}
    \bs{y}=\varpi \bs{\delta}(\bs{\alpha},\bs{p},\bs{v})+\bs{\varrho}(\bs{f}_{\mathcal{C}})+\bs{\eta}(\bs{f}_{\overline{\mathcal{C}}}),
    \label{eq:check_bs_y}
\end{equation}
where $\bs{\delta}(\bs{\alpha},\bs{p},\bs{v})=\bs{\gamma}_{\mathcal{C}}^{\LOS}(\bs{\alpha},\bs{p},\bs{v})$ contains the \emph{useful} signal samples,
\begin{equation} 
   \bs{\varrho}(\bs{f}_{\mathcal{C}})=\col\left(\left\{\bs{V}(z) \bs{f}_{\mathcal{C}}\right\}_{z\in\mathcal{Z}_S}\right),
\end{equation}
with $\bs{V}(z)=\bs{I}_L \otimes \bs{\Psi}_{\mathcal{C}}(z)$, $\bs{f}_{\mathcal{C}}=\bs{g}_{\mathcal{C}}^{\NLOS}$, and $\bs{\eta}(\bs{f}_{\overline{\mathcal{C}}})=\col\left(\left\{\bs{\eta}(\bs{f}_{\overline{\mathcal{C}}},z)\right\}_{z\in\mathcal{Z}_S}\right)$ is the aggregate disturbance, comprising the residual clutter associated with the \glspl{AP} in $\overline{\mathcal{C}}$ and the thermal noise, with $\bs{f}_{\overline{\mathcal{C}}}=\bs{g}_{\overline{\mathcal{C}}}^{\NLOS}$ and
\begin{equation}
    \bs{\eta}(\bs{f}_{\overline{\mathcal{C}}},z)=\bs{\gamma}_{\overline{\mathcal{C}}}^{\NLOS}\left(\bs{g}_{\overline{\mathcal{C}}}^{\NLOS},z\right)+\bs{n}_S(z).
    \label{eq:bs_eta_tau}
\end{equation}

\begin{lemma}{MAPRT-based detection/estimation}\label{lemma:MAPRT}\footnote{Lemma \ref{lemma:MAPRT} extends the result in \cite{Behdad24} to scenarios involving moving targets within a scalable \gls{CF-mMIMO}-\gls{OFDM}-based \gls{ISAC} architecture. Unlike \cite{Behdad24} and \cite{Chowdhury26}, which consider non-scalable designs with static targets and non-selective channels, our formulation explicitly accounts for scalability constraints while incorporating frequency selectivity and assuming unknown target location and velocity. This extension is a key component of the scalable \gls{ISAC} framework developed in this paper.}
Given \eqref{eq:check_bs_y}-\eqref{eq:bs_eta_tau}, the binary hypothesis test implemented at the \gls{CPU} in charge of the sensing region can be rewritten as
\begin{equation}
\begin{split}
    \mathcal{H}_0\,&:\,\bs{y} = \bs{\varrho}(\bs{f}_{\mathcal{C}})+\bs{\eta}(\bs{f}_{\overline{\mathcal{C}}}), \\
    \mathcal{H}_1\,&:\,\bs{y} = \bs{\delta}(\bs{\alpha},\bs{p},\bs{v})+\bs{\varrho}(\bs{f}_{\mathcal{C}})+\bs{\eta}(\bs{f}_{\overline{\mathcal{C}}}).
\end{split}
\label{eq:hypothesis_test}
\end{equation}
The random vectors $\bs{\alpha}$, $\bs{f}_{\mathcal{C}}$ and $\bs{\eta}(\bs{f}_{\overline{\mathcal{C}}},z)$ are modeled as $\bs{\alpha}\sim\mathcal{CN}\left(\bs{0}_{CL},\bs{R}_{\bs{\alpha}}\right)$, $\bs{f}_{\mathcal{C}}\sim\mathcal{CN}\left(\bs{0}_{CLN^2R_S},\bs{R}_{\bs{f}_{\mathcal{C}}}\right)$, and $\bs{\eta}(\bs{f}_{\overline{\mathcal{C}}},z)\sim\mathcal{CN}\left(\bs{0}_{LNR_S},\bs{R}_{\bs{\eta}}\right)$, for all $z\in\mathcal{Z}_S$. Considering the spatial and frequency-time correlation models described in \eqref{eq:R_S_ml_NLOS} and \eqref{eq:freq_corr_model_sensing}, respectively, the correlation matrix of $\bs{f}_{\mathcal{C}}$ can be obtained as
\begin{equation}
    \bs{R}_{\bs{f}_{\mathcal{C}}}=\blkdiag\left(\left\{\left\{\bs{R}_{\mathcal{R}_S} \otimes {\bs{R}_S}_{ml}^{\NLOS}\right\}_{m\in\mathcal{C}}\right\}_{l\in\mathcal{L}}\right),
\end{equation}
where, assuming that $\mathcal{R}_S=\left\{r_1,\ldots,r_{R_S}\right\}$, the frequency correlation matrix $\bs{R}_{\mathcal{R}_S} \in \mathbb{C}^{R_S\times R_S}$ has elements $[\bs{R}_{\mathcal{R}_S}]_{i,j}=\rho_{r_i r_j}$, as defined in \eqref{eq:rho_r_rp}. The correlation matrix of $\bs{\eta}(\bs{f}_{\overline{\mathcal{C}}},z)$ can be obtained as
\begin{equation}
    \bs{R}_{\bs{\eta}}=\bs{R}_{\bs{\gamma}_{\overline{\mathcal{C}}}^{\NLOS}}+\sigma_u^2 \bs{I}_{NLR_S},
    \label{eq:R_eta}
\end{equation}
where, using the results in \cite[Appendix A]{Femenias25} and taking into account that symbols transmitted over different \gls{RB}-\gls{TS} pairs are uncorrelated, it can be straightforwardly shown that
\begin{subequations}
\begin{equation}
   \bs{R}_{\bs{\gamma}_{\overline{\mathcal{C}}}^{\NLOS}}=\blkdiag\left(\left\{\left\{\bs{R}_{\bs{\gamma}_{\overline{\mathcal{C}}lr}^{\NLOS}}\right\}_{r\in\mathcal{R}_S}\right\}_{l\in\mathcal{L}}\right),
   \label{eq:R_gamma_overline_C}
\end{equation}
with
\begin{equation}
    \bs{R}_{\bs{\gamma}_{\overline{\mathcal{C}}lr}^{\NLOS}}=\sum_{m\in\overline{\mathcal{C}}}\xi_{ml}\tr\left({\bs{C}_{CS}}_{ml} \bs{R}_{\bs{\psi}_{mr}}^T\right){\bs{C}_{SC}}_{ml}.
    \label{eq:R_gamma_overline_Clr}
\end{equation}
\end{subequations}
Under this mathematical model, the approach proposed by Guruacharya \emph{et al.} in \cite{Guruacharya21}, together with the analytical developments introduced by Behdad \emph{et al.} in \cite{Behdad24}, can be leveraged to derive the log-likelihood sensing rule
\begin{equation}
\begin{split}
    &\Lambda^{\text{MAPRT}}(\bs{y} | \bs{p}, \bs{v})=\ln \varsigma - \bs{\kappa}^H \bs{\Omega}^{-1}\bs{\kappa} \\
    &\quad+\left[\bs{\mu}^H(\bs{p},\bs{v})\ \bs{\kappa}^H\right]\bs{M}(\bs{p},\bs{v})^{-1}
    \begin{bmatrix}\bs{\mu}(\bs{p},\bs{v}) \\ \bs{\kappa}\end{bmatrix},
\end{split}
\label{eq:Lambda_MAPRT_opt}
\end{equation}
where it holds that
\begin{subequations}
\begin{equation}
   \bs{M}(\bs{p},\bs{v})=\begin{bmatrix} \bs{\Delta}(\bs{p},\bs{v}) & \bs{\Xi}(\bs{p},\bs{v}) \\ \bs{\Xi}^H(\bs{p},\bs{v}) & \bs{\Omega}\end{bmatrix},
\end{equation}
\begin{equation}
   \varsigma=\left(\pi^{C L} \det\left(\bs{R}_{\bs{\alpha}}\right)\right)^{-1},
\end{equation}
\begin{equation}
    \bs{\mu}(\bs{p},\bs{v})=\sum_{z\in\mathcal{Z}_S}\bs{D}^H(\bs{p},\bs{v},z)\bs{R}_{\bs{\eta}}^{-1}\bs{y}(z),
    \label{eq:bs_mu}
\end{equation}
\begin{equation}
    \bs{\kappa}=\sum_{z\in\mathcal{Z}_S}\bs{V}^H(z)\bs{R}_{\bs{\eta}}^{-1}\bs{y}(z),
    \label{eq:bs_kappa}
\end{equation}
\begin{equation}
    \bs{\Delta}(\bs{p},\bs{v})=\sum_{z\in\mathcal{Z}_S}\bs{D}^H(\bs{p},\bs{v},z)\bs{R}_{\bs{\eta}}^{-1}\bs{D}(\bs{p},\bs{v},z)+\bs{R}_{\bs{\alpha}}^{-1},
    \label{eq:bs_Delta}
\end{equation}
\begin{equation}
    \bs{\Xi}(\bs{p},\bs{v})=\sum_{z\in\mathcal{Z}_S}\bs{D}^H(\bs{p},\bs{v},z)\bs{R}_{\bs{\eta}}^{-1}\bs{V}(z),
    \label{eq:bs_Xi}
\end{equation}
and
\begin{equation}
    \bs{\Omega}=\sum_{z\in\mathcal{Z}_S}\bs{V}^H(z)\bs{R}_{\bs{\eta}}^{-1}\bs{V}(z)+\bs{R}_{\bs{f}_{\mathcal{C}}}^{-1}.
    \label{eq:bs_Omega}
\end{equation}
\label{eq:Calculations_Lambda_opt}
\end{subequations}
\end{lemma}
\begin{proof}
    See Appendices in \cite{Femenias25,Femenias25_HWI}.
\end{proof}

\begin{lemma}{GLRT-based detection/estimation}\label{lemma:GLRT}

Given \eqref{eq:check_bs_y}-\eqref{eq:bs_eta_tau}, the binary hypothesis test implemented at the \gls{CPU} responsible for the sensing region can be rewritten as in \eqref{eq:hypothesis_test}. However, although $\bs{\eta}(\bs{f}_{\overline{\mathcal{C}}},z)$ is again modeled as $\bs{\eta}(\bs{f}_{\overline{\mathcal{C}}},z)\sim\mathcal{CN}\left(\bs{0}_{LNR_S},\bs{R}_{\bs{\eta}}\right)$, for all $z\in\mathcal{Z}_S$, with $\bs{R}_{\bs{\eta}}$ given in \eqref{eq:R_eta}-\eqref{eq:R_gamma_overline_Clr}, the nuisance parameter vectors $\bs{\alpha}$ and $\bs{f}_{\mathcal{C}}$ are treated as deterministic. Under this model, the log-likelihood sensing metric can be obtained as
\begin{equation}
\begin{split}
    \Lambda^{\text{GLRT}}(\bs{y} | \bs{p}, \bs{v})=&\bs{b}_{\mathcal{H}_1}^H(\bs{y}, \bs{p}, \bs{v})\bs{B}_{\mathcal{H}_1}^\dag(\bs{p}, \bs{v})\bs{b}_{\mathcal{H}_1}(\bs{y}, \bs{p}, \bs{v}) \\
    &-\bs{b}_{\mathcal{H}_0}^H(\bs{y})\bs{B}_{\mathcal{H}_0}^\dag\bs{b}_{\mathcal{H}_0}(\bs{y}),
\end{split}
\label{eq:Lambda_GLRT_opt}
\end{equation}
where $\bs{X}^\dag$ denotes the Moore-Penrose pseudoinverse of $\bs{X}$, and it holds that
\begin{subequations}
\begin{equation}
    \bs{b}_{\mathcal{H}_0}(\bs{y})=\sum_{z\in\mathcal{Z}_S}\bs{V}^H(z)\bs{R}_{\bs{\eta}}^{-1}\bs{y}(z),
\end{equation}
\begin{equation}
    \bs{B}_{\mathcal{H}_0}=\sum_{z\in\mathcal{Z}_S}\bs{V}^H(z)\bs{R}_{\bs{\eta}}^{-1}\bs{V}(z),
\end{equation}
\begin{equation}
    \bs{b}_{\mathcal{H}_1}(\bs{y},\bs{p},\bs{v})=\sum_{z\in\mathcal{Z}_S}\bs{A}^H(\bs{p},\bs{v},z)\bs{R}_{\bs{\eta}}^{-1}\bs{y}(z),
\end{equation}
and
\begin{equation}
    \bs{B}_{\mathcal{H}_1}(\bs{p},\bs{v})=\sum_{z\in\mathcal{Z}_S}\bs{A}^H(\bs{p},\bs{v},z)\bs{R}_{\bs{\eta}}^{-1}\bs{A}(\bs{p},\bs{v},z),
\end{equation}
with $\bs{A}(\bs{p},\bs{v},z)=\left[\bs{D}(\bs{p},\bs{v},z)\ \bs{V}(z)\right]$.
\end{subequations}
\end{lemma}
\begin{proof}
The proof follows the same derivation steps as those used in the appendices of \cite{Femenias25,Femenias25_HWI} for the \gls{MAPRT}. The key difference is that, in the \gls{GLRT} formulation, we treat the nuisance parameters $\bs{\alpha}$ and $\bs{f}_{\mathcal{C}}$ as unknown deterministic quantities. Accordingly, under hypotheses $\mathcal{H}_0$ and $\mathcal{H}_1$, the objective function is obtained by maximizing the conditional likelihood function $f(\bs{y}\mid\bs{f}_{\mathcal{C}},\mathcal{H}_0)$ w.r.t. $\bs{f}_{\mathcal{C}}$, and the conditional likelihood function $f(\bs{y}\mid\bs{p},\bs{v}, \bs{\alpha}, \bs{f}_{\mathcal{C}},\mathcal{H}_1)$ w.r.t. $\bs{\alpha}$ and $\bs{f}_{\mathcal{C}}$, respectively. In contrast, the \gls{MAPRT} maximizes the product of the corresponding conditional likelihood function and the prior probability density function of the nuisance parameters.
\end{proof}

\subsection{CRLB FOR ESTIMATION OF $\bs{p}_T$ AND $\bs{v}_T$}

To provide a benchmark for evaluating the performance of the previously proposed methods, this subsection derives the \gls{CRLB} for the joint estimation of $\bs{c}_T=\left[\bs{p}_T^T\ \bs{v}_T^T\right]^T \in \mathbb{R}^6$, treating $\bs{\alpha} \in \mathbb{C}^{CL}$ and $\bs{f}_{\mathcal{C}} \in \mathbb{C}^{CLN^2R_S}$ as random and deterministic nuisance parameters in the \gls{MAP} and \gls{ML} cases, respectively. As previously stated, let $\bs{y}_l(z)$ denote the received signal vector at sensing \gls{AP} $l \in\mathcal{L}$ over the $z$-th frequency-time resource of all \gls{DL} \gls{RB}-\gls{TS} pairs. Then, the collective vector of received samples over all sensing \glspl{AP} in $\mathcal{L}$ and all frequency-time resources in $\mathcal{Z}_S$ can be expressed as
\begin{equation}
   \bs{y}=\col\left(\left\{\left\{\bs{y}_l(z)\right\}_{l\in\mathcal{L}}\right\}_{z\in\mathcal{Z}_S}\right).
\end{equation}

Let $\bs{\varepsilon}=\left[\bs{c}_T^T\ \tilde{\bs{\alpha}}^T \ \tilde{\bs{f}}_{\mathcal{C}}^T\right]^T \in \mathbb{R}^V$, with $V=6+2(CL+CLN^2R_S)$, denote the vector of all parameters, including the parameters of interest in $\bs{c}_T$ and real-valued nuisance parameters in $\tilde{\bs{\alpha}}=\col\left(\left\{\tilde{\bs{\alpha}}_l\right\}_{l\in\mathcal{L}}\right)$, with $\tilde{\bs{\alpha}}_l=\left[\textrm{Re}\left\{\bs{\alpha}_l^T\right\}\ \textrm{Im}\left\{\bs{\alpha}_l^T\right\}\right]^T$, and $\tilde{\bs{f}}_{\mathcal{C}}=\col(\{\tilde{\bs{f}}_{\mathcal{C} l}\}_{l\in\mathcal{L}})$, with $\tilde{\bs{f}}_{\mathcal{C} l}=\left[\textrm{Re}\left\{\left(\bs{g}_{\mathcal{C} l}^{\NLOS}\right)^T\right\}\ \textrm{Im}\left\{\left(\bs{g}_{\mathcal{C} l}^{\NLOS}\right)^T\right\}\right]^T$. Conditioned on a realization of the nuisance parameters and the unknown composite clutter channel $\bs{f}_{\overline{\mathcal{C}}}$, the observation vector $\bs{y}$ follows a complex Gaussian distribution. Its covariance matrix
\begin{equation}
\begin{split}
    &\bs{R}_{\bs{\eta}\mid \bs{f}_{\overline{\mathcal{C}}}} \\
    &\ =\blkdiag\left(\left\{\left\{\bs{R}_{\bs{\gamma}_{\overline{\mathcal{C}}lr}^{\NLOS}\mid \bs{f}_{\overline{\mathcal{C}}l}}\right\}_{r\in\mathcal{R}_S}\right\}_{l\in\mathcal{L}}\right)+\sigma_u^2 \bs{I}_{N L R_S},
\end{split}
\end{equation}
with
\begin{equation}
    \bs{R}_{\gamma_{\overline{\mathcal{C}}lr}^{\rm NLOS}\mid \bs f_{\overline{\mathcal{C}}l}}
=\sum_{m,m'\in\overline{\mathcal{C}}}\bs G_{mlr}^{\rm NLOS}\,
\bs R_{\psi_{mm'r}}\big(\bs G_{m'lr}^{\rm NLOS}\big)^{H},
\end{equation}
and $\bs R_{\psi_{mm'r}}=\sum_{k\in\mathcal K_m\cap\mathcal K_{m'}}\bs w_{Cmkr}\bs w_{Cm'kr}^{H}$, is independent of the parameters of interest and the nuisance parameters; hence, the \gls{FIM} corresponding to this particular realization can be obtained as
\begin{equation}
   \bs{F}(\tilde{\bs{\alpha}},\tilde{\bs{f}}_{\mathcal{C}},\bs{f}_{\overline{\mathcal{C}}})
   =\begin{cases}
       \bs{F}_D(\tilde{\bs{\alpha}},\tilde{\bs{f}}_{\mathcal{C}},\bs{f}_{\overline{\mathcal{C}}})+\bs{F}_{\text{prior}}, & \text{MAP} \\
       \bs{F}_D(\tilde{\bs{\alpha}},\tilde{\bs{f}}_{\mathcal{C}},\bs{f}_{\overline{\mathcal{C}}}), & \text{ML},
    \end{cases}
\end{equation}
where
\begin{equation}
   \bs{F}_D(\tilde{\bs{\alpha}},\tilde{\bs{f}}_{\mathcal{C}},\bs{f}_{\overline{\mathcal{C}}})=2\textrm{Re}\left\{\frac{\partial \bs{y}^H}{\partial \bs{\varepsilon}}\bs{R}_{\bs{\eta}\mid \bs{f}_{\overline{\mathcal{C}}}}^{-1}\frac{\partial \bs{y}}{\partial \bs{\varepsilon}^T}\right\}
\end{equation}
is the realization-conditioned deterministic \gls{FIM}, and
\begin{equation}
   \bs{F}_{\text{prior}}=\blkdiag\left(\bs{0}_{6\times 6},\bs{R}_{\tilde{\bs{\alpha}}}^{-1},\bs{R}_{\tilde{\bs{f}}_{\mathcal{C}}}^{-1}\right)
\end{equation}
with
\begin{equation}
    \bs{R}_{\tilde{\bs{\alpha}}}=\frac{1}{2}\blkdiag\left(\left\{\begin{bmatrix}
                                      \textrm{Re}\left(\bs{R}_{\bs{\alpha}_l}\right) & -\textrm{Im}\left(\bs{R}_{\bs{\alpha}_l}\right) \\
                                      \textrm{Im}\left(\bs{R}_{\bs{\alpha}_l}\right) & \textrm{Re}\left(\bs{R}_{\bs{\alpha}_l}\right)
                                   \end{bmatrix}\right\}_{l\in\mathcal{L}}\right),
\end{equation}
and
\begin{equation}
    \bs{R}_{\tilde{\bs{f}}_{\mathcal{C}}}=\frac{1}{2}\blkdiag\left(\left\{\begin{bmatrix}
                                                   \textrm{Re}\left(\bs{R}_{\bs{f}_{\mathcal{C}l}}\right) & -\textrm{Im}\left(\bs{R}_{\bs{f}_{\mathcal{C}l}}\right) \\
                                                   \textrm{Im}\left(\bs{R}_{\bs{f}_{\mathcal{C}l}}\right) & \textrm{Re}\left(\bs{R}_{\bs{f}_{\mathcal{C}l}}\right)
                                                \end{bmatrix}\right\}_{l\in\mathcal{L}}\right),
\end{equation}
incorporates the prior matrix regularization. This formulation reflects that the estimator leverages the known prior probability distributions of $\tilde{\bs{\alpha}}$ and $\tilde{\bs{f}}_{\mathcal{C}}$, while assuming no prior information regarding the target parameters of interest in $\bs{c}_T$.


The \gls{FIM} admits a block structure, where the block matrix in the $a$-th row and the $b$-th column of $\bs{F}_D(\tilde{\bs{\alpha}},\tilde{\bs{f}}_{\mathcal{C}},\bs{f}_{\overline{\mathcal{C}}})$ can be expressed as
\begin{equation}
\begin{split}
&\left[\bs{F}_D(\tilde{\bs{\alpha}},\tilde{\bs{f}}_{\mathcal{C}},\bs{f}_{\overline{\mathcal{C}}})\right]_{a,b}=2\textrm{Re}\left\{\frac{\partial \bs{y}^H}{\partial \bs{\varepsilon}_a} \bs{R}_{\bs{\eta}\mid \bs{f}_{\overline{\mathcal{C}}}}^{-1} \frac{\partial \bs{y}}{\partial \bs{\varepsilon}_b^T} \right\} \\
&\quad=2\textrm{Re}\left\{\sum_{l\in\mathcal{L}}\sum_{z\in\mathcal{Z}_S}\frac{\partial \bs{y}_l^H(z)}{\partial \bs{\varepsilon}_a} \bs{R}_{\bs{\eta}_l\mid \bs{f}_{\overline{\mathcal{C}}l}}^{-1} \frac{\partial \bs{y}_l(z)}{\partial \bs{\varepsilon}_b^T} \right\},
\end{split}
\end{equation}
where
\begin{equation}
    \bs{R}_{\bs{\eta}_l\mid \bs{f}_{\overline{\mathcal{C}}l}}=\blkdiag\left(\left\{\bs{R}_{\bs{\gamma}_{\overline{\mathcal{C}}lr}^{\NLOS}\mid \bs{f}_{\overline{\mathcal{C}}l}}\right\}_{r\in\mathcal{R}_S}\right)+\sigma_u^2\bs{I}_{N R_S},
\end{equation}
and $\bs{\varepsilon}_a$ denotes the $a$-th parameter block of $\bs{\varepsilon}$ (i.e., $\bs{\varepsilon}_a \in \{\bs{p}_T,\,\bs{v}_T,\,\{\tilde{\bs{\alpha}}_{l'}\}_{l'\in\mathcal{L}},\,\{\tilde{\bs{f}}_{\mathcal{C}l'}\}_{l'\in\mathcal{L}}\}$). The corresponding Jacobians are provided in Appendix \ref{app:Jacobians}. Moreover, as the realization-conditioned deterministic \gls{FIM} can be written as
\begin{equation}
    \bs{F}_D(\tilde{\bs{\alpha}},\tilde{\bs{f}}_{\mathcal{C}},\bs{f}_{\overline{\mathcal{C}}})
                                              =\begin{bmatrix}
                                                  \bs{F}_{\bs{c}_T\bs{c}_T} & \bs{F}_{\bs{c}_T\tilde{\bs{\alpha}}} & \bs{F}_{\bs{c}_T\tilde{\bs{f}}_{\mathcal{C}}} \\
                                                  \bs{F}_{\bs{c}_T\tilde{\bs{\alpha}}}^T & \bs{F}_{\tilde{\bs{\alpha}}\tilde{\bs{\alpha}}} & \bs{F}_{\tilde{\bs{\alpha}}\tilde{\bs{f}}_{\mathcal{C}}} \\
                                                  \bs{F}_{\bs{c}_T\tilde{\bs{f}}_{\mathcal{C}}}^T & \bs{F}_{\tilde{\bs{\alpha}}\tilde{\bs{f}}_{\mathcal{C}}}^T & \bs{F}_{\tilde{\bs{f}}_{\mathcal{C}}\tilde{\bs{f}}_{\mathcal{C}}}
                                               \end{bmatrix},
\end{equation}
then the \gls{CRLB} matrix for the desired parameters in $\bs{c}_T$, conditioned on a specific realization of the nuisance parameters and the unknown clutter channel $\bs{f}_{\overline{\mathcal{C}}}$, can be obtained based on the iterative application of the Schur complement as
\begin{equation}
\begin{split}
    &\textrm{CRLB}_{\bs{c}_T}(\tilde{\bs{\alpha}},\tilde{\bs{f}}_{\mathcal{C}},\bs{f}_{\overline{\mathcal{C}}}) \\
    &\quad=\left(\bs{S}_{\bs{c}_T\bs{c}_T/\tilde{\bs{f}}_{\mathcal{C}}}-\bs{S}_{\bs{c}_T\tilde{\bs{\alpha}}/\tilde{\bs{f}}_{\mathcal{C}}}\bs{S}_{\tilde{\bs{\alpha}}\tilde{\bs{\alpha}}/\tilde{\bs{f}}_{\mathcal{C}}}^{-1}\bs{S}_{\bs{c}_T\tilde{\bs{\alpha}}/\tilde{\bs{f}}_{\mathcal{C}}}^T\right)^{-1},
\end{split}
\label{eq:conditional_CRLB}
\end{equation}
where
\begin{equation}
   \bs{S}_{\bs{c}_T\bs{c}_T/\tilde{\bs{f}}_{\mathcal{C}}}=\bs{F}_{\bs{c}_T\bs{c}_T}-\bs{F}_{\bs{c}_T\tilde{\bs{f}}_{\mathcal{C}}}\left(\bs{F}_{\tilde{\bs{f}}_{\mathcal{C}}\tilde{\bs{f}}_{\mathcal{C}}}+\bs{R}_{\tilde{\bs{f}}_{\mathcal{C}}}^{-1}\right)^{\dagger}\bs{F}_{\bs{c}_T\tilde{\bs{f}}_{\mathcal{C}}}^T,
\end{equation}
\begin{equation}
   \bs{S}_{\bs{c}_T\tilde{\bs{\alpha}}/\tilde{\bs{f}}_{\mathcal{C}}}=\bs{F}_{\bs{c}_T\tilde{\bs{\alpha}}}-\bs{F}_{\bs{c}_T\tilde{\bs{f}}_{\mathcal{C}}}\left(\bs{F}_{\tilde{\bs{f}}_{\mathcal{C}}\tilde{\bs{f}}_{\mathcal{C}}}+\bs{R}_{\tilde{\bs{f}}_{\mathcal{C}}}^{-1}\right)^{\dagger}\bs{F}_{\tilde{\bs{\alpha}}\tilde{\bs{f}}_{\mathcal{C}}}^T,
\end{equation}
and
\begin{equation}
    \bs{S}_{\tilde{\bs{\alpha}}\tilde{\bs{\alpha}}/\tilde{\bs{f}}_{\mathcal{C}}}=\bs{F}_{\tilde{\bs{\alpha}}\tilde{\bs{\alpha}}}+\bs{R}_{\tilde{\bs{\alpha}}}^{-1}-\bs{F}_{\tilde{\bs{\alpha}}\tilde{\bs{f}}_{\mathcal{C}}}\left(\bs{F}_{\tilde{\bs{f}}_{\mathcal{C}}\tilde{\bs{f}}_{\mathcal{C}}}+\bs{R}_{\tilde{\bs{f}}_{\mathcal{C}}}^{-1}\right)^{\dagger}\bs{F}_{\tilde{\bs{\alpha}}\tilde{\bs{f}}_{\mathcal{C}}}^T,
    \label{eq:S_tilde_alpha_tilde_alpha_tilde_f_C}
\end{equation}
where $\boldsymbol{R}_{\tilde{\boldsymbol{\alpha}}}^{-1}$ and
$\boldsymbol{R}_{\tilde{\boldsymbol{f}}_{\mathcal{C}}}^{-1}$ are set to zero when the corresponding parameters are treated as deterministic (both in the ML case, only one in the hybrid MAP/ML cases).


\subsection{LOW-COMPLEXITY ESTIMATION OF $\bs{p}_T$ AND $\bs{v}_T$}
\label{subsec:low_complexity_estimation}

To solve \eqref{eq:optimization_function} at an affordable cost, we resort to line search methods, such as Newton-based algorithms, which iterate from an initial point $\bar{\boldsymbol{c}}_T$ to the ultimate estimate $\hat{\boldsymbol{c}}_T$. Under suitable regularity conditions, local convergence can be guaranteed when the initialization is sufficiently close to the solution, since the objective $\Lambda(\bs{y} | \bs{c})$ is locally concave around the true value \cite{Zhang26}.

More precisely, starting from $\hat{\bs{c}}_T^{(0)} = \bar{\bs{c}}_T$, the Newton method will update the $u$-th estimate as follows:
\begin{equation}
    \hat{\bs{c}}_T^{(u + 1)} = \hat{\bs{c}}_T^{(u)} - \varkappa_{u} (\nabla^2\Lambda(\bs{y} | \hat{\bs{c}}_T^{(u)}))^{-1}\nabla \Lambda(\bs{y} | \hat{\bs{c}}_T^{(u)}),
\end{equation}
where $\varkappa_u$, $\nabla^2\Lambda(\bs{y} | \hat{\bs{c}}_T^{(u)})$, and $\nabla \Lambda(\bs{y} | \hat{\bs{c}}_T^{(u)})$ are the step size, Hessian, and gradient at iteration $u$, respectively. However, calculating the Hessian can be computationally intensive, so we advocate for a quasi-Newton approach in which the (negative) Hessian is approximated by a positive definite matrix such that $\bs{H}_u \approx -\nabla^2\Lambda(\bs{y} | \hat{\bs{c}}_T^{(u)})$ \cite{Boyd04}. For instance, \cite{Zhang26} employs the Gauss-Newton algorithm, whose formulation is designed for nonlinear least-squares problems. Since the considered objective does not exhibit this structure, we instead adopt the more general \gls{BFGS} (Broyden--Fletcher--Goldfarb--Shanno) quasi-Newton method \cite{Liu21b}, i.e.,
\begin{equation}
    \bs{H}_{u+1} = \bs{H}_u + \frac{\bs{h}_{u} \bs{h}_{u}^T}{\bs{h}_{u}^T \Delta \bs{c}_u} - \frac{\bs{H}_u \Delta \bs{c}_u \Delta \bs{c}_u^T \bs{H}_u^T}{\Delta \bs{c}_u^T \bs{H}_u \Delta \bs{c}_u},
\end{equation}
with $\bs{h}_u = \nabla \Lambda(\bs{y} | \hat{\bs{c}}_T^{(u)}) - \nabla \Lambda(\bs{y} | \hat{\bs{c}}_T^{(u + 1)})$ and $\Delta \bs{c}_u = \hat{\bs{c}}_T^{(u + 1)} - \hat{\bs{c}}_T^{(u)}$. Notably, positive definiteness is preserved provided that $\bs{H}_0$ is positive definite and $\Delta \bs{c}_u^T\bs{h}_u > 0$. By means of the Sherman--Morrison--Woodbury formula, we can update the inverse of this matrix directly; that is,
\begin{equation}
    \begin{split}
        \bs{H}_{u+1}^{-1} =& \bs{H}_u^{-1} + d_u^2(\Delta \bs{c}_u^T\bs{h}_u + \bs{h}_u^T \bs{H}_u^{-1}\bs{h}_u)(\Delta \bs{c}_u\Delta \bs{c}_u^T) \\
        &- d_u(\bs{H}_u^{-1}\bs{h}_u\Delta \bs{c}_u^T + \Delta \bs{c}_u \bs{h}_u^T \bs{H}_u^{-1}),
    \end{split}
\end{equation}
where $d_u = 1/(\Delta \bs{c}_u^T\bs{h}_u)$. Finally, all that is left is to derive the gradient $\nabla \Lambda(\bs{y} | \bs{c})$ w.r.t. the unknown parameter $\bs{c}$. The analytical expression is available in Appendix~\ref{ap:gradient}.

\begin{remark}
The performance of the above methods depends heavily on the initialization. As discussed in the numerical experiments, finding a suitable initial point can be challenging in the scenario under evaluation. The simplest option is to choose the centroid of the region to be inspected as the candidate. However, although this might be sufficient for detecting targets at sufficiently high \gls{SNR}, its detection performance deteriorates at low \gls{SNR}. Moreover, even under favorable conditions, the localization performance tends to be very poor. Another possibility is to follow the rationale in \cite{Zhang26}, where the authors apply a coarse grid search to identify the point where the objective (here, the \gls{MAPRT}) is maximum; that is, $\bar{\bs{c}}_T = \argmax_{\bs{c} \in \mathcal{G}} \Lambda(\bs{y}|\bs{c})$, where $\mathcal{G}$ denotes the set of candidates within the 6D grid. However, finding a good starting point requires a relatively fine grid resolution, which can entail a prohibitive computational burden. We therefore use \gls{PSO}, a derivative-free algorithm that iteratively updates a set of candidate solutions (particles) according to their individual best positions and the best position found by the swarm. Although it does not guarantee global optimality, it can provide a good starting point at a much lower cost than a fine grid, as studied in Section~\ref{sec:Numerical_results}.
\end{remark}

\section{PRECODER DESIGN AND DL POWER ALLOCATION}
\label{sec:precoder_DL_power}

\subsection{PAYLOAD DATA PRECODER} 

By leveraging the \gls{UL}-\gls{DL} duality principle~\cite{Demir21}, the \gls{CPU} can derive the scalable centralized precoding vector for transmitting payload data to the $k$-th \gls{MS} over the $r$-th \gls{RB}-\gls{TS} pair from its corresponding combining vector, as follows
\begin{equation}
    {\bs{w}_C}_{kr}=\col\left(\left\{{\bs{w}_C}_{mkr}\right\}_{m\in\mathcal{M}_k}\right)=\sqrt{{p_C}_{kr}}\frac{\bs{v}_{kr}}{\sqrt{\mathbb{E}\left\{\left\|\bs{v}_{kr}\right\|^2\right\}}},
\label{eq:w_kr}
\end{equation}
where ${p_C}_{kr}$ is used to denote the \gls{DL} transmit power allocation coefficient applied to \gls{MS} $k$ over this particular \gls{RB}-\gls{TS} pair, and $\bs{v}_{kr}$ is the corresponding \gls{UL} combiner.

\subsection{SENSING PRECODERS}
\label{subsec:sensing_precoders}

When the \gls{CF-mMIMO}-based \gls{ISAC} system aims to determine the presence or absence of a target within the sensing region and, if present, to estimate the target position $\bs{p}_T$ and velocity $\bs{v}_T$, it relies on the measurement vector $\bs{y}$. This measurement is obtained assuming that all cooperating \glspl{AP}, including both communication and sensing \glspl{AP}, are coordinated to steer toward the sensing region. However, because the sensing region occupies a finite volume, we must select a reference point within the sensing region toward which the \glspl{AP} are steered during precoder design. A natural choice is the centroid of the sensing region, denoted by $\bs{p}_C$. The sensing signal transmitted by a communication \gls{AP} $m \in \mathcal{C}$ is ${\bs{w}_S}_{mr} x_r(z)$ and, up to multiplicative constants, the component of this signal observed at the centroid of the sensing region is ${\bs{a}_{CT}}_m^T(\bs{p}_C){\bs{w}_S}_{mr} x_r(z)$. Therefore, once the azimuth and elevation angles ${\varphi_{CT}}_m(\bs{p}_C)$ and ${\vartheta_{CT}}_m(\bs{p}_C)$ associated with the centroid position are specified, the $m$-th communication \gls{AP} can construct an estimate of the corresponding propagation channel as
\begin{equation}
   {\hat{\bs{h}}_S}_m
   = {\bs{a}_{CT}}_m(\bs{p}_C)
   = \bs{a}\!\left({\varphi_{CT}}_m(\bs{p}_C),{\vartheta_{CT}}_m(\bs{p}_C)\right).
\end{equation}
To maximize the sensing power delivered to the centroid location, a straightforward approach is to use a \gls{MRT} precoder aligned with ${\hat{\bs{h}}_S}_m$. Nevertheless, this choice ignores interference that may be inflicted on payload data transmissions intended for the \glspl{MS}. To explicitly address this issue, we define the set $\mathcal{J} = \cup_{m\in\mathcal{C}}\mathcal{K}_m$, which contains the $J$ \glspl{MS} that are partially served by the communication \glspl{AP} participating in the sensing of the target region. For analytical convenience, the \glspl{MS} $k \in \mathcal{J}$ are indexed in descending order of the quantity $\tr\!\left(\bs{R}_{C k}\right)=N\sum_{m\in\mathcal{C}}\beta_{mk}$, which reflects a decreasing level of potential interference induced by the transmissions from the \glspl{AP} in $\mathcal{C}$. Let $\bs{H}_{\mathcal{C}\mathcal{J}r} = \mat\!\left(\left\{\bs{h}_{\mathcal{C} k r}\right\}_{k \in \mathcal{J}}\right)$ denote the $(C N \times J)$ matrix obtained by stacking the channel vectors between each \gls{MS} in $\mathcal{J}$ and the communication \glspl{AP} responsible for the sensing region over the $r$-th \gls{RB}-\gls{TS} pair. In a scalable \gls{CF-mMIMO}-based \gls{ISAC} system, the \glspl{AP} in $\mathcal{C}$ and, by extension, the associated coordinating \gls{CPU}, are assumed to have access to the channel estimation matrices
\begin{equation}
    \hat{\bs{H}}_{\mathcal{C}\mathcal{J}r}
    = \mat\!\left(\left\{\hat{\bs{h}}_{\mathcal{C} k r}\right\}_{k\in\mathcal{J}}\right),\quad\forall r \in \mathcal{R}_S.
\end{equation}

Using \eqref{eq:r_d_k_z}, the stacked vector collecting the received samples at the \glspl{MS} belonging to $\mathcal{J}$ during the $z$-th symbol interval can be expressed, as a function of $\hat{\bs{H}}_{\mathcal{C}\mathcal{J}r}$, as
\begin{equation}
    \begin{split}
       \bs{r}_{\mathcal{J}}(z) =& \col\left(\left\{{r_d}_{kr}(z)\right\}_{k\in\mathcal{J}}\right) \\
                               =& \hat{\bs{H}}_{\mathcal{C}\mathcal{J}r}^H{\bs{w}_S}_r x_r(z) + \tilde{\bs{H}}_{\mathcal{C}\mathcal{J}r}^H{\bs{w}_S}_r x_r(z) \\
                                & +\sum_{k'\in\mathcal{K}}\bs{H}_{\mathcal{M}_{k'}\mathcal{J}r}^H{\bs{w}_C}_{k'r} {s_d}_{k'r}(z) +\bs{n}_{\mathcal{J}}(z),
    \end{split}
\label{eq:r_C_J}
\end{equation}
where the matrix $\tilde{\bs{H}}_{\mathcal{C}\mathcal{J}r}=\bs{H}_{\mathcal{C}\mathcal{J}r}-\hat{\bs{H}}_{\mathcal{C}\mathcal{J}r}$ accounts for the channel estimation errors, and $\bs{H}_{\mathcal{M}_{k'}\mathcal{J}r}=\mat\left(\left\{\bs{h}_{\mathcal{M}_{k'} k r}\right\}_{k\in\mathcal{J}}\right)$. The first term on the \gls{RHS} of \eqref{eq:r_C_J} corresponds to the interference observed by the \glspl{MS} in $\mathcal{J}$ due to the sensing signals radiated by the communication \glspl{AP} in $\mathcal{C}$ and propagated through the estimated channels. When $C N > J$, this interference contribution can be entirely suppressed by projecting the \gls{MRT} precoder onto the null space of $\hat{\bs{H}}_{\mathcal{C}\mathcal{J}r}^H$. Conversely, if $C N \leq J$, such a projection is no longer possible. In this regime, an alternative strategy consists in projecting the \gls{MRT} precoder onto the null space of $\hat{\bs{H}}_{\mathcal{C}\mathcal{J}(1:C N-1)r}^H$, i.e., considering only the $(C N - 1)$ \glspl{MS} that are expected to experience the strongest interference from the sensing transmissions generated by the \glspl{AP} in $\mathcal{C}$. To formalize this construction, we introduce the set
\begin{equation}
    \overline{\mathcal{J}}=\begin{cases}
        \mathcal{J}, & C N>J, \\
        \mathcal{J}(1:C N-1), & C N\leq J,
    \end{cases}
\end{equation}
and consider the reduced eigenvalue decomposition
\begin{equation}
    \hat{\bs{H}}_{\mathcal{C}\overline{\mathcal{J}}r}\hat{\bs{H}}_{\mathcal{C}\overline{\mathcal{J}}r}^H=\bs{U}_r \bs{E}_r \bs{U}_r^H,
    \label{eq:eigen_decomposition}
\end{equation}
where $\bs{E}_r \in \mathbb{R}^{e_r \times e_r}$ contains the $e_r$ non-zero eigenvalues along its main diagonal, and $\bs{U}_r \in \mathbb{C}^{CN \times e_r}$ gathers the associated eigenvectors. Based on this decomposition, the sensing precoder is defined as
\begin{equation}
   {\bs{w}_S}_r=\sqrt{{p_S}_r}\frac{{\overline{\bs{w}}_S}_r}{\sqrt{\mathbb{E}\left\{\left\|{\overline{\bs{w}}_S}_r\right\|^2\right\}}},
\label{eq:w_S_r}
\end{equation}
with
\begin{equation}
    {\overline{\bs{w}}_S}_r=\left(\bs{I}_{CN} - \bs{U}_r\bs{U}_r^H\right) \hat{\bs{h}}_S^*,
\end{equation}
where $\hat{\bs{h}}_S=\col\left(\left\{{\hat{\bs{h}}_S}_m\right\}_{m\in\mathcal{C}}\right)$ denotes the concatenated channel estimate between the centroid of the sensing region and the communication \glspl{AP} in $\mathcal{C}$. The matrix $\left(\bs{I}_{CN} - \bs{U}_r\bs{U}_r^H\right)$ acts as a projector onto the null space, while ${p_S}_r$ controls the transmit power allocated to the sensing waveform on this particular \gls{RB}-\gls{TS} pair.

\subsection{DL POWER ALLOCATION}\label{subsect:DL_power_allocation}

In the \gls{DL}, the aggregate transmit power devoted to payload data transmission toward the $k$-th \gls{MS}, proportional to ${p_C}_{kr}$, together with the power allocated to sensing signal transmission toward the sensing region, proportional to ${p_S}_r$, is spread across the channels of the \glspl{AP} according to the normalized precoding vectors specified in \eqref{eq:w_kr} and \eqref{eq:w_S_r}. Although several scalable power control schemes for \gls{CF-mMIMO} systems have been proposed in the literature (see, e.g., \cite{Bjornson20_Scalable,Interdonato19ubiquitous}), a commonly adopted solution in this framework is the strategy introduced by Demir \emph{et al.} in \cite[Section~7.2.2]{Demir21}. This scheme provides enough flexibility to address the joint communication-sensing power allocation problem considered here, while also supporting service prioritization mechanisms, i.e., enabling the system to favor sensing tasks over data transmission, or vice versa. The power allocation rule adopted in this work reads as
\begin{equation}
    {p_S}_r=(1-\nu_p) \frac{P_d}{{\phi_S}_r} \left(\sum_{m\in\mathcal{C}} \frac{1}{4\pi {d_C^2}_m}\right)^\upsilon {\omega_S}_r^{-\overline{\kappa}},
    \label{eq:pSr}
\end{equation}
\begin{equation}
    {p_C}_{kr}=\nu_p\frac{P_d}{{\phi_C}_{kr}} \left(\sum_{m\in\mathcal{M}_k} \beta_{mk}\right)^\upsilon {\omega_C}_{kr}^{-\overline{\kappa}},
\end{equation}
where ${d_C}_m$ represents the distance between the $m$-th communication \gls{AP} and the centroid of the sensing region. The normalization term ${\phi_S}_r$ is defined as
\begin{equation}
\begin{split}
    {\phi_S}_r=\max_{m'\in\mathcal{C}}\Bigg[&\nu_p\sum_{k'\in\mathcal{K}_{m'}} \left(\sum_{m\in\mathcal{M}_{k'}} \beta_{m k'}\right)^\upsilon {\omega_C}_{k'r}^{1-\overline{\kappa}}\\
                                              &+ (1-\nu_p) \left(\sum_{m\in\mathcal{C}} \frac{1}{4 \pi {d_C^2}_m}\right)^\upsilon {\omega_S}_r^{1-\overline{\kappa}}\Bigg],
\end{split}
\end{equation}
while the corresponding normalization factor for the $k$-th communication user is given by
\begin{equation}
\begin{split}
    {\phi_C}_{kr}=\max_{m'\in\mathcal{M}_k}\Bigg[&\nu_p\sum_{k'\in\mathcal{K}_{m'}} \left(\sum_{m\in\mathcal{M}_{k'}} \beta_{m k'}\right)^\upsilon {\omega_C}_{k'r}^{1-\overline{\kappa}}\\
    &+ (1-\nu_p) \mathbbm{1}_{m'} \left(\sum_{m\in\mathcal{C}} \frac{1}{4 \pi {d_C^2}_m}\right)^\upsilon {\omega_S}_r^{1-\overline{\kappa}}\Bigg].
\end{split}
\end{equation}
The parameter $\nu_p \in [0,1]$ acts as a prioritization factor, allowing a continuous transition from a purely communication-oriented operation ($\nu_p=1$) to a sensing-only configuration ($\nu_p=0$). Moreover, $\mathbbm{1}_{m'}$ denotes an indicator function that takes the value~1 if $m' \in \mathcal{C}$ and~0 otherwise. This formulation is motivated by the heuristic \gls{UL} fractional power control rule in \cite{Demir21} and accounts for the per-\gls{AP} power constraints in \eqref{eq:DL_power_constraint} as well as the scaling coefficients ${\omega_S}_r$ and ${\omega_C}_{kr}$, defined as
\begin{equation}
    {\omega_S}_r=\max_{m\in\mathcal{C}} \frac{\mathbb{E}\left\{\left\|{\overline{\bs{w}}_S}_{mr}\right\|^2\right\}}{\mathbb{E}\left\{\left\|{\overline{\bs{w}}_S}_r\right\|^2\right\}},
\end{equation}
and
\begin{equation}
    {\omega_C}_{kr}=\max_{m\in\mathcal{M}_k} \frac{\mathbb{E}\left\{\left\|\bs{v}_{mkr}\right\|^2\right\}}{\mathbb{E}\left\{\left\|\bs{v}_{kr}\right\|^2\right\}},
    \label{eq:omega_C_k}
\end{equation}
which mitigate overly conservative power allocations that would otherwise force the \glspl{AP} to operate significantly below their available power budgets. Finally, the exponent $0\leq \overline{\kappa} \leq 1$ governs the relative power distribution among different \glspl{MS} and sensing target locations. The vectors ${\overline{\bs{w}}_S}_{mr}$ and $\bs{v}_{mkr}$ correspond to the portions of ${\overline{\bs{w}}_S}_r$ and $\bs{v}_{kr}$ implemented at the $m$-th \gls{AP}, respectively.

\section{NUMERICAL RESULTS}
\label{sec:Numerical_results}

Following the standard simulation methodology adopted for scalable \gls{CF-mMIMO} systems (see, e.g., \cite{Demir21} and the references therein), the $M_T$ \glspl{AP} and $K$ \glspl{MS} are independently placed according to a uniform distribution over a square region with side length $D$ meters. The numerical results are obtained from 500 independent network realizations, each defined by a random deployment of the \glspl{AP} and \glspl{MS} and comprising 100 independent small-scale fading realizations. To avoid boundary artifacts, we use a wrap-around topology, which reproduces the behavior of an unbounded network and provides homogeneous interference conditions throughout the simulation area.

Unless otherwise stated, and without loss of generality, we model the sensing region as a cuboidal region with dimensions of 4, 4, and 2 meters along the $x$, $y$, and $z$ axes, respectively. Its centroid is located at the center of the square coverage area in the $x$-$y$ plane and at an altitude of 15 meters. The target is assumed to occupy an arbitrary initial location within this region and move with a constant velocity in any of the three spatial dimensions. Specifically, each velocity component is assumed to lie within $[-4,4]$ m/s along the $x$ and $y$ axes and within $[-2,2]$ m/s along the $z$ axis.

The sensing APs (i.e., the APs in $\mathcal{L}$) are selected as the $L$ nodes closest to the centroid of the sensing region. From the remaining $M$ communication APs, selecting those that also participate in the sensing task (i.e., the APs in $\mathcal{C}$) requires balancing two conflicting objectives. On the one hand, APs located close to the centroid generally provide higher received signal power and, consequently, more reliable parameter estimation. On the other hand, selecting only the nearest nodes may create an unfavorable spatial configuration, particularly along the vertical dimension, where the aperture is limited by the AP heights. Therefore, the adopted strategy favors APs close to the sensing region while enforcing vertical diversity. Specifically, $\mathcal{C}$ is drawn from a slightly enlarged set of \glspl{AP} closest to the centroid, always including those with the minimum and maximum heights.

The propagation channel linking communication \gls{AP} $m$ and \gls{MS} $k$ can contain both \gls{LOS} and \gls{NLOS} components or be characterized exclusively by an \gls{NLOS} component. The probability of establishing a \gls{LOS} link is given by~\cite{3GPP36873}
\begin{equation}
   p_{\text{LOS}}(d_{mk})=\min\left(1,\frac{d_0}{d_{mk}}+\left(1-\frac{d_0}{d_{mk}}\right)e^{-\frac{d_{mk}}{2d_0}}\right),
\end{equation}
where $d_{mk}$ denotes the distance between \gls{AP} $m$ and \gls{MS} $k$, while $d_0$ is a scenario-dependent reference distance. Accordingly, in the channels \eqref{eq:h_mkr_LOS} and \eqref{eq:h_mkr_NLOS}, the Ricean factor is assigned as $K_{mk}=0$ with probability $1-p_{\text{LOS}}(d_{mk})$, corresponding to a purely \gls{NLOS} propagation environment. Otherwise, with probability $p_{\text{LOS}}(d_{mk})$, the channel is assumed to experience \gls{LOS} propagation, and the Ricean factor is generated according to the log-normal distribution $10 \log_{10}(K_{mk}) \sim \mathcal{N}\left(\mu_K,\sigma_K^2\right)$. The large-scale propagation effects are captured by the channel gain $\beta_{mk}$ modeled as
\begin{equation}
   \beta_{mk}= 10^{-\left(\alpha+10 \beta\log_{10}(d_{mk})+\chi_{mk}\right)/10},
\end{equation}
where the random variable $\chi_{mk} \sim \mathcal{N}\left(0,\sigma_\chi^2\right)$ models shadow fading. The spatial correlation model for $\chi_{mk}$ follows \cite[(54)-(55)]{Ngo17}, and the parameters $\alpha$, $\beta$, and $\sigma_\chi$ are those of the 3D urban microcell model in \cite{3GPP36873} for the corresponding propagation condition (LOS or NLOS), evaluated at the carrier frequency $f_0$ and the actual AP and MS heights.

\begin{table}[!t]
\renewcommand{\arraystretch}{1}
\caption{\small Summary of default simulation parameters}
\label{tab:default_parameters}
\centering
\begin{tabular}{l|c}
\hline
\bfseries Parameter & \bfseries Value\\
\hline
\footnotesize {Side of the square coverage area: $D$} & \footnotesize {500 m}\\
\footnotesize {Carrier frequency: $f_0$} & \footnotesize {3.5 GHz}\\
\footnotesize {System bandwidth: $B$} & \footnotesize {100 MHz}\\
\footnotesize {Number of useful subcarriers: $N_c$} & \footnotesize {3276 subcarriers}\\
\footnotesize {Number of subcarriers per RB: $N_s$} & \footnotesize {12 subcarriers}\\
\footnotesize {Number of sensing RB-TS pairs: $R_S$} & \footnotesize {16 RB-TSs}\\
\footnotesize {Separation between subcarriers: $\Delta f$} & \footnotesize {30 kHz}\\
\footnotesize {Number of UL/DL OFDM symbols/RB: $N_u/N_d$} & \footnotesize {7/7 symbols}\\
\footnotesize {Time slot duration: $(N_u+N_d)T_o$} & \footnotesize {0.5 ms}\\
\footnotesize {Number of \glspl{AP} in the network: $M_T/C/L$} & \footnotesize {40/10/2 \glspl{AP}}\\
\footnotesize {Number of antennas at the \glspl{AP}: $N$} & \footnotesize {2 antennas}\\
\footnotesize {AP height minimum/span}: ${h_{AP}}_{min}/\Delta h_{AP}$ & \footnotesize {6/24 m} \\
\footnotesize {Number of \glspl{MS}: $K$} & \footnotesize {15 \glspl{MS}}\\
\footnotesize {MS antenna height} & \footnotesize {1.65 m} \\
\footnotesize {Equivalent receiver input noise density} & \footnotesize {-167 dBm/Hz} \\
\footnotesize {Available power per symbol at the \glspl{AP}: $P_d$} & \footnotesize {0.6 mW}\\
\footnotesize {Available power per symbol at the \glspl{MS}: $P_u=P_p$} & \footnotesize {0.3 mW}\\
\footnotesize {Power control coefficients: $\upsilon$, $\overline{\kappa}$} & \footnotesize {-0.5, 0.5} \\
\footnotesize {Number of TSs in the observation window: $N_{TS}$} & \footnotesize {128 TSs} \\
\footnotesize {Training phase size: $\tau_p$} & \footnotesize {15 samples}\\
\footnotesize {LOS reference distance: $d_0$} & \footnotesize {18 m}\\
\footnotesize {Shadow fading decorrelation distance: $d_{\text{dcorr}}$} & \footnotesize {9 m}\\
\footnotesize {Shadow fading correlation among \glspl{AP}} & \footnotesize {0.5}\\
\footnotesize {Ricean $K$-factor distribution: $\mu_K$, $\sigma_K$} & \footnotesize {9 dB, 5 dB}\\
\footnotesize {Azimuth and elevation ASDs} & \footnotesize{$15^\circ$}\\
\footnotesize {Coherence bandwidth: $B_c$} & \footnotesize {4 MHz} \\
\footnotesize {Maximum Doppler frequency: $f_D$} & \footnotesize {10 Hz} \\
\footnotesize {Prioritization factor: $\nu_p$} & \footnotesize{$10^{-3}$}\\
\footnotesize {Clutter suppression coefficient: $\varepsilon_c$} & \footnotesize{$0.1$}\\
\footnotesize {Target \gls{RCS} variance: $\sigma_{rcs}^2$} & \footnotesize{$0$ dBsm}\\
\hline
\end{tabular}
\end{table}

The large-scale fading coefficient associated with the \gls{LOS} bistatic sensing path between the $m$-th communication \gls{AP} and the $l$-th sensing \gls{AP}, excluding the contribution of the target's bistatic \gls{RCS}, is, for a target located at an arbitrary position $\bs{p}$, given by the bistatic radar range equation \cite{Richards10}
\begin{equation}
   \lambda_{ml}(\bs{p})=\frac{\lambda_c^2}{(4\pi)^3 {d_{CT}}_m^2(\bs{p}) {d_{ST}}_l^2(\bs{p})},
\end{equation}
where $\lambda_c$ represents the carrier wavelength, while ${d_{CT}}_m(\bs{p})$ and ${d_{ST}}_l(\bs{p})$ denote the distances from the potential target location $\bs{p}$ to the $m$-th communication \gls{AP} and the $l$-th sensing \gls{AP}, respectively.

The large-scale fading coefficient associated with the \gls{NLOS} link between the $m$-th communication \gls{AP} and the $l$-th sensing \gls{AP} is given by
\begin{equation}
   \xi_{ml}=\varepsilon_c 10^{-\left(\alpha+10 \beta\log_{10}(d_{ml})+\chi_{ml}\right)/10},
\end{equation}
where $\varepsilon_c\in(0,1)$ is the clutter suppression coefficient, which scales the power of the residual clutter (smaller values correspond to more effective suppression). The random variable $\chi_{ml} \sim \mathcal{N}\left(0,\sigma_\chi^2\right)$ models the shadowing component, whereas $d_{ml}$ denotes the separation between the two \glspl{AP}. The parameters $\alpha$, $\beta$, and $\sigma_\chi$ correspond to the conventional values used to model \gls{NLOS} propagation conditions \cite{3GPP36873}.

Both communication and sensing \glspl{AP} are assumed to employ \glspl{ULA} lying on the xy-plane, with adjacent antenna elements separated by half a wavelength. Under this configuration, the array response associated with azimuth and elevation angles $\varphi$ and $\vartheta$ is given by $\bs{a}\left(\varphi,\vartheta\right)=\left[1,e^{j\pi\sin \varphi \cos\vartheta}\ldots e^{j\pi(N-1)\sin \varphi \cos\vartheta}\right]^T$. The spatial correlation is characterized using the Gaussian local scattering model presented in \cite[Sec. 2.6]{Demir21}, where multipath components are assumed to cluster around nominal azimuth and elevation directions with Gaussian angular spreads specified by the corresponding \glspl{ASD}. Based on this model, the spatial correlation matrices ${\bs{C}_C}_{mk}$, ${\bs{C}_{CS}}_{ml}$, and ${\bs{C}_{SC}}_{ml}$ are obtained following the expressions in \cite[eqs. (2.18)-(2.19)]{Demir21}.

Unless otherwise specified, all simulation results are generated using the default parameter configuration summarized in Table \ref{tab:default_parameters}. These values are consistent with those adopted in the literature (see, e.g., \cite{Ngo17,3GPP36873,Bjornson20,Demir21,Femenias23,Behdad24,Femenias25,Femenias25_HWI} and the references therein). In addition, we assign training sequences to \glspl{MS} and construct cooperation clusters for user-centric operation, following the dynamic cooperation clustering strategy described in \cite[Subsection 4.4]{Demir21}.

\begin{figure}[t!]
\centering
\begin{subfigure}{0.48\linewidth}
\centering
   \includegraphics[height=6.2cm]{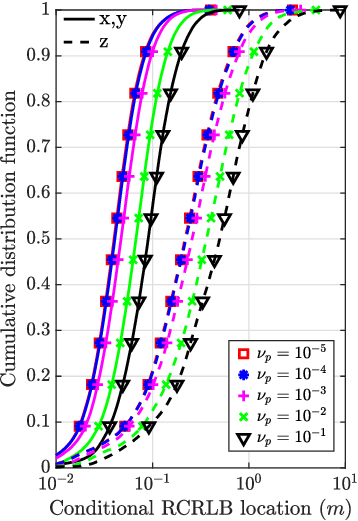}
   \label{fig:CRLB_p_T_nu_var}
\end{subfigure}
\,
\begin{subfigure}{0.48\linewidth}
\centering
   \includegraphics[height=6.2cm]{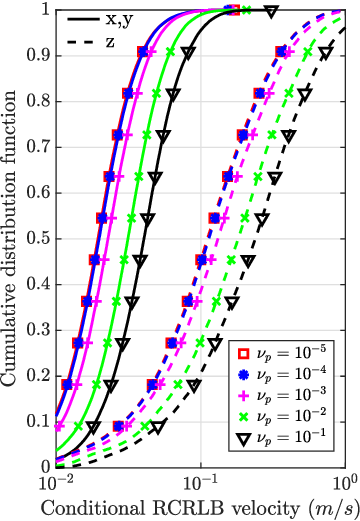}
   \label{fig:CRLB_v_T_nu_var}
\end{subfigure}
\\
\begin{subfigure}{0.96\linewidth}
\centering
   \includegraphics[height=6.2cm]{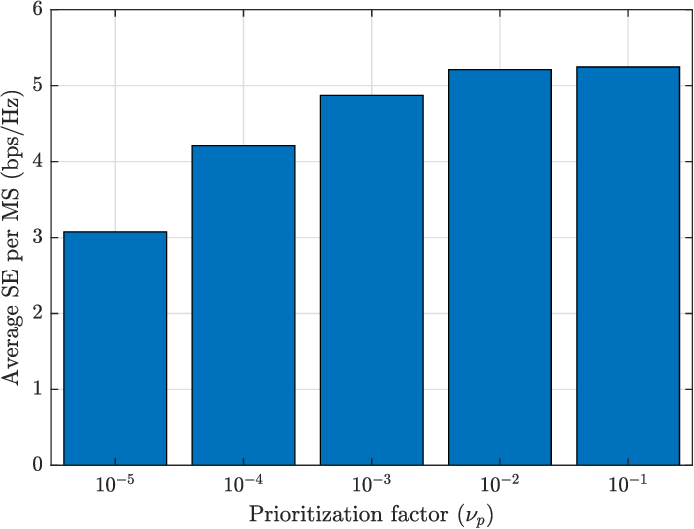}
   \label{fig:Average_SE_nu_var}
\end{subfigure}
\caption{Impact of the prioritization factor $\nu_p$ on both the CDF of the conditional \gls{RCRLB} for target location and velocity estimation and the achievable \gls{DL} \gls{SE} per user.}
\label{fig:CRLB_SE_nu_var}
\end{figure}

To illustrate the trade-off between sensing and communication performance in the proposed \gls{CF-mMIMO}-based \gls{ISAC} system, Fig. \ref{fig:CRLB_SE_nu_var} shows the \glspl{CDF} of the conditional \gls{RCRLB}, i.e., the square root of the \gls{CRLB} in \eqref{eq:conditional_CRLB}, for target position and velocity estimation, alongside the average \gls{SE} per user, as functions of the prioritization factor $\nu_p$ used in the \gls{DL} power allocation described in Section \ref{subsect:DL_power_allocation}. In the conditional \gls{RCRLB} \gls{CDF} plots, dashed lines correspond to the vertical $z$ dimension, whereas solid lines represent the joint performance in the horizontal $x$ and $y$ dimensions, with both dimensions being reported jointly because, owing to the symmetry of the considered scenario, their performance is statistically identical. As expected, estimation accuracy along the $z$-axis is significantly worse than in the horizontal plane. This behavior stems from the equivalent aperture formed by the distributed AP arrays, whose geometry provides substantially finer angular resolution in the $x$-$y$ plane than in the vertical direction. The same trend will be observed in the remaining figures.

The results reveal a clear trade-off between sensing and communication performance. For large values of the prioritization factor (i.e., $\nu_p \geq 10^{-2}$), corresponding to a communication-oriented system, the average \gls{SE} per user stays close to its maximum achievable value, while sensing performance degrades substantially as $\nu_p$ increases. Specifically, the maximum average achievable \gls{DL} \gls{SE} per user is 5.25 bps/Hz, attained for $\nu_p=1$. The average \gls{SE} decreases only marginally, to 5.24 bps/Hz and 5.21 bps/Hz for $\nu_p=10^{-1}$ and $\nu_p=10^{-2}$, respectively. In contrast, the \gls{RCRLB} increases substantially over the same range, highlighting how sensitive sensing performance is to the prioritization factor in this communication-oriented regime.

Conversely, small values of the prioritization factor (i.e., $\nu_p\leq 10^{-4}$) favor sensing at the expense of communication performance. In this regime, the \glspl{RCRLB} for both position and velocity estimation approach their respective minima, while the achievable \gls{SE} per user decreases markedly. For instance, reducing $\nu_p$ from $10^{-4}$ to $10^{-5}$ improves the horizontal-plane position \gls{RCRLB} only slightly, from 4.1 cm to 4 cm. However, this marginal improvement comes at the cost of a substantial reduction in the achievable \gls{SE} per user, from 4.21 bps/Hz to 3.07 bps/Hz.

For values of $\nu_p$ around $10^{-3}$, the results indicate a favorable trade-off between sensing and communications: the \glspl{RCRLB} for both position and velocity estimation remain close to their respective minima, while the achievable \gls{SE} per user remains close to its maximum. Accordingly, $\nu_p=10^{-3}$ is adopted as the default prioritization factor for the results presented in the subsequent figures.

\begin{figure}[t!]
\centering
\begin{subfigure}{0.48\linewidth}
\centering
   \includegraphics[height=6.2cm]{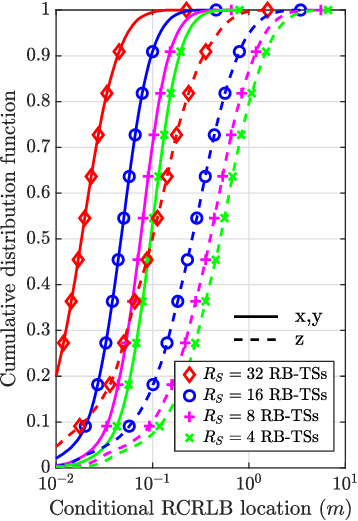}
   \label{fig:CRLB_p_T_N_RB_TS_var}
\end{subfigure}
\,
\begin{subfigure}{0.48\linewidth}
\centering
   \includegraphics[height=6.2cm]{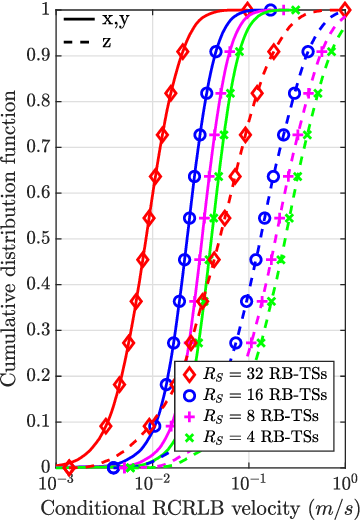}
   \label{fig:CRLB_v_T_N_RB_TS_var}
\end{subfigure}
\caption{Impact of the number of \gls{RB}-\gls{TS} pairs on the CDF of the conditional \gls{RCRLB} for target location and velocity estimation.}
\label{fig:CRLB_N_RB_TS_var}
\end{figure}

Figure \ref{fig:CRLB_N_RB_TS_var} depicts the \glspl{CDF} of the conditional \gls{RCRLB} for target position and velocity estimation as a function of the number of \gls{RB}-\gls{TS} pairs used during sensing. As the number of \gls{RB}-\gls{TS} pairs increases, both position and velocity estimation become progressively more accurate because the estimator exploits additional time- and frequency-domain diversity. Notably, over the considered range, the gains do not saturate: each doubling of $R_S$ yields a larger relative reduction of the \gls{RCRLB} than the previous one. This improvement, however, comes at the cost of a substantially higher computational burden, since the number of clutter parameters grows linearly with $R_S$. The choice of $R_S$ is therefore dictated by the affordable complexity. Unless otherwise stated, the remaining results are obtained with $R_S=16$ RB-TS pairs, which provides centimeter-level horizontal accuracy at moderate complexity.

It is worth emphasizing that not only the number of \gls{RB}-\gls{TS} pairs, but also their allocation over the time-frequency grid, influences estimation performance. Indeed, the design of optimal resource allocation strategies for \gls{ISAC} sensing has recently attracted considerable attention (see, for instance, \cite{Li25_OFDM_ISAC,Zhang26_OFDM_ISAC}), since different allocations provide different time-frequency apertures and, consequently, different estimation capabilities. A comprehensive investigation of this problem lies beyond the scope of this work. Hence, a simple yet representative allocation is adopted, where the selected \gls{RB}-\gls{TS} pairs are uniformly distributed along the perimeter of the rectangular time-frequency grid while always including its four corner points. This choice ensures that the estimator exploits the maximum available time and frequency span, thereby providing a large effective observation aperture. Although alternative strategies may lead to different quantitative \gls{CRLB} values, the qualitative trends reported throughout this paper are expected to remain essentially unchanged.

Quantitatively, the median conditional \gls{RCRLB} for horizontal localization decreases from about 9.5 cm for $R_S=4$ \gls{RB}-\gls{TS} pairs to about 1.8 cm for $R_S=32$ \gls{RB}-\gls{TS} pairs. Similarly, the median vertical \gls{RCRLB} is reduced from roughly 50 cm to 10 cm. The median horizontal-velocity \gls{RCRLB} decreases from approximately 4.1 cm/s for $R_S=4$ \gls{RB}-\gls{TS} pairs to about 0.86 cm/s for $R_S=32$ \gls{RB}-\gls{TS} pairs, and the corresponding median error along the vertical dimension is reduced from roughly 23.8 cm/s to 5 cm/s. Although these values can be further improved by increasing the number of \gls{RB}-\gls{TS} pairs, doing so rapidly increases computational cost.

\begin{figure}[t!]
\centering
\begin{subfigure}{0.48\linewidth}
\centering
   \includegraphics[height=6.2cm]{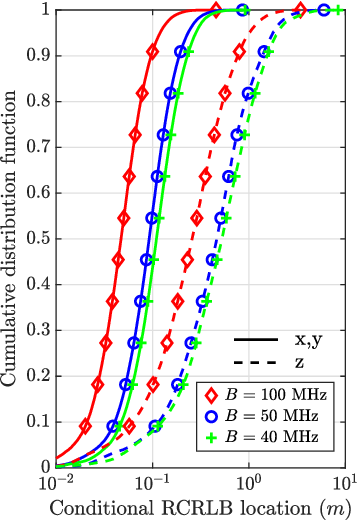}
   \label{fig:CRLB_p_T_Bw_var}
\end{subfigure}
\,
\begin{subfigure}{0.48\linewidth}
\centering
   \includegraphics[height=6.2cm]{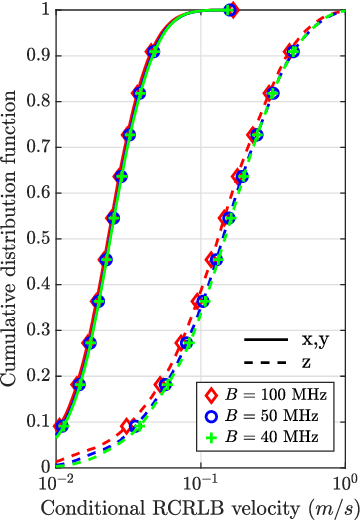}
   \label{fig:CRLB_v_T_Bw_var}
\end{subfigure}
\caption{Impact of system bandwidth (affects the frequency span of the grid of RB-TS pairs) on the CDF of the conditional \gls{RCRLB} for target location and velocity estimation.}
\label{fig:CRLB_Bw_var}
\end{figure}

\begin{figure}[t!]
\centering
\begin{subfigure}{0.48\linewidth}
\centering
   \includegraphics[height=6.2cm]{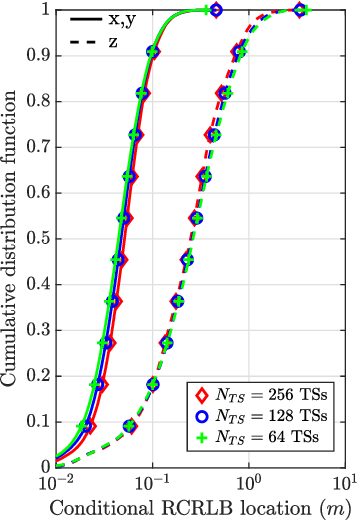}
   \label{fig:CRLB_p_T_N_TS_var}
\end{subfigure}
\,
\begin{subfigure}{0.48\linewidth}
\centering
   \includegraphics[height=6.2cm]{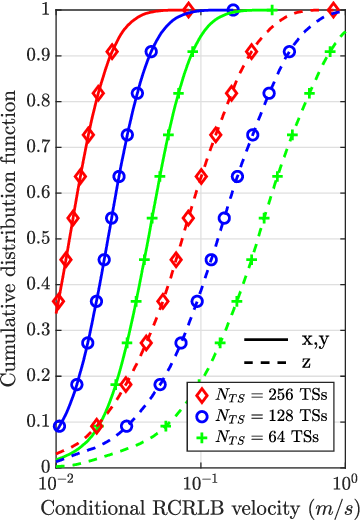}
   \label{fig:CRLB_v_T_N_TS_var}
\end{subfigure}
\caption{Impact of the temporal span of the grid of RB-TS pairs on the CDF of the conditional \gls{RCRLB} for target location and velocity estimation.}
\label{fig:CRLB_N_TS_var}
\end{figure}

Figures \ref{fig:CRLB_Bw_var} and \ref{fig:CRLB_N_TS_var} complement the previous results by separately evaluating how frequency and time apertures affect the \gls{CRLB} for target position and velocity estimation. Specifically, Fig. \ref{fig:CRLB_Bw_var} investigates the effect of the system bandwidth (or, equivalently, the number of useful subcarriers), whereas Fig. \ref{fig:CRLB_N_TS_var} analyzes the influence of the number of time slots spanned by the sensing grid. These two parameters primarily determine the resolution of delay and Doppler estimation, respectively, and therefore have largely decoupled effects on position and velocity estimation performance.

Figure \ref{fig:CRLB_Bw_var} presents the results obtained for system bandwidths of $B=40$, $50$, and $100$ MHz, corresponding to $N_c=1272$, $1596$, and $3276$ useful subcarriers, respectively. As expected, increasing the frequency span substantially improves the localization accuracy since a larger bandwidth provides finer delay resolution. For instance, the median horizontal localization conditional \gls{RCRLB} decreases from approximately 11 cm for $B=40$ MHz to about 4.7 cm for $B=100$ MHz, while a similar qualitative improvement is observed along the vertical dimension. In contrast, velocity estimation performance remains virtually unchanged because Doppler resolution is mainly determined by the observation time rather than the system bandwidth.

The complementary behavior is observed in Fig. \ref{fig:CRLB_N_TS_var}. Increasing the temporal span improves Doppler resolution and, consequently, velocity estimation accuracy, while having negligible impact on localization performance. In particular, when the sensing resources are distributed over a grid comprising only $N_{TS}=64$ \glspl{TS}, the median horizontal velocity conditional \gls{RCRLB} is approximately 4.3 cm/s, whereas it decreases to about 1.2 cm/s for $N_{TS}=256$ \glspl{TS}. Along the vertical dimension, the corresponding median values are approximately 24.8 cm/s and 7.5 cm/s, respectively.

Increasing $N_{TS}$ is not always desirable, despite the resulting improvement in velocity estimation. Indeed, the adopted signal model assumes that the target velocity remains constant throughout the observation interval, an assumption whose validity progressively deteriorates as the temporal span increases. Consequently, selecting $N_{TS}$ involves a trade-off between estimation accuracy and the validity of the underlying motion model. Unless otherwise stated, this work adopts $N_{TS}=128$ \glspl{TS} as a representative operating point that balances these two aspects.

\begin{figure}[t!]
\centering
\begin{subfigure}{0.48\linewidth}
\centering
   \includegraphics[height=6.2cm]{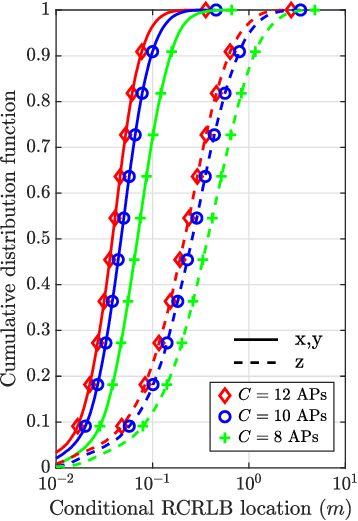}
   \label{fig:CRLB_p_T_C_var}
\end{subfigure}
\,
\begin{subfigure}{0.48\linewidth}
\centering
   \includegraphics[height=6.2cm]{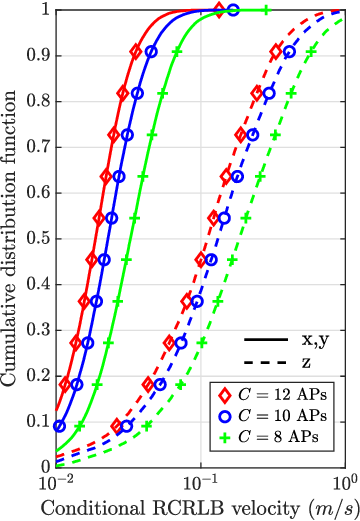}
   \label{fig:CRLB_v_T_C_var}
\end{subfigure}
\caption{Impact of the number of communication APs collaborating in the sensing process on the CDF of the conditional \gls{RCRLB} for target location and velocity estimation.}
\label{fig:CRLB_C_var}
\end{figure}

\begin{figure}[t!]
\centering
\begin{subfigure}{0.48\linewidth}
\centering
   \includegraphics[height=6.2cm]{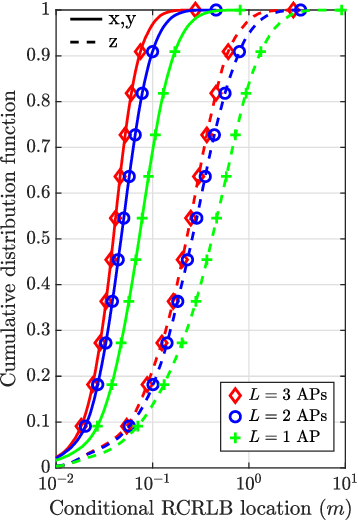}
   \label{fig:CRLB_p_T_L_var}
\end{subfigure}
\,
\begin{subfigure}{0.48\linewidth}
\centering
   \includegraphics[height=6.2cm]{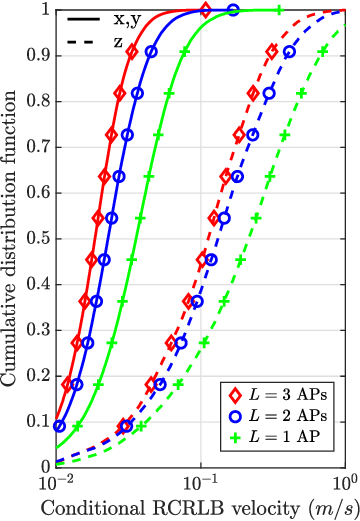}
   \label{fig:CRLB_v_T_L_var}
\end{subfigure}
\caption{Impact of the number of sensing APs on the CDF of the conditional \gls{RCRLB} for target location and velocity estimation.}
\label{fig:CRLB_L_var}
\end{figure}

\begin{figure}[t!]
\centering
\begin{subfigure}{0.48\linewidth}
\centering
   \includegraphics[height=6.2cm]{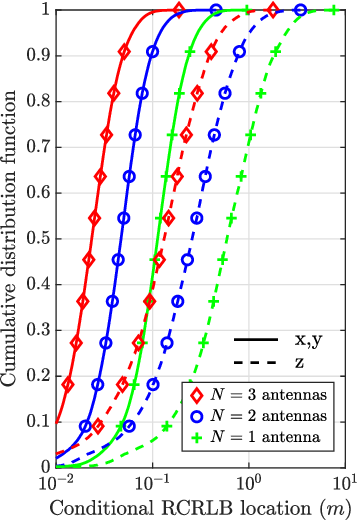}
   \label{fig:CRLB_p_T_N_var}
\end{subfigure}
\,
\begin{subfigure}{0.48\linewidth}
\centering
   \includegraphics[height=6.2cm]{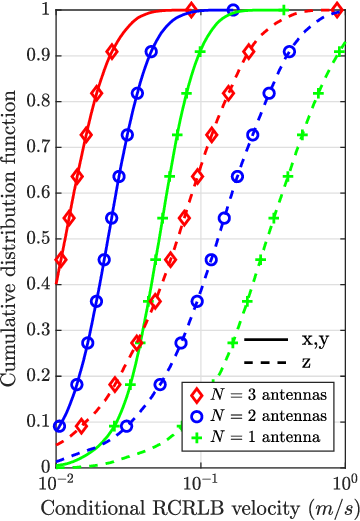}
   \label{fig:CRLB_v_T_N_var}
\end{subfigure}
\caption{Impact of the number of antennas per AP on the CDF of the conditional \gls{RCRLB} for target location and velocity estimation.}
\label{fig:CRLB_N_var}
\end{figure}

The computational complexity of a \gls{CF-mMIMO} \gls{ISAC} architecture is largely determined by the number of communication \glspl{AP} participating in the sensing process, the number of dedicated sensing \glspl{AP}, and the number of antennas per \gls{AP}. The impact of these architectural parameters on the \gls{CRLB} associated with target position and velocity estimation is investigated in Figs. \ref{fig:CRLB_C_var}-\ref{fig:CRLB_N_var}. Although they correspond to different design choices, all three parameters increase the amount of spatial information collected by the sensing infrastructure, albeit through different mechanisms. Consequently, they increase the distributed array's equivalent aperture and angular diversity, leading to a more informative \gls{FIM} and lower \glspl{CRLB} for both position and velocity estimation.

Figures  \ref{fig:CRLB_C_var} and \ref{fig:CRLB_L_var} evaluate the influence of $C$ and $L$, respectively. Specifically, Fig. \ref{fig:CRLB_C_var} considers $C=8$, $10$, or $12$ communication \glspl{AP} while fixing $L=2$ sensing \glspl{AP}, whereas Fig. \ref{fig:CRLB_L_var} analyzes scenarios with $L=1$, $2$, or $3$ sensing \glspl{AP} for a fixed value of $C=10$ communication \glspl{AP} collaborating in the sensing process. As expected, increasing either parameter improves the accuracy of estimating both the target's position and velocity. More importantly, the gains quickly exhibit diminishing returns. While increasing the number of communication APs from $C=8$ to $C=10$, or the number of sensing APs from $L=1$ to $L=2$, provides a substantial performance improvement, further increases yield comparatively small additional gains. This observation is particularly relevant for scalability, since the additional computational and signaling overhead of larger deployments may not justify the corresponding performance improvement. For this reason, the default system parameters in this work are $C=10$ communication \glspl{AP} and $L=2$ sensing \glspl{AP}, which offer a favorable trade-off between sensing performance and implementation complexity.

Figure \ref{fig:CRLB_N_var} shows the impact of the number of antennas per \gls{AP}. Even though the effective spatial aperture of the distributed sensing array formed by all \glspl{AP} participating in the sensing process is mainly determined by the separation among them, increasing $N$ helps improve the angular resolution of each \gls{AP} and further contributes to increasing the sensing \gls{SINR} at the \gls{CPU}, thereby enhancing both localization and velocity estimation accuracy. For example, the median horizontal localization \gls{RCRLB} decreases from about 11.3~cm for $N=1$ to 4.7~cm for $N=2$ and 2.3~cm for $N=3$ antennas. Likewise, the corresponding median horizontal velocity \gls{RCRLB} decreases from approximately 5.2~cm/s to 2.3~cm/s and 1.2~cm/s, respectively. Although the largest absolute improvement is obtained when moving from $N=1$ to $N=2$, the \gls{RCRLB} is still halved with a third antenna. This gain comes at the expense of more hardware per AP and a higher computational burden, since the number of clutter parameters grows with $N^2$. Hence, $N=2$ is adopted as a compromise
between sensing accuracy and implementation complexity.

\begin{figure}[t!]
\centering
\begin{subfigure}{0.48\linewidth}
\centering
   \includegraphics[height=6.2cm]{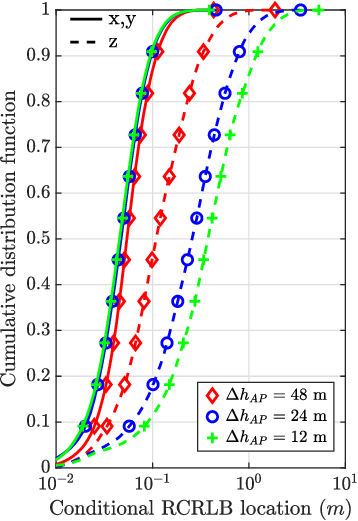}
   \label{fig:CRLB_p_T_Delta_h_AP_var}
\end{subfigure}
\,
\begin{subfigure}{0.48\linewidth}
\centering
   \includegraphics[height=6.2cm]{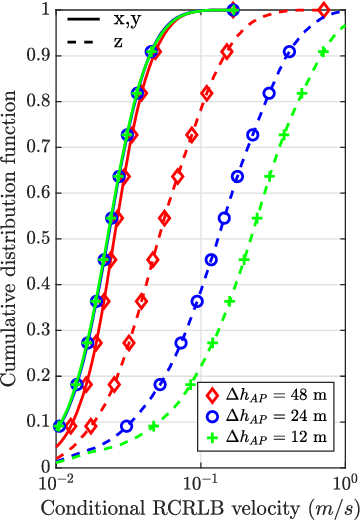}
   \label{fig:CRLB_v_T_Delta_h_AP_var}
\end{subfigure}
\caption{Impact of $\Delta h_{AP}$ on the CDF of the conditional \gls{RCRLB} for target location and velocity estimation.}
\label{fig:CRLB_Delta_h_AP_var}
\end{figure}

As shown in the previous figures, estimation accuracy along the vertical dimension is consistently inferior to that in the horizontal plane. This behavior stems from the geometry of the distributed sensing infrastructure, whose effective aperture is typically much larger in the horizontal plane than along the vertical axis. While the horizontal deployment of \glspl{AP} can usually be designed with high flexibility, the vertical aperture is largely dictated by the surrounding environment and available installation heights. To quantify the impact of this geometric constraint, Fig. \ref{fig:CRLB_Delta_h_AP_var} evaluates the conditional \gls{RCRLB} as a function of the \gls{AP} height span, $\Delta h_{AP}$, which represents the maximum vertical spatial aperture of the distributed sensing infrastructure. As expected, increasing $\Delta h_{AP}$ has a small negative impact on horizontal-plane estimation accuracy, while significantly improving both position and velocity estimation along the $z$-axis. These results confirm that vertical sensing performance is fundamentally limited by the available vertical diversity of the deployment, not by the signal processing algorithm itself.

From a practical perspective, applications requiring high-accuracy vertical localization or velocity estimation can be effectively supported only by deployments with a sufficiently large vertical aperture. Such conditions may naturally arise in dense urban environments with buildings of significantly different heights or may be enabled through additional elevated sensing platforms, such as \gls{UAV}-mounted \glspl{AP}. Thus, achievable vertical sensing performance is ultimately constrained not only by system design but also by the deployment environment's geometry.

\begin{figure}[t!]
\centering
\begin{subfigure}{0.48\linewidth}
\centering
   \includegraphics[height=6.2cm]{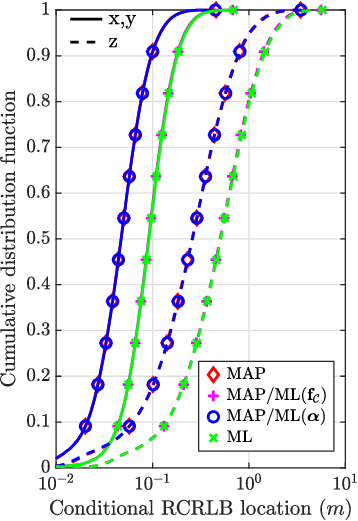}
   \label{fig:CRLB_p_T_estimator_var}
\end{subfigure}
\,
\begin{subfigure}{0.48\linewidth}
\centering
   \includegraphics[height=6.2cm]{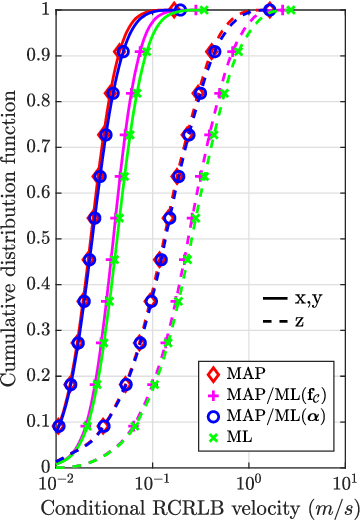}
   \label{fig:CRLB_v_T_estimator_var}
\end{subfigure}
\caption{Impact of the estimation strategy on the CDF of the conditional \gls{RCRLB} for target location and velocity estimation.}
\label{fig:CRLB_estimator_var}
\end{figure}

The \glspl{CDF} of the conditional \gls{RCRLB} for target position and velocity estimation are shown in Fig. \ref{fig:CRLB_estimator_var} for the \gls{MAP}-, \gls{ML}- and hybrid \gls{MAP}/\gls{ML}-based detectors. Unlike the previous results, which focused primarily on the \gls{MAP} detector and its dependence on system parameters, this figure is intended to assess the impact of the available statistical prior information on the nuisance parameters. In particular, the \gls{MAP}-based detectors exploit the prior statistical characterization of both the \gls{RCS} parameters and the clutter propagation channels, whereas the \gls{ML}-based detectors treat these quantities as unknown deterministic parameters. Thus, the comparison directly assesses the performance penalty of not exploiting this prior information.

As expected, the absence of prior information noticeably degrades estimation performance. For the default system configuration, the median position conditional \gls{RCRLB} in the $x$-$y$ plane increases from approximately 4.7~cm for the \gls{MAP}-based detectors to 9.2~cm for the \gls{ML}-based ones, while the corresponding median conditional \gls{RCRLB} along the $z$ axis increases from approximately 25.7~cm to 50.9~cm. Velocity estimation shows similar degradation, with the median conditional \gls{RCRLB} increasing from approximately 2.3~cm/s to 4.3~cm/s in the $x$-$y$ plane and from approximately 13.1~cm/s to 25.4~cm/s along the $z$ axis. These results highlight the substantial benefit of statistically characterizing the nuisance parameters for the considered sensing configuration. This behavior is consistent with the fact that reliable prior information provides additional statistical information about the nuisance parameters, reducing their uncertainty and, consequently, their impact on estimating the target state.

For completeness, Fig.~\ref{fig:CRLB_estimator_var} also includes the conditional \gls{RCRLB} \glspl{CDF} obtained with two hybrid MAP/ML-based estimators, whose bounds follow from \eqref{eq:conditional_CRLB}-\eqref{eq:S_tilde_alpha_tilde_alpha_tilde_f_C} by zeroing only the inverse prior covariance matrix of the parameters treated as deterministic. In the first scheme, denoted as hybrid \gls{MAP}/\gls{ML}($\bs{\alpha}$), the \gls{RCS} parameters are treated as deterministic unknowns while the clutter channels are modeled as random. In the second scheme, denoted as hybrid \gls{MAP}/\gls{ML}($\bs{f}_{\mathcal{C}}$), the \gls{RCS} parameters are modeled as random while the clutter channels are treated as deterministic unknowns. The results reveal a clear asymmetry between the two types of priors. Treating the \gls{RCS} parameters as deterministic unknowns rather than random variables causes only a very minor degradation relative to the \gls{MAP}-based detector. In contrast, treating the clutter channels as deterministic unknowns yields performance only slightly better than the \gls{ML}-based detector. This indicates that, in the considered scenario, statistically characterizing the clutter channels matters far more than characterizing the \gls{RCS} parameters.

Overall, these results suggest that the qualitative conclusions from the previous \gls{MAP}-based analysis do not fundamentally depend on the availability of complete prior information. Although the absence of such information can cause a significant loss in quantitative performance, particularly when the clutter channels are not statistically characterized, the relative trends across the different system configurations remain broadly consistent. Thus, the \gls{MAP}-based results provide useful qualitative insights that also extend to the \gls{ML} and hybrid detection schemes, while Fig.~\ref{fig:CRLB_estimator_var} quantifies the performance penalty associated with relaxing the assumption of known nuisance-parameter statistics.

Finally, to complement the theoretical analysis above, we evaluate the (practical) estimation and detection performance of the \gls{BFGS} strategy introduced in Section~\ref{subsec:low_complexity_estimation}. More precisely, we report the resulting average RMSE and detection probability under different settings. Unless otherwise stated, the remaining experiments are performed for the default system parameters from Table~\ref{tab:default_parameters}.

In Table~\ref{tab:rmse}, we report the average RMSE values obtained via the \gls{BFGS} technique and compare them with the conditional \gls{RCRLB}. For completeness, we also include the results of the classical Newton method. We evaluate both for two initialization methods: (i) one in which the starting point of these algorithms is found via \gls{PSO} and (ii) another in which that point is obtained via the centroid of the inspected region. To limit the computational burden, \gls{PSO} is configured with a small swarm size ($10$ particles), few independent starts ($10$), and a restricted iteration budget (at most $100$ iterations). The resulting estimate is subsequently refined using \gls{BFGS}, thereby combining global exploration with efficient gradient-based local optimization.

As shown, both approaches yield similar estimation performance with initialization strategy (i). However, the gap between the velocity \gls{RMSE} and the corresponding conditional \gls{RCRLB} is considerably larger than that observed for position estimation. This discrepancy may be due to several factors, including local maxima, the sensitivity of velocity estimation to initialization, and the limited computational budget allocated to \gls{PSO}. Increasing the number of \gls{PSO} iterations or particles could improve the initialization and, consequently, the estimation accuracy, at the expense of additional computational complexity. Furthermore, with PSO-based initialization, \gls{BFGS} achieves estimation accuracy comparable to Newton's method while reducing the average execution time by more than half (from $16.13$ s to $7.02$ s per realization). In contrast, initializing either algorithm using strategy (ii) severely degrades estimation accuracy across all dimensions, highlighting the importance of selecting a suitable initial estimate.

\begin{table}[!t]
\renewcommand{\arraystretch}{1.1}
\caption{\small Average position and velocity RMSE for different initialization strategies and line-search methods.}
\label{tab:rmse}
\centering
\resizebox{\columnwidth}{!}{%
\begin{tabular}{c|l|cc|cc}
\hline
\bfseries Initialization & \bfseries Method
& \multicolumn{2}{c|}{\bfseries Position RMSE (m)}
& \multicolumn{2}{c}{\bfseries Velocity RMSE (m/s)}\\
\cline{3-6}
& & \bfseries $x$-$y$ & \bfseries $z$
& \bfseries $x$-$y$ & \bfseries $z$\\
\hline
\multirow{2}{*}{\footnotesize \gls{PSO}}
& \footnotesize Newton & \footnotesize 0.12071 & \footnotesize 0.61968
& \footnotesize 0.43383 & \footnotesize 0.51893\\
& \footnotesize \gls{BFGS} & \footnotesize 0.11907 & \footnotesize 0.59025
& \footnotesize 0.43282 & \footnotesize 0.48809\\
\hline
\multirow{2}{*}{\footnotesize Centroid}
& \footnotesize Newton & \footnotesize 0.79811 & \footnotesize 1.5533
& \footnotesize 2.2764 & \footnotesize 2.0887\\
& \footnotesize \gls{BFGS} & \footnotesize 0.87147 & \footnotesize 1.8369
& \footnotesize 2.336 & \footnotesize 2.5903\\
\hline
\footnotesize -- & \footnotesize \gls{CRLB}
& \footnotesize 0.0644 & \footnotesize 0.4873
& \footnotesize 0.0296 & \footnotesize 0.2444\\
\hline
\end{tabular}%
}
\end{table}

\begin{figure}[t!]
   \includegraphics[height=6.2cm]{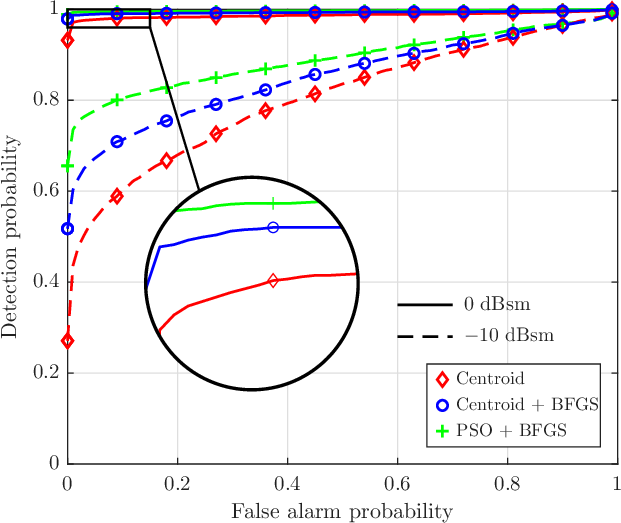}
   \caption{Detection probability versus probability of false alarm for different values of $\sigma_{rcs}^2$.}
   \label{fig:PDvsPFA}
\end{figure}

Figure~\ref{fig:PDvsPFA} compares detection probability against the probability of false alarm as the target's \gls{RCS} varies from $0$ to $-10$ dBsm. To avoid redundancy, only \gls{BFGS} is illustrated. As expected, detection probability decreases as \gls{RCS} decreases because target reflections are weaker. For both \gls{RCS} values, initializing the optimization procedure with \gls{PSO} and then refining the solution with \gls{BFGS} generally yields better detection performance than using the centroid of the sensing region as the initial estimate. In turn, applying \gls{BFGS} after centroid initialization improves the detection performance compared with using the centroid alone, highlighting the benefits of refining the target parameter estimates before evaluating the \gls{MAPRT} statistic. Note that only under favorable conditions (high \gls{RCS}) is the centroid enough for satisfactory performance. Once the echoes weaken, performance deteriorates quickly.

Together, these last results illustrate the importance of a suitable initialization strategy, particularly under challenging sensing conditions, and show that the more computationally demanding \gls{PSO}-based initialization can provide additional gains in both detection and localization.

\section{CONCLUSION}
\label{sec:Conclusion}

This paper has presented a model-based framework for joint detection and 3D position-velocity estimation of moving targets in scalable CF-mMIMO-OFDM ISAC systems. MAPRT- and GLRT-based formulations have been derived from OFDM observations distributed over multiple RB-TS pairs, retaining the bistatic delay and Doppler structure of the echoes and accounting for residual clutter and an unknown target response. A conditional \gls{CRLB} has also been obtained as a benchmark, and the 6D search has been addressed by combining \gls{PSO} initialization with a \gls{BFGS} refinement based on analytical gradients. The sensing receiver has been integrated with scalable payload and sensing precoders and a fractional power-allocation rule.

The numerical results lead to four main observations. First, a prioritization factor of $\nu_p=10^{-3}$ retains about 93\% of the maximum SE, with a median horizontal \gls{RCRLB} of 4.7~cm in position and 2.3~cm/s in velocity. Second, bandwidth mainly improves position accuracy and observation time mainly improves velocity accuracy, whereas vertical accuracy is limited by the spread of AP heights: the default configuration yields a median vertical position \gls{RCRLB} of about 26~cm. Third, treating the clutter channels as deterministic unknowns approximately doubles the RCRLB, while including the target response has a negligible effect. Fourth, initialization is critical in practice. For a target RCS variance of $-10$~dBsm and a false-alarm probability of 1\%, \gls{PSO} followed by \gls{BFGS} achieves a detection probability of about 0.74, compared with 0.60 for \gls{BFGS} started at the centroid and 0.44 for the centroid alone. Under PSO-based initialization, \gls{BFGS} achieves accuracy comparable to Newton's method in less than half the execution time. The resulting RMSE nevertheless remains above the RCRLB, most notably for horizontal velocity.

Closing this gap is a natural direction for future work, along with optimizing the RB-TS sensing pattern, extending to multiple targets and time-varying velocities, and assessing synchronization errors and imperfect clutter statistics.

\appendices

\section{JACOBIANS OF $\bs{y}_l(z)$}
\label{app:Jacobians}

The received signal vector at the sensing \gls{AP} $l\in\mathcal{L}$ over the $z$-th frequency-time resource of all \gls{DL} \gls{RB}-\gls{TS} pairs can be rewritten in terms of the parameters of interest and the selected nuisance parameters as
\begin{equation}
   \bs{y}_l(z)=\varpi \bs{D}_l\left(\bs{p}_T,\bs{v}_T,z\right)\bs{\alpha}_l + \bs{\Psi}_{\mathcal{C}}(z) \bs{f}_{\mathcal{C} l}+\bs{\eta}_l(\bs{f}_{\overline{\mathcal{C}} l},z).
\end{equation}

The Jacobians of $\bs{y}_l(z)$ w.r.t. the vectors of nuisance parameters $\tilde{\bs{\alpha}}_{l'}^T$ and ${\tilde{\bs{f}}}_{\mathcal{C} l'}^T$, for all $l'\in\mathcal{L}$, can be obtained as
\begin{equation}
   \frac{\partial \bs{y}_l(z)}{\partial \tilde{\bs{\alpha}}_{l'}^T}=\begin{cases}
                                                                        \varpi[1\ j]\otimes\bs{D}_l\left(\bs{p}_T,\bs{v}_T,z\right), & l'=l \\
                                                                        \bs{0}_{N R_S \times 2 C}, & \text{otherwise},
                                                                    \end{cases}
\end{equation}
and
\begin{equation}
   \frac{\partial \bs{y}_l(z)}{\partial \tilde{\bs{f}}_{\mathcal{C}l'}^T}=\begin{cases}
                                                                   [1\ j]\otimes\bs{\Psi}_{\mathcal{C}}(z), & l'=l \\
                                                                   \bs{0}_{N R_S\times 2 C N^2 R_S}, & \text{otherwise}.
                                                               \end{cases}
\end{equation}

The Jacobians of $\bs{y}_l(z)$ w.r.t. $\bs{p}_T^T$ and $\bs{v}_T^T$ are
\begin{equation}
\begin{split}
   \frac{\partial \bs{y}_l(z)}{\partial \bs{p}_T^T}=&\varpi\sum_{m\in\mathcal{C}} \alpha_{ml} \col\Biggr(\Biggr\{ \left(\bs{\psi}_{mr}^T(z) \otimes \bs{I}_N\right) \\
                                                    &\qquad\qquad\times \frac{\partial \overline{\bs{g}}_{mlr}\left(\bs{p}_T,\bs{v}_T,z\right)}{\partial \bs{p}_T^T}\Biggr\}_{r\in\mathcal{R}_S}\Biggr),
   \end{split}
\end{equation}
and
\begin{equation}
\begin{split}
   \frac{\partial \bs{y}_l(z)}{\partial \bs{v}_T^T}=&\varpi\sum_{m\in\mathcal{C}} \alpha_{ml} \col\Biggr(\Biggr\{ \left(\bs{\psi}_{mr}^T(z) \otimes \bs{I}_N\right) \\
                                                    &\qquad\qquad\times \frac{\partial \overline{\bs{g}}_{mlr}\left(\bs{p}_T,\bs{v}_T,z\right)}{\partial \bs{v}_T^T}\Biggr\}_{r\in\mathcal{R}_S}\Biggr),
   \end{split}
\end{equation}
respectively, where
\begin{equation}
\begin{split}
    \frac{\partial \overline{\bs{g}}_{mlr}\left(\bs{p}_T,\bs{v}_T,z\right)}{\partial \bs{p}_T^T}=&\frac{\partial \overline{\bs{g}}_{mlr}\left(\bs{p}_T,\bs{v}_T,z\right)}{\partial {\bs{p}_T^T}_r(z)}\frac{{\partial {\bs{p}_T}_r(z)}}{\partial \bs{p}_T^T} \\
    =&\frac{\partial \overline{\bs{g}}_{mlr}\left(\bs{p}_T,\bs{v}_T,z\right)}{\partial {\bs{p}_T^T}_r(z)},
\end{split}
\end{equation}
and
\begin{equation}
\begin{split}
    &\frac{\partial \overline{\bs{g}}_{mlr}\left(\bs{p}_T,\bs{v}_T,z\right)}{\partial \bs{v}_T^T} =\frac{\partial \overline{\bs{g}}_{mlr}\left(\bs{p}_T,\bs{v}_T,z\right)}{\partial \bs{v}_T^T}\Biggr|_{{\bs{p}_T}_r(z)} \\
    &\qquad+\frac{\partial \overline{\bs{g}}_{mlr}\left(\bs{p}_T,\bs{v}_T,z\right)}{\partial {\bs{p}_T^T}_r(z)}\frac{{\partial {\bs{p}_T}_r(z)}}{\partial \bs{v}_T^T} \\
    &\quad=\frac{\partial \overline{\bs{g}}_{mlr}\left(\bs{p}_T,\bs{v}_T,z\right)}{\partial \bs{v}_T^T}\Biggr|_{{\bs{p}_T}_r(z)} +t_r(z)\frac{\partial \overline{\bs{g}}_{mlr}\left(\bs{p}_T,\bs{v}_T,z\right)}{\partial {\bs{p}_T^T}_r(z)}.
\end{split}
\end{equation}

For mathematical convenience, let us rewrite the vector $\overline{\bs{g}}_{mlr}(\bs{p}_T,\bs{v}_T,z)$ as
\begin{equation}
    \overline{\bs{g}}_{mlr}(\bs{p}_T,\bs{v}_T,z)=c_{mlr}({\bs{p}_T}_r(z),\bs{v}_T,z) {\bs{a}_{CS}}_{ml}({\bs{p}_T}_r(z)),
\end{equation}
with
\begin{subequations}
\begin{equation}
\begin{split}
    &c_{mlr}({\bs{p}_T}_r(z),\bs{v}_T,z)=c_{mlr1}({\bs{p}_T}_r(z)) \\
    &\qquad\times c_{mlr2}({\bs{p}_T}_r(z),z) c_{mlr3}({\bs{p}_T}_r(z),\bs{v}_T,z),
\end{split}
\end{equation}
\begin{equation}
    c_{mlr1}({\bs{p}_T}_r(z))=\sqrt{\lambda_{ml}({\bs{p}_T}_r(z))},
\end{equation}
\begin{equation}
    c_{mlr2}({\bs{p}_T}_r(z),z)=e^{-j2\pi(f_r(z)-f_0)\tau_{ml}({\bs{p}_T}_r(z))},
\end{equation}
\begin{equation}
    c_{mlr3}({\bs{p}_T}_r(z),\bs{v}_T,z)=e^{j2\pi{f_D}_{ml}({\bs{p}_T}_r(z),\bs{v}_T) t_r(z)},
\end{equation}
and
\begin{equation}
    {\bs{a}_{CS}}_{ml}({\bs{p}_T}_r(z))={\bs{a}_{CT}}_m({\bs{p}_T}_r(z)) \otimes {\bs{a}_{ST}}_l({\bs{p}_T}_r(z)).
\end{equation}
\end{subequations}
Using this notation, it holds that
\begin{equation}
\begin{split}
   &\frac{\partial \overline{\bs{g}}_{mlr}\left(\bs{p}_T,\bs{v}_T,z\right)}{\partial \bs{p}_T^T} =c_{mlr}({\bs{p}_T}_r(z),\bs{v}_T,z) \frac{\partial {\bs{a}_{CS}}_{ml}({\bs{p}_T}_r(z))}{\partial {\bs{p}_T^T}_r(z)} \\
   &\qquad\qquad\qquad+{\bs{a}_{CS}}_{ml}({\bs{p}_T}_r(z))\frac{\partial c_{mlr}\left({\bs{p}_T}_r(z),\bs{v}_T,z\right)}{\partial {\bs{p}_T^T}_r(z)},
\end{split}
\end{equation}
and
\begin{equation}
\begin{split}
   &\frac{\partial \overline{\bs{g}}_{mlr}\left(\bs{p}_T,\bs{v}_T,z\right)}{\partial \bs{v}_T^T}\Biggr|_{{\bs{p}_T}_r(z)} \\
   &\quad={\bs{a}_{CS}}_{ml}({\bs{p}_T}_r(z))\frac{\partial c_{mlr}\left({\bs{p}_T}_r(z),\bs{v}_T,z\right)}{\partial \bs{v}_T^T}\Biggr|_{{\bs{p}_T}_r(z)},
\end{split}
\end{equation}
where
\begin{equation}
\begin{split}
    &\frac{\partial {\bs{a}_{CS}}_{ml}({\bs{p}_T}_r(z))}{\partial {\bs{p}_T^T}_r(z)} \\
    &\quad=\left(\bs{I}_N \otimes {\bs{a}_{ST}}_l({\bs{p}_T}_r(z))\right)\frac{\partial {\bs{a}_{CT}}_m({\bs{p}_T}_r(z))}{\partial{\bs{p}_T^T}_r(z)} \\
    &\qquad+\left({\bs{a}_{CT}}_m({\bs{p}_T}_r(z))  \otimes \bs{I}_N\right)\frac{\partial {\bs{a}_{ST}}_l({\bs{p}_T}_r(z))}{\partial {\bs{p}_T^T}_r(z)},
\end{split}
\end{equation}
\begin{equation}
    \begin{split}
        &\frac{\partial c_{mlr}\left({\bs{p}_T}_r(z),\bs{v}_T,z\right)}{\partial {\bs{p}_T^T}_r(z)} \\
        &\ =c_{mlr2}({\bs{p}_T}_r(z),z)c_{mlr3}({\bs{p}_T}_r(z),\bs{v}_T,z)\frac{\partial c_{mlr1}\left({\bs{p}_T}_r(z)\right)}{\partial {\bs{p}_T^T}_r(z)} \\
        &\quad +c_{mlr1}({\bs{p}_T}_r(z))c_{mlr3}({\bs{p}_T}_r(z),\bs{v}_T,z)\frac{\partial c_{mlr2}({\bs{p}_T}_r(z),z)}{\partial {\bs{p}_T^T}_r(z)} \\
        &\quad +c_{mlr1}({\bs{p}_T}_r(z))c_{mlr2}({\bs{p}_T}_r(z),z)\frac{\partial c_{mlr3}({\bs{p}_T}_r(z),\bs{v}_T,z)}{\partial {\bs{p}_T^T}_r(z)},
    \end{split}
\end{equation}
and
\begin{equation}
    \begin{split}
        &\frac{\partial c_{mlr}\left({\bs{p}_T}_r(z),\bs{v}_T,z\right)}{\partial \bs{v}_T^T}\Biggr|_{{\bs{p}_T}_r(z)} =c_{mlr1}({\bs{p}_T}_r(z)) \\
        &\quad \times c_{mlr2}({\bs{p}_T}_r(z),z)\frac{\partial c_{mlr3}({\bs{p}_T}_r(z),\bs{v}_T,z)}{\partial \bs{v}_T^T}\Biggr|_{{\bs{p}_T}_r(z)}.
    \end{split}
\end{equation}

The Jacobian of $c_{mlr1}\left({\bs{p}_T}_r(z)\right)$ w.r.t. ${\bs{p}_T^T}_r(z)$ is
\begin{equation}
\begin{split}
   &\frac{\partial c_{mlr1}\left({\bs{p}_T}_r(z)\right)}{\partial {\bs{p}_T^T}_r(z)} \\
   &\ =\frac{\lambda_c}{(4\pi)^{3/2}} \frac{\partial}{\partial {\bs{p}_T^T}_r(z)} \frac{1}{{d_{CT}}_m({\bs{p}_T}_r(z)){d_{ST}}_l({\bs{p}_T}_r(z))} \\
   &\ =-\frac{\lambda_c}{(4\pi)^{3/2}}\Biggr[\frac{({\bs{p}_T}_r(z) -{\bs{p}_C}_m)^T}{{d_{CT}^3}_m({\bs{p}_T}_r(z)){d_{ST}}_l({\bs{p}_T}_r(z))} \\
   &\qquad\qquad\qquad\quad+ \frac{({\bs{p}_T}_r(z) -{\bs{p}_S}_l)^T}{{d_{CT}}_m({\bs{p}_T}_r(z)){d_{ST}^3}_l({\bs{p}_T}_r(z))}\Biggr].
\end{split}
\end{equation}
The Jacobian of $c_{mlr2}\left({\bs{p}_T}_r(z),z\right)$ w.r.t. ${\bs{p}_T^T}_r(z)$ can be obtained as
\begin{equation}
\begin{split}
   &\frac{\partial c_{mlr2}\left({\bs{p}_T}_r(z),z\right)}{\partial {\bs{p}_T^T}_r(z)}=-j2\pi\left(f_r(z)-f_0\right) \\
   &\qquad\times e^{-j2\pi\left(f_r(z)-f_0\right)\tau_{ml}({\bs{p}_T}_r(z))} \frac{\partial \tau_{ml}({\bs{p}_T}_r(z))}{\partial {\bs{p}_T^T}_r(z)},
\end{split}
\end{equation}
with
\begin{equation}
   \frac{\partial \tau_{ml}({\bs{p}_T}_r(z))}{\partial {\bs{p}_T^T}_r(z)}=\frac{\left({\bs{r}_{CT}}_m({\bs{p}_T}_r(z))+{\bs{r}_{ST}}_l({\bs{p}_T}_r(z))\right)^T}{c},
\end{equation}
where we have used the definitions
\begin{equation}
   {\bs{r}_{CT}}_m({\bs{p}_T}_r(z))=\frac{{\bs{p}_T}_r(z) - {\bs{p}_C}_m}{{d_{CT}}_m({\bs{p}_T}_r(z))},
\end{equation}
and
\begin{equation}
   {\bs{r}_{ST}}_l({\bs{p}_T}_r(z))=\frac{{\bs{p}_T}_r(z) - {\bs{p}_S}_l}{{d_{ST}}_l({\bs{p}_T}_r(z))}.
\end{equation}
The Jacobian of $c_{mlr3}\left({\bs{p}_T}_r(z),\bs{v}_T,z\right)$ w.r.t. ${\bs{p}_T^T}_r(z)$ is
\begin{equation}
\begin{split}
   &\frac{\partial c_{mlr3}\left({\bs{p}_T}_r(z),\bs{v}_T,z\right)}{\partial {\bs{p}_T^T}_r(z)}=-j2\pi e^{j2\pi{f_D}_{ml}({\bs{p}_T}_r(z),\bs{v}_T)t_r(z)} \\
   &\qquad\quad\times t_r(z) \frac{\bs{v}_T^T}{\lambda_c}\left[\frac{\partial {\bs{r}_{CT}}_m({\bs{p}_T}_r(z))}{\partial {\bs{p}_T^T}_r(z)}+\frac{\partial {\bs{r}_{ST}}_l({\bs{p}_T}_r(z))}{\partial {\bs{p}_T^T}_r(z)}\right],
\end{split}
\end{equation}
with
\begin{equation}
\begin{split}
   \frac{\partial {\bs{r}_{CT}}_m({\bs{p}_T}_r(z))}{\partial {\bs{p}_T^T}_r(z)} =\frac{\bs{I}_3 - {\bs{r}_{CT}}_m({\bs{p}_T}_r(z)) {\bs{r}_{CT}^T}_m({\bs{p}_T}_r(z))}{{d_{CT}}_m({\bs{p}_T}_r(z))},
\end{split}
\end{equation}
and
\begin{equation}
\begin{split}
   \frac{\partial {\bs{r}_{ST}}_l({\bs{p}_T}_r(z))}{\partial {\bs{p}_T^T}_r(z)} =\frac{\bs{I}_3 - {\bs{r}_{ST}}_l({\bs{p}_T}_r(z)) {\bs{r}_{ST}^T}_l({\bs{p}_T}_r(z))}{{d_{ST}}_l({\bs{p}_T}_r(z))}.
\end{split}
\end{equation}
Assuming the use of \glspl{ULA} placed on the xy-plane with elements spaced by half a wavelength, the Jacobian of ${\bs{a}_{ST}}_l\left({\bs{p}_T}_r(z)\right)$ w.r.t. ${\bs{p}_T^T}_r(z)$ can be computed as\footnote{Analogous results are obtained when computing the Jacobian of ${\bs{a}_{CT}}_m\left({\bs{p}_T}_r(z)\right)$ w.r.t. ${\bs{p}_T^T}_r(z)$.}
\begin{equation}
\begin{split}
   &\frac{\partial {\bs{a}_{ST}}_l({\bs{p}_T}_r(z))}{\partial {\bs{p}_T^T}_r(z)} \\
   &\ =\frac{\partial \bs{a}\left({\varphi_{ST}}_l({\bs{p}_T}_r(z)),{\vartheta_{ST}}_l({\bs{p}_T}_r(z))\right)}{\partial {\varphi_{ST}}_l({\bs{p}_T}_r(z))} \frac{\partial {\varphi_{ST}}_l({\bs{p}_T}_r(z))}{\partial {\bs{p}_T^T}_r(z)} \\
   &\ \quad+\frac{\partial \bs{a}\left({\varphi_{ST}}_l({\bs{p}_T}_r(z)),{\vartheta_{ST}}_l({\bs{p}_T}_r(z))\right)}{\partial {\vartheta_{ST}}_l({\bs{p}_T}_r(z))} \frac{\partial {\vartheta_{ST}}_l({\bs{p}_T}_r(z))}{\partial {\bs{p}_T^T}_r(z)},
\end{split}
\end{equation}
with
\begin{equation}
\begin{split}
   &\frac{\partial \bs{a}\left({\varphi_{ST}}_l({\bs{p}_T}_r(z)),{\vartheta_{ST}}_l({\bs{p}_T}_r(z))\right)}{\partial {\varphi_{ST}}_l({\bs{p}_T}_r(z))} \\
   &\quad =j\pi\cos\left({\varphi_{ST}}_l({\bs{p}_T}_r(z))\right) \cos\left({\vartheta_{ST}}_l({\bs{p}_T}_r(z))\right) \\
   &\qquad\times \diag\left([0 \ldots (N-1)]^T\right) \\
   &\qquad \times \bs{a}\left({\varphi_{ST}}_l({\bs{p}_T}_r(z)),{\vartheta_{ST}}_l({\bs{p}_T}_r(z))\right),
\end{split}
\end{equation}
\begin{equation}
   \frac{\partial {\varphi_{ST}}_l({\bs{p}_T}_r(z))}{\partial {\bs{p}_T^T}_r(z)}=\frac{\left[-({y_T}_r(z)-{y_S}_l)\ ({x_T}_r(z)-{x_S}_l)\ 0\right]}{\left({x_T}_r(z)-{x_S}_l\right)^2+\left({y_T}_r(z)-{y_S}_l\right)^2},
\end{equation}
\begin{equation}
\begin{split}
   &\frac{\partial \bs{a}\left({\varphi_{ST}}_l({\bs{p}_T}_r(z)),{\vartheta_{ST}}_l({\bs{p}_T}_r(z))\right)}{\partial {\vartheta_{ST}}_l({\bs{p}_T}_r(z))} \\
   &\quad =-j\pi\sin\left({\varphi_{ST}}_l({\bs{p}_T}_r(z))\right) \sin\left({\vartheta_{ST}}_l({\bs{p}_T}_r(z))\right) \\
   &\qquad\times \diag\left([0 \ldots (N-1)]^T\right)\\
   &\qquad\times \bs{a}\left({\varphi_{ST}}_l({\bs{p}_T}_r(z)),{\vartheta_{ST}}_l({\bs{p}_T}_r(z))\right),
\end{split}
\end{equation}
and
\begin{equation}
\begin{split}
   &\frac{\partial {\vartheta_{ST}}_l({\bs{p}_T}_r(z))}{\partial {\bs{p}_T^T}_r(z)}=\frac{1}{\sqrt{({x_T}_r(z)-{x_S}_l)^2+\left({y_T}_r(z)-{y_S}_l\right)^2}} \\
   &\quad\times\left([0\ 0\ 1]-\frac{({z_T}_r(z)-{z_S}_l)({\bs{p}_T}_r(z)-{\bs{p}_S}_l)^T}{{d_{ST}^2}_l({\bs{p}_T}_r(z))}\right).
\end{split}
\end{equation}
Finally, regarding the Jacobian of $c_{mlr3}({\bs{p}_T}_r(z),\bs{v}_T,z)$ w.r.t. the velocity vector $\bs{v}_T^T$, assuming that ${\bs{p}_T}_r(z)$ is fixed, we obtain
\begin{equation}
\begin{split}
   &\frac{\partial c_{mlr3}({\bs{p}_T}_r(z),\bs{v}_T,z)}{\partial \bs{v}_T^T}\Biggr|_{{\bs{p}_T}_r(z)} =j2\pi t_r(z) \\
   &\ \times e^{j2\pi{f_D}_{ml}({\bs{p}_T}_r(z),\bs{v}_T)t_r(z)}\frac{\partial {f_D}_{ml}({\bs{p}_T}_r(z),\bs{v}_T)}{\partial \bs{v}_T^T}\Biggr|_{{\bs{p}_T}_r(z)},
\end{split}
\end{equation}
with
\begin{equation}
\begin{split}
   &\frac{\partial {f_D}_{ml}({\bs{p}_T}_r(z),\bs{v}_T)}{\partial \bs{v}_T^T}\Biggr|_{{\bs{p}_T}_r(z)} \\
   &\quad=-\frac{1}{\lambda_c}\left({\bs{r}_{CT}}_m({\bs{p}_T}_r(z))+{\bs{r}_{ST}}_l({\bs{p}_T}_r(z))\right)^T.
\end{split}
\end{equation}

\section{GRADIENT OF $\Lambda(\bs{y} | \bs{c})$} \label{ap:gradient}

By applying the Schur complement to \eqref{eq:Lambda_MAPRT_opt}, and up to terms that do not depend on $\boldsymbol{c}$, the MAPRT can be written as $\Lambda(\boldsymbol{y}|\boldsymbol{c})=\tilde{\boldsymbol{\mu}}^H(\boldsymbol{c})\boldsymbol{S}^{-1}(\boldsymbol{c})\tilde{\boldsymbol{\mu}}(\boldsymbol{c})$, with $\tilde{\boldsymbol{\mu}}(\boldsymbol{c})=\boldsymbol{\mu}(\boldsymbol{c})-\boldsymbol{\Xi}(\boldsymbol{c})\boldsymbol{\Omega}^{-1}\boldsymbol{\kappa}$ and $\boldsymbol{S}(\boldsymbol{c})=\boldsymbol{\Delta}(\boldsymbol{c})-\boldsymbol{\Xi}(\boldsymbol{c})\boldsymbol{\Omega}^{-1}\boldsymbol{\Xi}^H(\boldsymbol{c})$. Its gradient, where derivatives with respect to $\boldsymbol{c}$ are understood entry by entry, is given by
\begin{equation}
    \begin{split}
        \nabla \Lambda(\bs{y} | \bs{c}) =& 2\textrm{Re}\left\{\left(\frac{\partial \tilde{\bs{\mu}}(\bs{c})}{\partial \bs{c}}\right)^H\bs{S}^{-1}(\bs{c})\tilde{\bs{\mu}}(\bs{c})\right\} \\
        &- \tilde{\bs{\mu}}^H(\bs{c}) \bs{S}^{-1}(\bs{c}) \frac{\partial \bs{S}(\bs{c})}{\partial \bs{c}}\bs{S}^{-1}(\bs{c}) \tilde{\bs{\mu}}(\bs{c}),
    \end{split}
\end{equation}
where the derivatives w.r.t. $\bs{c}$ are
\begin{align}
    \frac{\partial \tilde{\bs{\mu}}(\bs{c})}{\partial \bs{c}} =& \frac{\partial \bs{\mu}(\bs{c})}{\partial \bs{c}}
    - \frac{\partial \bs{\Xi}(\bs{c})}{\partial \bs{c}} \bs{\Omega}^{-1}\bs{\kappa}, \\
    \frac{\partial \bs{S}(\bs{c})}{\partial \bs{c}} =& \frac{\partial \bs{\Delta}(\bs{c})}{\partial \bs{c}}
    - \frac{\partial \bs{\Xi}(\bs{c})}{\partial \bs{c}} \bs{\Omega}^{-1}\bs{\Xi}^H(\bs{c}) \nonumber \\
    &- \bs{\Xi}(\bs{c})\bs{\Omega}^{-1} \left(\frac{\partial \bs{\Xi}(\bs{c})}{\partial \bs{c}}\right)^H.
\end{align}
with
\begin{align}
    \frac{\partial \bs{\mu}(\bs{c})}{\partial \bs{c}} =& \sum_{z\in\mathcal{Z}_S} \left(\frac{\partial\bs{D}(\bs{c},z)}{\partial \bs{c}}\right)^H \bs{R}_{\bs{\eta}}^{-1}\bs{y}(z), \\
    \frac{\partial \bs{\Delta}(\bs{c})}{\partial \bs{c}} =& \sum_{z\in\mathcal{Z}_S}\Bigg[
    \left(\frac{\partial\bs{D}(\bs{c},z)}{\partial \bs{c}}\right)^H \bs{R}_{\bs{\eta}}^{-1}\bs{D}(\bs{c},z) \nonumber \\
    &\quad \qquad + \bs{D}^H(\bs{c},z)\bs{R}_{\bs{\eta}}^{-1} \frac{\partial\bs{D}(\bs{c},z)}{\partial \bs{c}}
    \Bigg], \\
    \frac{\partial \bs{\Xi}(\bs{c})}{\partial \bs{c}} =& \sum_{z\in\mathcal{Z}_S} \left(\frac{\partial\bs{D}(\bs{c},z)}{\partial \bs{c}}\right)^H \bs{R}_{\bs{\eta}}^{-1}\bs{V}(z).
\end{align}

Finally, note that the columns of $\partial\bs{D}(\bs{c},z)/\partial \bs{c}$ correspond to the derivatives $\partial\bs{d}_{mlr}(\bs{c},z)/\partial \bs{c}$ and can be found following the steps from Appendix~\ref{app:Jacobians}. 

\bibliographystyle{IEEEtran}
\bibliography{references}

\end{document}